\pdfoutput=1
\documentclass[aps,prd,amsmath,amssymb,reprint,superscriptaddress,nofootinbib]{revtex4-2}
\usepackage[utf8]{inputenc}
\usepackage[T1]{fontenc}
\usepackage{lmodern}
\usepackage{graphicx}
\usepackage{booktabs}
\usepackage{xcolor}
\usepackage{tikz}
\usepackage{placeins}
\usepackage{enumitem}
\usetikzlibrary{arrows.meta,positioning,fit,calc}
\usepackage[colorlinks=true,linkcolor=blue,citecolor=blue,urlcolor=blue]{hyperref}

\newcommand{\gravitax}{\textsc{gravitax}}
\newcommand{\gradsolve}{\textsc{gradsolve}}
\newcommand{\camb}{\textsc{camb}}
\newcommand{\class}{\textsc{class}}
\newcommand{\mgcamb}{\textsc{mgcamb}}
\newcommand{\jax}{\textsc{jax}}
\newcommand{\lcdm}{$\Lambda$CDM}

\begin{document}
\raggedbottom
\widowpenalty=10000\clubpenalty=10000\displaywidowpenalty=10000

\title{GRAVITAX: testing gravity with a differentiable Boltzmann code}
\author{Alessio Spurio Mancini}
\email{alessio.spuriomancini@rhul.ac.uk}
\affiliation{Department of Physical Sciences and Engineering, Royal Holloway, University of London, Egham Hill, Egham, UK}
\date{\today}

\begin{abstract}
Departures from general relativity on cosmological scales can be described by two functions of time and scale, $\mu$ and
$\Sigma$, which modify the Poisson and lensing equations. The most general tests let both vary in bins of redshift and
scale, but every bin adds a parameter to the Einstein--Boltzmann equations, and sampling costs have limited such
analyses to a few bins. We show that Hamiltonian Monte Carlo (HMC) keeps this cost affordable when a differentiable code
solves the equations at every step on GPUs. We therefore developed \gravitax, a new
Einstein--Boltzmann code in \jax\ that computes the lensed cosmic microwave background (CMB) and lensing-potential spectra, and
linear and nonlinear matter power spectra, with their exact derivatives. To our knowledge,
these are the first such HMC analyses of Stage~IV likelihoods. In \lcdm, with 158
parameters for a simulated Simons Observatory-like CMB experiment and three Stage~IV surveys, \gravitax\ reproduces the
posterior of \camb\ and \texttt{Cobaya}, with means within 0.07 standard deviations and widths within 5 per cent, and one
GPU-hour does the work of about 270 CPU core-hours per effective sample. With $\mu$ and $\Sigma$ free in four bins of
redshift and four of scale, it reproduces the 90-parameter posterior of \mgcamb, with one GPU-hour
doing the work of about 2100 CPU core-hours, and recovers an injected departure from general relativity. Emulators of binned models must be retrained for every choice of bins; \gravitax\ needs none, and it can also
help to develop emulators for such models.
\end{abstract}

\maketitle

\section{Introduction}\label{sec:intro}

Testing gravity on cosmological scales is one of the main goals of the current and next generation of cosmological
surveys. Stage~IV galaxy surveys such as \textit{Euclid} \cite{laureijs2011euclid, mellier2025euclid}, the Dark Energy
Spectroscopic Instrument \cite{desi2016science}, the Vera C.~Rubin Observatory \cite{lsst2009science} and the Nancy Grace
Roman Space Telescope \cite{spergel2015wide}, together with experiments on the cosmic microwave background (CMB) such as
the Atacama Cosmology Telescope \cite{louis2025act}, the South Pole Telescope \cite{benson2014spt3g} and the Simons
Observatory \cite{ade2019simons}, are measuring the growth of cosmic structure and gravitational lensing with increasing
precision. In linear perturbation theory, any departure from general relativity can be
described by two functions of time, through the scale factor $a$, and of scale, through the wavenumber $k$ \cite{amendola2008measuring, bertschinger2008distinguishing,
pogosian2010how, planck2015darkenergy}: $\mu(a,k)$ modifies the Poisson equation for the Newtonian potential and thus the growth of
structure, and $\Sigma(a,k)$ modifies the corresponding equation for the Weyl potential, the sum of the two metric
potentials, and thus gravitational lensing. Since the form of a possible departure is not known in advance, the most
general approach is to let these two functions vary freely in bins of redshift and scale \cite{zhao2009searching,
pogosian2010how}, rather than to assume a specific model or functional form.

Analyses of this kind are computationally demanding. Every bin adds a parameter that enters the
Einstein--Boltzmann equations themselves, and a joint analysis of the CMB and of a photometric galaxy survey adds many
nuisance parameters, including intrinsic-alignment amplitudes, galaxy biases, shear
calibrations and redshift shifts for the tomographic bins of the survey. To our knowledge, the analyses that sample $\mu$ and $\Sigma$ binned jointly in redshift and scale with Markov chains have
so far used at most two bins in redshift and two in scale for each function \cite{zhao2010probing, daniel2010confronting, garciaquintero2020current, ishak2025desi}.
Finer bins have been used in time alone \cite{pogosian2022imprints, raveri2023principal, gallavotti2026reconstruction}, and in scale alone for $\mu$ and the gravitational slip \cite{farhang2023reconstruction},
and these analyses identify the cost of sampling as the main limit on the number of bins \cite{pogosian2022imprints, raveri2023principal}.
Forecasts for Stage~IV surveys use, among other approaches, time-dependent forms of $\mu$ and $\Sigma$ \cite{euclidprep103}. Posteriors of this dimension
are explored more efficiently by methods that use the gradient of the likelihood, such as Hamiltonian Monte Carlo (HMC)
and its adaptive variants \cite{duane1987hybrid, neal2011mcmc, hoffman2014no} or variational inference
\cite{blei2017variational}. The cost of HMC grows much more slowly with the number of parameters than that of samplers
that do not use gradients, such as random-walk Metropolis--Hastings \cite{beskos2013optimal} and nested sampling
\cite{skilling2004nested, skilling2006nested, feroz2008multimodal, feroz2009multinest, feroz2019importance,
handley2015polychorda, handley2015polychordb}. These methods require, however, the gradient of the
likelihood with respect to every parameter, and their advantage survives in computing time only if this gradient is cheap
to evaluate. In tomographic analyses of cosmic shear, galaxy--galaxy lensing and galaxy clustering (3$\times$2pt) with a
differentiable forward model, for instance, the No-U-Turn Sampler needed about ten times fewer likelihood evaluations per
effective sample than Metropolis--Hastings, but each gradient cost about four and a half likelihood evaluations, so that the
gain in computing time was only a factor of about two \cite{mootoovaloo2024assessment}. Differentiable codes now provide such
gradients for the angular power spectra of galaxy surveys \cite{campagne2023jaxcosmo, ruizzapatero2024limberjack, reymond2026swiftcl,
chiarenza2026blast}, for likelihoods of the CMB \cite{balkenhol2024candl} and for those of supernovae, baryon acoustic oscillations and galaxy clustering
\cite{qi2026hicosmo, desilike_repo}.

In these analyses the computational bottleneck is the calculation of the theoretical predictions. Boltzmann codes such
as \camb\ \cite{lewis2000efficient, lewis2026camb} and \class\ \cite{lesgourgues2011cosmic, blas2011cosmic} solve the linearised
Einstein--Boltzmann equations accurately and quickly on CPUs and remain the reference for new models and for the
accuracy of every other method, but they are not differentiable. A port of \camb\ to GPUs, \texttt{gCAMB}
\cite{storchi2026gcamb}, accelerates the computation of the spectra, but it is not differentiable either. The most successful way around this bottleneck has been
to accelerate or replace parts of the Boltzmann computation with emulators trained on its outputs, from neural networks
inside the Boltzmann code \cite{albers2019cosmicnet, gunther2022cosmicnet} to emulators of the final observables
\cite{fendt2007pico, auld2007cosmonet, spuriomancini2022cosmopower, nygaard2023connect, bolliet2024high, gunther2025ole}
and of the likelihood itself \cite{graff2012bambi, graff2014skynet, pellejero2020cosmological, to2023linna, elgammal2023gpry,
janken2026client}; emulators trained on simulations play the same role for the nonlinear matter
power spectrum \cite{angulo2021bacco, knabenhans2021euclidemulator2, moran2023miratitan}, and symbolic regression provides
analytic emulators of the linear and nonlinear matter power spectra \cite{bartlett2024precise, bartlett2024syrenhalofit,
sui2025syrennew}. Emulators built as neural networks
in differentiable frameworks, such as \texttt{CosmoPower-JAX} \cite{piras2023cosmopower}, also provide cheap gradients, and
together with differentiable likelihoods \cite{balkenhol2024candl} they enable gradient-based sampling \cite{gunther2025ole, bonici2024capse}: with
\texttt{CosmoPower-JAX}, a 157-parameter analysis of three Stage~IV surveys took about three days on three GPUs, against an
estimated two and a half million CPU core-hours or more for nested sampling with \texttt{PolyChord}
\cite{handley2015polychorda, handley2015polychordb} and \camb\ \cite{piras2023cosmopower}.

Emulators are the natural choice for most cosmological analyses \cite{bolliet2024high, jense2025complete}: recent analyses of,
for example, the data of ACT \cite{louis2025act, calabrese2025act}, SPT-3G \cite{balkenhol2023measurement, camphuis2026spt3g} and KiDS
\cite{wright2025kidslegacy} already use them, and
their continued development is critical to the success of the coming surveys. They are harder to
build when a model adds many parameters inside the Einstein--Boltzmann equations, since the training must cover the
parameter space of each model and prior, a cost that iterative or online training reduces but does not remove
\cite{nygaard2023connect, gunther2025ole}. Binned modified gravity is such a case: no emulator of the linear spectra
exists for $\mu$ and $\Sigma$ binned in redshift and scale. One could be trained \cite{yi2026emulating}, but it would be tied to one
choice of bins and of prior, and its accuracy over some forty inputs would itself have to be validated against a
posterior computed with a Boltzmann solver.

Several differentiable Einstein--Boltzmann codes have appeared in recent years. \texttt{DISCO-DJ} \cite{hahn2024disco}
solves the linear equations in \jax\ and demonstrates Fisher forecasts, while its Einstein--Boltzmann module,
\texttt{DISCO-EB} \cite{discoeb_v2_repo}, with the companion package \texttt{DISCO-CMB} \cite{disco_cmb} and the GPU
solvers of Ref.~\cite{modax2026}, computes differentiable CMB spectra for batches of cosmologies on GPUs. \texttt{ABCMB} \cite{zhou2026abcmb} is a differentiable CMB code in \jax, \texttt{SymBoltz.jl}
\cite{sletmoen2025symboltz} and \texttt{Bolt.jl} \cite{li2023bolt} obtain their derivatives by automatic
differentiation in \textsc{Julia}, and CLAX \cite{clax_repo} is a differentiable alternative to \class\ written in
\jax, which its fork CLAX-PT \cite{claxpt_repo, nguyen2026physics} extends with a one-loop perturbation-theory model of
galaxy clustering. Gradient-based inference is a stated motivation of all these codes, but to our knowledge no published analysis has yet sampled a
posterior with the Einstein--Boltzmann equations solved at every step: in the words of Ref.~\cite{sletmoen2025symboltz},
differentiable Boltzmann codes ``have yet to show use with gradient-based MCMC samplers''.

In this paper, we present \gravitax\ \cite{gravitax_repo}, a new Einstein--Boltzmann code written to be differentiated,
and we use it to show that such analyses are now possible. \gravitax\ computes the same observables as \camb\ and
\class, integrates batches of cosmologies on a GPU, and returns their exact derivatives, which give the gradient of a
likelihood at a cost that grows with the number of parameters inside the Einstein--Boltzmann equations, not with that of
the likelihood. It is built on
\gradsolve\ \cite{spuriomancini2026gradsolve}, a general library that solves batches of ordinary differential
equations, stiff or not, on GPUs together with their exact derivatives, of which \gravitax\ is the first application to the
Einstein--Boltzmann equations (Sec.~\ref{sec:gradsolve}). We compare it with the standard approach, Metropolis--Hastings sampling with
a Boltzmann code on CPUs, using the same simulated likelihood of a CMB experiment and Stage~IV 3$\times$2pt surveys.
The first analysis is in \lcdm, with 58 parameters for one Stage~IV survey and 158 for three. The second has $\mu$ and $\Sigma$ free in four bins of redshift and four of
scale each, for a total of 90 parameters.

Section~\ref{sec:method} describes the code, the solver library and the derivatives, and Sec.~\ref{sec:validation} validates
the spectra and derivatives over the whole prior volume. Section~\ref{sec:speed} compares
\gravitax\ with other differentiable codes near the \textit{Planck} 2018
cosmology. Section~\ref{sec:inference} describes the likelihood, the sampler and the
reference analyses, and Sections~\ref{sec:lcdm} and
\ref{sec:musigma} present the analyses in \lcdm\ and with binned $\mu$ and $\Sigma$, the second together with the modified-gravity
equations and the derivatives they require, and Sec.~\ref{sec:conclusions} concludes.

\section{Method}\label{sec:method}

\subsection{The code}\label{sec:code}
\gravitax\ is a new Einstein--Boltzmann code written in \jax\ \cite{bradbury2018jax}, a \textsc{Python} library that
computes derivatives of numerical programs automatically, vectorises them over batches of inputs and runs the same code
on CPUs and GPUs, so that all the outputs of \gravitax\ are differentiable functions of the cosmological parameters
and can be evaluated for many cosmologies at once. The code solves the linearised
Einstein--Boltzmann equations for the same physical system as \camb\ \cite{lewis2000efficient} and \class\
\cite{lesgourgues2011cosmic, blas2011cosmic}, which write them in different variables and with different
approximations; we refer to their papers and references for the derivation. \gravitax\ computes the same observables: the unlensed and lensed CMB spectra,
the lensing potential, and the linear and nonlinear matter power spectra. The linearised equations are written in the
synchronous gauge comoving with the cold dark matter, with the variables and conventions of \camb\
\cite{challinor1999cmb, lewis2002evolution}. For each Fourier mode, the state of the system contains the metric perturbations, the
density of the cold dark matter, the density and velocity of the baryons, and truncated hierarchies of multipoles for
the temperature and polarisation of the photons and for massless neutrinos \cite{ma1995cosmological}.

Massive neutrinos are followed at four comoving
momenta, with the nodes and weights of the quadrature of \camb\ \cite{lewis2002evolution}, each with its own hierarchy
of multipoles truncated at $\ell = 20$ with the closure of Ref.~\cite{ma1995cosmological}. On scales $k \geq 0.05\,\mathrm{Mpc}^{-1}$, once
$k\tau > 31$, the condition used by \class\ \cite{lesgourgues2011tram}, these hierarchies are replaced by the dispersive
fluid of Refs.~\cite{nascimento2023accurate, nasiri2026going}. At these wavenumbers the switch can fall before
recombination, where the fluid slightly changes the damping tail of the CMB spectra; the accurate setting
of Table~\ref{tab:config} therefore keeps the hierarchies, truncated at $\ell = 50$, to the present for the CMB, and uses
the fluid only above $k = 1\,\mathrm{Mpc}^{-1}$ for the matter power spectrum.

Recombination follows \texttt{RECFAST} \cite{seager1999new}, and reionisation the hyperbolic-tangent model of \camb\
\cite{lewis2008cosmological}. The CMB spectra follow from the line-of-sight integration \cite{seljak1996line}, their
lensing from the curved-sky correlation-function method \cite{challinor2005lensed}, and the nonlinear matter power
spectrum from \texttt{HMcode}, in its 2016 \cite{mead2015accurate, mead2016accurate} and 2020 \cite{mead2021hmcode}
versions, or from \texttt{HALOFIT} \cite{smith2003stable, takahashi2012revising}, with the correction for massive
neutrinos of Ref.~\cite{bird2012massive}. Modified gravity enters the same equations,
as described in Sec.~\ref{sec:mg} and Appendix~\ref{app:mgeq}.

For all the analyses of this paper, \gravitax\ integrates batches of cosmologies at once on GPUs with the solvers of
the \gradsolve\ library and computes the derivatives during the integration (Secs.~\ref{sec:gradsolve}, \ref{sec:deriv}
and \ref{sec:gpu}). A second route, convenient for single evaluations, integrates the same equations for one cosmology
at a time, on a CPU or a GPU, with the implicit solvers of \texttt{diffrax} \cite{kidger2021neural, kvaerno2004singly}.
The high-level interface of \gravitax\ follows that of \camb.

\subsection{The solver library}\label{sec:gradsolve}
\gradsolve\ is a general \jax\ library that solves large batches of ordinary differential equations, stiff or not, on
GPUs and returns the exact derivatives of the solutions with respect to the parameters. Nothing in it is specific to
cosmology: it has been tested on chaotic flows, chemical reaction networks, stellar orbits in a galactic halo and
equations with a neural network in the right-hand side \cite{spuriomancini2026gradsolve, spuriomancini2026differentiable}.
\gravitax\ is its first application to the Einstein--Boltzmann equations, with 60 to more than 200 variables for each Fourier mode
(Table~\ref{tab:config}). For cosmology, the derivatives give the gradient that HMC needs and the Fisher matrix without a
finite-difference step, and a batch can hold many cosmologies, to train and validate emulators or to run many chains at once.

The solver is fast because each trajectory, here one Fourier mode of one cosmology, is integrated with its own adaptive
steps by one GPU thread, or by a small group of threads for small batches, inside a single compiled program: no trajectory
waits for the steps of another, and nothing is launched step by step from the CPU. The derivatives are those of the
solution the solver returns, taken over the steps it actually chose (Sec.~\ref{sec:deriv}). The user writes only the
right-hand side of the equations, as a \textsc{Python} function. Stiff equations are solved with linearly implicit
Rosenbrock methods \cite{steinebach2023rodas5p}, with the Jacobian obtained from the right-hand side by automatic
differentiation. The methods, tests and benchmarks of the library are described in Ref.~\cite{spuriomancini2026gradsolve}.

\subsection{Exact derivatives}\label{sec:deriv}
To sample with HMC we need the derivative of the likelihood with respect to every parameter. \gravitax\ obtains it by
integrating, together with the perturbations, their derivatives with respect to the parameters that enter the
Einstein--Boltzmann equations. For every Fourier mode $k$ the code integrates $\mathbf{y}' = \mathbf{f}(\tau, \mathbf{y};
k, \boldsymbol{\theta}_\mathrm{B})$, where $\mathbf{y}$ collects the metric perturbations, the matter and the multipoles
of photons and neutrinos, and $\boldsymbol{\theta}_\mathrm{B}$ the parameters that enter the equations: in \lcdm\ only
$\omega_\mathrm{b}$, $\omega_\mathrm{c}$, $h$ and $\tau_\mathrm{reio}$, joined by the neutrino mass when neutrinos are
massive, and in modified gravity by the amplitudes of Eq.~\eqref{eq:bins} (Sec.~\ref{sec:mg}). The derivatives with respect to these parameters obey the sensitivity equations
\begin{equation}
\frac{d}{d\tau}\frac{\partial \mathbf{y}}{\partial \theta_a} = \frac{\partial \mathbf{f}}{\partial \mathbf{y}}\,
\frac{\partial \mathbf{y}}{\partial \theta_a} + \frac{\partial \mathbf{f}}{\partial \theta_a},
\label{eq:sens}
\end{equation}
which share the Jacobian $\partial\mathbf{f}/\partial\mathbf{y}$ that the implicit solver needs anyway. In practice, derivatives of spectra are usually computed by finite differences, whose error depends on the choice of
step and on the numerical noise of the code. The derivatives obtained here involve no step: they are the derivatives
of the spectra that the code actually computes, and are as accurate as the spectra themselves. We call them exact in
this sense. They also give the Fisher matrices of survey forecasts without the choice of a finite-difference step, and forecasting codes now compare the two routes \cite{casas2026cosmicjellyfish}. Modified gravity adds parameters inside the equations, and Sec.~\ref{sec:mgderiv} describes how their derivatives are obtained.
The parameters of an analysis therefore fall into two groups, whose derivatives are obtained in different ways. The
parameters that enter the Einstein--Boltzmann equations, four in \lcdm, are differentiated by integrating
Eq.~\eqref{eq:sens} together with the perturbations, at a cost that grows with their number. Everything that follows
the integration in \gravitax, namely the line-of-sight projection, the lensing of the CMB and \texttt{HMcode}, acts on a
few thousand numbers per cosmology and is differentiated by automatic differentiation in \jax. So is the rest of the likelihood computation, which we also write in \jax. The
primordial parameters $A_\mathrm{s}$ and $n_\mathrm{s}$ and all the nuisance parameters of the survey belong to this
second group, and the gradient with respect to all of them together costs only a small multiple of one evaluation of
the likelihood. The cost of the full gradient therefore grows with the four parameters inside the equations, and hardly
with the 158 of the likelihood.

\begin{figure*}[p]
\centering
\includegraphics[width=\textwidth,height=0.81\textheight,keepaspectratio]{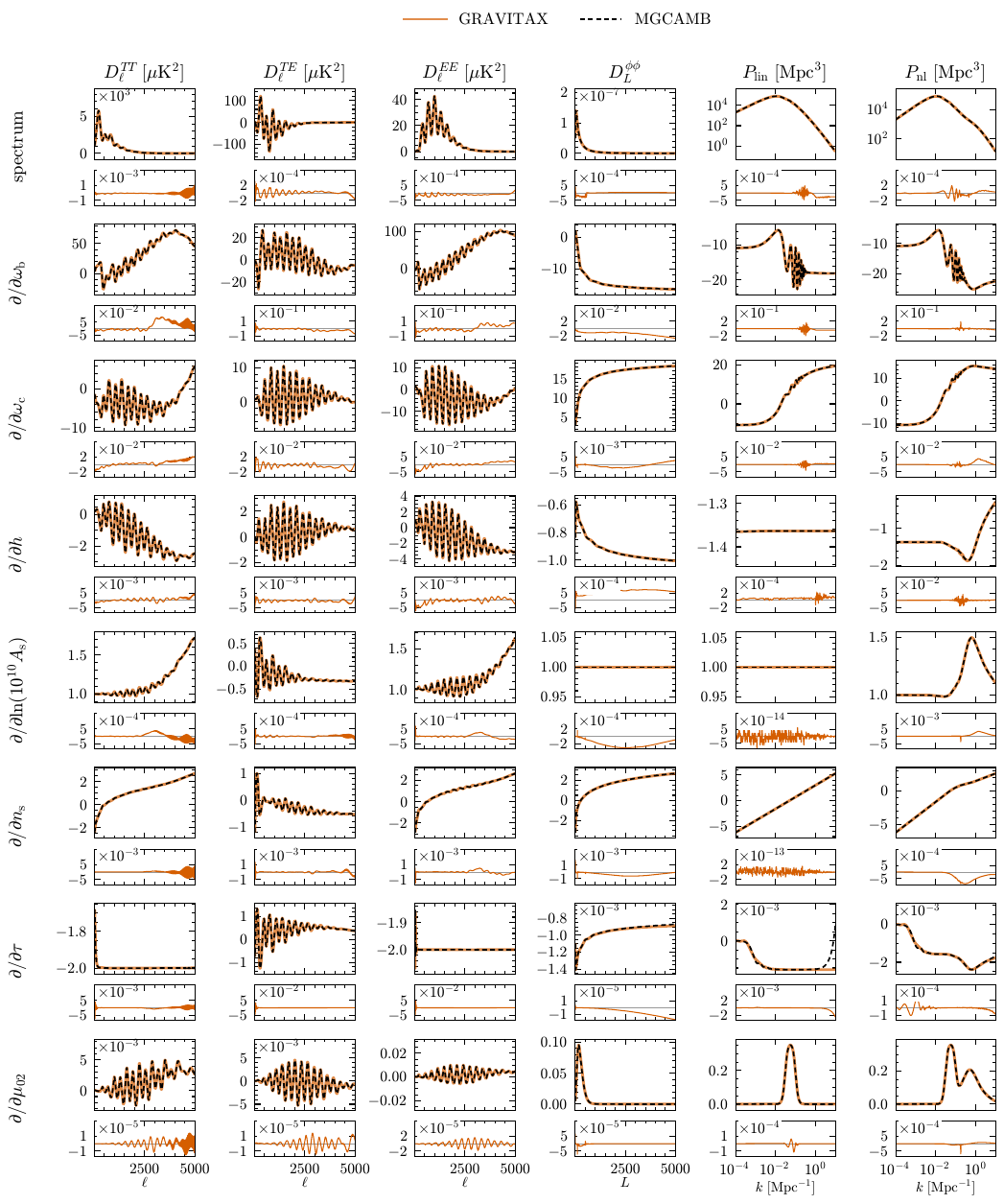}
\caption{Spectra (top row) and their exact derivatives computed by \gravitax\ (solid), compared with
finite differences of \mgcamb\ (dashed), at the fiducial cosmology of Table~\ref{tab:priors}. From left to right: the
lensed CMB temperature, cross and polarisation spectra at $30 \le \ell \le 5000$ and the spectrum of the lensing potential at $2 \le L \le 5000$,
and the linear and nonlinear (\texttt{HMcode}) matter power spectra at $z = 0$, with $D_\ell = \ell(\ell+1)C_\ell/2\pi$
and $D_L^{\phi\phi} = [L(L+1)]^2C_L^{\phi\phi}/2\pi$. The other rows show $\partial \ln X/\partial\theta$ with respect to the six \lcdm\ parameters and to $\mu_{02}$, the amplitude of one bin of $\mu$ (Sec.~\ref{sec:mg}); for $TE$, which changes sign,
$\bar D_\ell^{-1}\,\partial D_\ell^{TE}/\partial\theta$, $\bar D_\ell = (D_\ell^{TT}D_\ell^{EE})^{1/2}$. A factor $\times10^{n}$ at a
panel's top left multiplies its axis. Small panels: differences between the codes, relative for the spectra
and absolute for the derivatives.}
\label{fig:derivex}
\end{figure*}

Figure~\ref{fig:derivex} shows examples of these derivatives, with respect to the six \lcdm\ parameters and to the amplitude $\mu_{02}$ of one bin of the modified-gravity function $\mu$ (Sec.~\ref{sec:mg}), compared with finite differences of \mgcamb\ at the fiducial cosmology, with the CMB spectra to $\ell = 5000$. The spectra of the two codes differ by at most 0.11 per cent in the CMB and 0.05 per cent in the matter power spectra, and the derivatives with respect to the \lcdm\ parameters by at most 3.3 per cent of the largest derivative in each panel, apart from the derivatives of the matter power spectra with respect to $\tau_\mathrm{reio}$ (see below). The largest differences in TE, EE and $\phi\phi$ are those with respect to $\tau_\mathrm{reio}$, at the reionisation bump for TE and EE and, for $\phi\phi$, in a derivative of order $10^{-3}$, where \camb\ agrees with \gravitax; with respect to the other five \lcdm\ parameters the CMB derivatives differ by at most 0.4 per cent. The derivative with respect to $\mu_{02}$ differs by at most 0.31 per cent in the CMB spectra and 0.19 per cent in the matter power spectra. With respect to $\tau_\mathrm{reio}$, the matter power spectra change by less than 0.25 per cent per unit, and the finite differences of \mgcamb\ rise above $k \approx 1\,\mathrm{Mpc}^{-1}$. The spikes of the EE residuals near $\ell = 200$ sit at the deep minimum of that spectrum, where its logarithmic derivative is large and changes quickly. The derivatives with respect to the amplitudes of $\mu$ and $\Sigma$ are tested against finite differences in Appendix~\ref{app:fd}.

\subsection{Many cosmologies at once on a GPU}\label{sec:gpu}
In \gravitax, \gradsolve\ compiles the right-hand side of the equations and its sparse Jacobian into the stiff solver,
and each GPU thread integrates one Fourier mode of one cosmology together with its derivatives, Eq.~\eqref{eq:sens}.
Thousands of modes of many cosmologies are thus integrated in parallel. The full system is integrated from the earliest time with no
approximation: the stiff solver handles the tight coupling of photons and baryons directly, and the hierarchies of the
photons and of the massless neutrinos are integrated to the present, with no radiation-streaming or
ultra-relativistic-fluid approximation, so that every mode integrates the same system over the same interval. Massive
neutrinos are the one exception. For $k \geq 0.05\,\mathrm{Mpc}^{-1}$ the solver integrates their hierarchies up to
$k\tau = 31$, projects them on the GPU onto the variables of the fluid, and integrates the smaller system from there
to the present. The time of the switch depends on $k$ but not on the cosmology, so that the two integrations run as
two passes over the whole batch, and the derivatives cross the switch with no additional term. A second solver of the same kind integrates recombination; with derivatives, as in the chains, it and the rest of the stage that precedes the perturbations run on the CPU cores of the host. The
line-of-sight projection of the whole batch, which is linear in the sources, becomes a sequence of matrix products.
Table~\ref{tab:config} lists the numerical settings: the analysis setting, used for every analysis of this work, the accurate setting of Sec.~\ref{sec:validation}, and the balanced setting of release 1.0.0, used with its faster default setting for the comparison with other codes in
Sec.~\ref{sec:speed}.

\section{Accuracy}\label{sec:validation}

For two analyses to agree, the spectra of the two codes must differ by a small fraction of the statistical errors of the
data, wherever the sampler goes. We therefore test \gravitax\ on cosmologies drawn from a Latin hypercube over the
priors of our analyses (Table~\ref{tab:priors}), as for the emulators of Ref.~\cite{spuriomancini2022cosmopower}; for the matter power
spectrum, the redshift, between 0 and 3.6, and the two parameters of \texttt{HMcode} are further dimensions of the
hypercube. As the reference we use \camb~2.0.5 at high precision, with \texttt{AccuracyBoost} of 3 and, for the CMB, \texttt{lAccuracyBoost} of 2,
\texttt{lens\_potential\_accuracy} of 8 and multipoles computed to $\ell = 7000$, for both the CMB and the matter power
spectra: \gravitax\ follows the conventions of \camb\ and its implementation of \texttt{HMcode}, and the reference
analyses of Sec.~\ref{sec:inference} run \camb\ and \mgcamb. Against it we compare \gravitax\ and, for
scale, the two standard codes at the settings of our other references: \camb\ with \texttt{AccuracyBoost} of 2 and
\class~3.3.4 at its reference precision, \texttt{cl\_ref.pre}, made tighter as listed in Table~\ref{tab:config}. All codes
use \texttt{RECFAST} recombination with the same parameters, so that the comparison measures numerical errors rather than
differences in the physics of recombination. As an independent check, we also ran \class\ at a much higher precision for 159 cosmologies. At this precision the latest release of \class, 3.4.3, gives the same lensed CMB spectra to within
$5\times10^{-4}\,\sigma_\ell$, the same lensing potential to within $4\times10^{-4}\,\sigma_L$ and the same linear matter power
spectrum to one part in $10^6$. At its default precision, with \texttt{accurate\_lensing} switched on and
\texttt{num\_mu\_minus\_lmax} of 2000, it agrees with the reference to within $0.05\,\sigma_\ell$ in the CMB spectra up to
$\ell = 5000$ for 99 per cent of the cosmologies, a small fraction of the errors of the data, while running two orders of
magnitude faster than our \class\ references, so that analyses with \class\ need not raise its precision above the
default.

We measure differences between CMB spectra in units of the Gaussian errors of a CMB experiment with the noise and
beams of the Simons Observatory \cite{ade2019simons},
\begin{align}
\sigma_\ell^{XX} &= \sqrt{\frac{2}{(2\ell+1)f_\mathrm{sky}}}\;\hat C_\ell^{XX}, \nonumber\\
\sigma_\ell^{TE} &= \sqrt{\frac{(\hat C_\ell^{TE})^2 + \hat C_\ell^{TT}\hat C_\ell^{EE}}{(2\ell+1)f_\mathrm{sky}}},
\label{eq:sigmal}
\end{align}
for $XX = TT$ and $EE$, where $\hat C_\ell = C_\ell + N_\ell$, $f_\mathrm{sky} = 0.4$, and $N_\ell$ are the noise spectra of
the Simons Observatory at its goal sensitivity, from version 3.1 of its noise model \cite{ade2019simons, so_noise_models},
with its six frequency channels combined by minimum variance, the beams deconvolved and no noise in TE.
For the lensing potential we measure differences in units of
\begin{equation}
\sigma_L = \sqrt{\frac{2}{(2L+1)f_\mathrm{sky}}}\,\left(C_L^{\phi\phi} + N_L^{\phi\phi}\right),
\label{eq:sigmaL}
\end{equation}
where $N_L^{\phi\phi}$ is the noise of the minimum-variance iterative lensing reconstruction of the Simons Observatory at
its goal sensitivity, from the same noise model \cite{ade2019simons, so_noise_models}.

\begin{figure*}[tp]
\centering
\includegraphics[width=\textwidth]{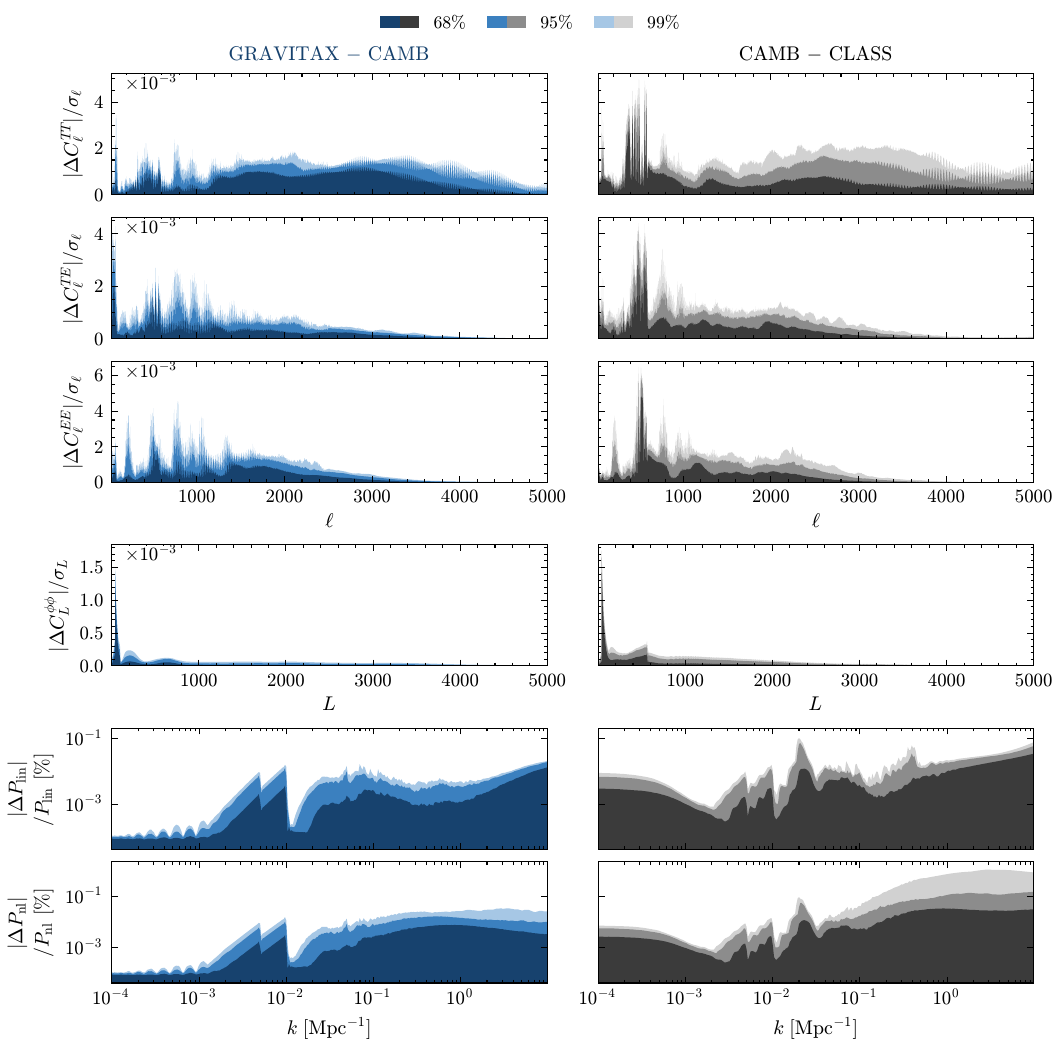}
\caption{Accuracy of the spectra of \gravitax\ at its accurate setting (Table~\ref{tab:config}), for cosmologies drawn from a
Latin hypercube over the priors of Table~\ref{tab:priors}. Left: differences between \gravitax\ and a precise run of
\camb~2.0.5 (\texttt{AccuracyBoost} 3, \texttt{lAccuracyBoost} 2, \texttt{lens\_potential\_accuracy} 8, lensing potential
in the Limber approximation above $L = 100$). Right, for scale: differences between \camb~2.0.5 at \texttt{AccuracyBoost} 2
and \class~3.3.4 at its reference precision, the settings of our other references (Table~\ref{tab:config}). Top four rows: absolute
differences of the lensed TT, TE and EE spectra, in units of $\sigma_\ell$ of Eq.~\eqref{eq:sigmal}, and of the lensing
potential, in units of $\sigma_L$ of Eq.~\eqref{eq:sigmaL}, for 446 cosmologies. Bottom two rows: absolute relative
differences of the linear and nonlinear matter power spectra, in per cent, for $10^{-4} \le k \le 10\,\mathrm{Mpc}^{-1}$, each cosmology at its own redshift between 0
and 3.6, for 562 cosmologies (linear) and 516 (nonlinear). In each panel the dark, medium and light areas enclose the 68th, 95th and 99th percentiles over the
cosmologies at each multipole or wavenumber, without smoothing. The narrow features below $\ell \approx 1000$ belong to the
precise run of \camb, which computes the spectra at a subset of the multipoles and interpolates in between; so do the ramps that end at $k = 0.005$ and $0.01\,\mathrm{Mpc}^{-1}$ in the
matter power spectra. The step of the lensing potential at $L = 40$ is where \gravitax\ switches to the Limber
approximation. Each row shares its vertical axis.}
\label{fig:acc}
\end{figure*}

Figure~\ref{fig:acc} shows the accurate setting of \gravitax\ (Table~\ref{tab:config}), with the CMB spectra to
$\ell = 5000$: on the left its differences from the reference, on the right, for scale, those between \camb\ and \class\
at the settings of our other references. In every band of multipoles, the 99th percentile of the difference of \gravitax\ is of the same size as that between \camb\ and
\class, or smaller, in the CMB spectra and in the lensing potential. Over $\ell \ge 30$ it is at most $0.0034\,\sigma_\ell$ in TT, $0.0043\,\sigma_\ell$ in TE,
$0.0046\,\sigma_\ell$ in EE and $0.0015\,\sigma_L$ in the lensing potential, a small fraction of the errors of any analysis.
In the median cosmology at $1600 \le \ell \le 3500$, the precise runs of \camb\ and \class\ differ by about $4\times10^{-5}$
of the TT and EE spectra, and \gravitax\ lies between them, $3\times10^{-5}$ from \camb\ and about $10^{-5}$ from
\class.

The matter power spectra show the same picture. Against the precise run of \camb, the linear spectrum of \gravitax\ differs
by at most 0.02 per cent at the 99th percentile up to $k = 10\,\mathrm{Mpc}^{-1}$, four to six times less than \camb\ and
\class\ differ from each other above $k \approx 0.01\,\mathrm{Mpc}^{-1}$, and the nonlinear spectrum by at most 0.034 per
cent. Given the same parameters of
\texttt{HMcode}, \camb\ and \class\ agree to 0.03 per cent in the nonlinear spectrum for the typical cosmology, but
differ by more than 0.5 per cent, and by up to 1.8 per cent, for about two per cent of the cosmologies above
$k = 0.1\,\mathrm{Mpc}^{-1}$.

The exact derivatives agree with central finite differences of the spectra of \gravitax\
itself, which is what HMC needs. The logarithmic derivative $\partial\ln C_\ell/\partial\ln\theta$ is the fractional change of a spectrum per fractional
change of a parameter: a value of 1 means that a change of $\theta$ by 1 per cent changes the spectrum by 1 per cent. For 99
per cent of the pairs of cosmology and parameter, the logarithmic derivatives differ by less than 0.0025 in the CMB spectra
to $\ell = 5000$ and by less than 0.01 in the matter power spectra
(Appendix~\ref{app:fd}).

\begin{figure*}[tp]
\centering
\includegraphics[width=\textwidth]{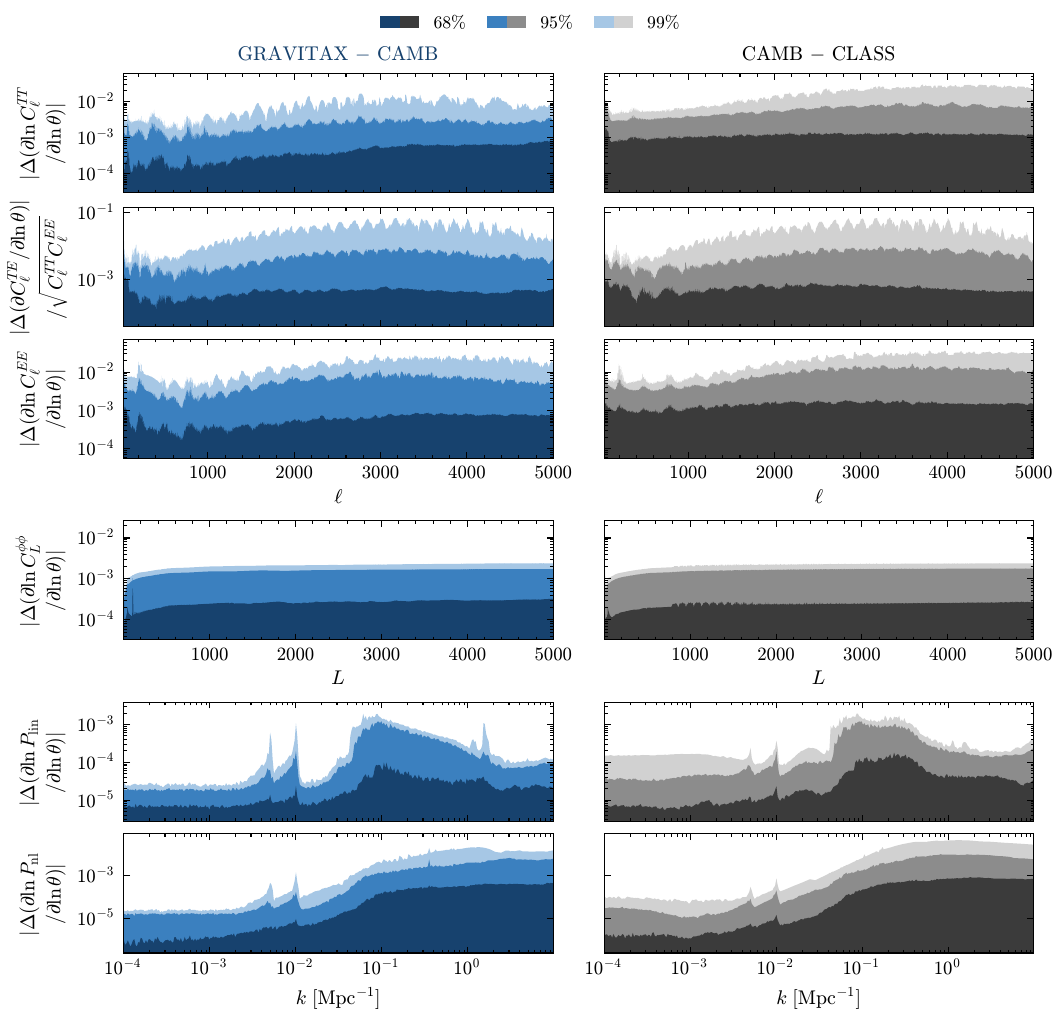}
\caption{Accuracy of the exact derivatives of \gravitax\ at 100 cosmologies of the hypercube of Fig.~\ref{fig:acc}, in the
form of Fig.~\ref{fig:acc}. Left: absolute differences between the logarithmic derivatives of \gravitax\ and those of
\camb~2.0.5. Right, for scale: absolute differences between central finite differences of \camb\ and of \class~3.3.4 at the
same steps.
The shaded areas enclose the 68th, 95th and 99th percentiles over all pairs of cosmology and parameter at each multipole or
wavenumber; for TE, $\partial C_\ell^{TE}/\partial\ln\theta$ is divided by $(C_\ell^{TT}C_\ell^{EE})^{1/2}$. Top four rows:
lensed TT, TE and EE spectra and lensing potential to $\ell = 5000$ ($L = 5000$), for the six \lcdm\ parameters, with
\gravitax\ at its analysis setting with the CMB spectra to $\ell = 5000$ (Table~\ref{tab:config}) and \camb\ by central finite
differences at its chosen step (\texttt{AccuracyBoost} and \texttt{lAccuracyBoost} of 2, \texttt{lSampleBoost} of 10).
Bottom two rows: linear and nonlinear matter power spectra for $10^{-4} \le k \le 10\,\mathrm{Mpc}^{-1}$, each cosmology at
its own redshift, with \gravitax\ at its accurate setting and \camb\ extrapolated to zero step from finite differences at
three steps; the parameters are $\omega_\mathrm{b}$, $\omega_\mathrm{c}$, $h$, $n_\mathrm{s}$ and $\ln(10^{10}A_\mathrm{s})$
for the linear spectrum and, for the nonlinear one (\texttt{HMcode}), these together with $c_\mathrm{min}$ and
$\eta_0$. The narrow features at $k = 0.005$ and $0.01\,\mathrm{Mpc}^{-1}$, where the wavenumber sampling of \camb\ resets, and near
$k = 1.6\,\mathrm{Mpc}^{-1}$, in its derivative with respect to $h$, belong to the references of \camb. Each row shares its vertical axis.}
\label{fig:accderivcamb}
\end{figure*}

Figure~\ref{fig:accderivcamb} compares the derivatives of \gravitax\ with those of \camb~2.0.5 at 100 of these
cosmologies, in the form of Fig.~\ref{fig:acc}: the left column shows the differences between \gravitax\ and \camb, the
right column those between central finite differences of \camb\ and \class~3.3.4 at the same steps. In every band of
multipoles, the 99th percentile of the difference between \gravitax\ and \camb\ is of the same size as that between \camb\ and
\class, or smaller. For the matter power spectra, with \gravitax\ at its accurate
setting, the reference is the derivative of \camb\ extrapolated to zero step from finite differences at three steps, which
removes the error of the step that \camb\ and \class\ share. Above $k \approx 0.01\,\mathrm{Mpc}^{-1}$ the differences of
\gravitax\ stay below those between \camb\ and \class, apart from a narrow feature near $k = 1.6\,\mathrm{Mpc}^{-1}$ that belongs to the derivative of
\camb\ with respect to $h$, against which \gravitax\ and \class\ agree; below, the narrow features at $k = 0.005$ and
$0.01\,\mathrm{Mpc}^{-1}$ also belong to the references of \camb.

\section{Comparison with other differentiable codes}\label{sec:speed}

\squeezetable
\begin{table*}[tp]
\caption{Accuracy and cost of the differentiable codes that compute lensed CMB spectra. Errors: the largest relative
difference, in per cent, from \class~3.3.4 at its reference precision over 64 cosmologies in a box of $\pm2\sigma$ around the
\textit{Planck} 2018 means. Times: per cosmology on one H200 GPU, for batches of $B$ other cosmologies from the same box. CMB: the lensed TT, EE and
TE spectra and $C_L^{\phi\phi}$, with errors at $30 \le \ell < 2000$ (TE divided by $(C_\ell^{TT} C_\ell^{EE})^{1/2}$) against
\class\ with the recombination model of each code (\texttt{HyRec} \cite{alihaimoud2011hyrec, lee2020hyrec2} for \texttt{ABCMB},
\texttt{RECFAST} for the others), and times to $\ell = 2500$ with derivatives with respect to $\omega_\mathrm{b}$,
$\omega_\mathrm{c}$, $h$, $\ln(10^{10}A_\mathrm{s})$ and $n_\mathrm{s}$ (and $\tau_\mathrm{reio}$ for \texttt{ABCMB}). $P(k)$:
the linear spectrum of cold dark matter and baryons at $z = 0$ for $k \le 1\,\mathrm{Mpc}^{-1}$, with two errors: the largest $|P/P_\mathrm{ref} - 1|$, in per cent, and the largest absolute difference of $\partial \ln P / \partial \ln
\theta$ from central finite differences of \camb. \texttt{DISCO-EB} holds $z_\mathrm{reio}$ rather than $\tau_\mathrm{reio}$
fixed; for $\partial \ln P / \partial h$ alone both codes have errors of $0.8 \times 10^{-3}$, the precision of the
references. Codes: \texttt{DISCO-EB}~2.5.0 \cite{discoeb_v2_repo} with \texttt{DISCO-CMB}~0.2 \cite{disco_cmb}, \gravitax~1.0.0, \texttt{ABCMB}~0.4.1 \cite{zhou2026abcmb} and CLAX at commit 6ff13037 \cite{clax_repo}. The rows come in pairs of equal accuracy (Sec.~\ref{sec:speed}): the default settings of the two codes; the most accurate setting of \texttt{DISCO-EB} that we found and the balanced setting of \gravitax; and, for $P(k)$, the documented setting of \texttt{DISCO-EB}, that of its own $P(k)$ example, and the default setting of \gravitax. At the default setting of \gravitax, the derivatives of the CMB spectra are computed with errors no larger than those listed. ``Memory'': the batch did not fit in the memory of the GPU; ``--'': not measured; CLAX runs one cosmology at a time through its public interface.}
\label{tab:speed}
\setlength{\tabcolsep}{2.8pt}
\renewcommand{\arraystretch}{0.92}
\begin{ruledtabular}
\begin{tabular}{llrrrrrrrrrrrr}
 & & \multicolumn{4}{c}{largest error over} & \multicolumn{8}{c}{time per cosmology on one GPU (ms)} \\
 & & \multicolumn{4}{c}{64 cosmologies (\%)} & \multicolumn{4}{c}{spectra} & \multicolumn{4}{c}{spectra and derivatives} \\
Code & Setting & TT & EE & TE & $\phi\phi$ & $B=1$ & 16 & 128 & 512 & $B=1$ & 16 & 128 & 512 \\
\hline
\multicolumn{14}{l}{CMB} \\
\texttt{DISCO-EB} & default & 0.197 & 0.314 & 0.181 & 0.160 & 78.9 & 5.92 & 1.41 & 0.865 & 586 & 39.9 & 13.1 & 10.5 \\
\gravitax & default & 0.189 & 0.275 & 0.101 & 0.062 & 32.0 & 2.27 & 0.758 & 0.613 & 194 & 29.5 & 12.5 & 10.0 \\
\addlinespace
\texttt{DISCO-EB} & most accurate & 0.065 & 0.124 & 0.099 & 0.085 & 215 & 19.0 & 7.43 & 6.22 & 1630 & 146 & 96.0 & memory \\
\gravitax & balanced & 0.041 & 0.106 & 0.093 & 0.056 & 117 & 14.9 & 4.22 & 3.62 & 750 & 83.8 & 50.0 & 47.3 \\
\addlinespace
\texttt{ABCMB} & default & 0.051 & 0.23 & 0.17 & 0.075 & 4790 & 1480 & memory & memory & 10800 & 6910 & memory & memory \\
CLAX & \texttt{planck\_cl} & 0.39 & 0.87 & 0.21 & 1.5 & 79900 & -- & -- & -- & -- & -- & -- & -- \\
\hline
\multicolumn{2}{l}{$P(k)$} & \multicolumn{2}{c}{$P$ (\%)} & \multicolumn{2}{c}{$\partial\ln P/\partial\ln\theta$} & \multicolumn{8}{l}{} \\
\texttt{DISCO-EB} & documented & \multicolumn{2}{c}{0.369} & \multicolumn{2}{c}{0.0038} & 18.6 & 1.26 & 0.425 & 0.286 & 211 & 21.9 & 8.15 & 7.13 \\
\gravitax & default & \multicolumn{2}{c}{0.125} & \multicolumn{2}{c}{0.0016} & 11.8 & 1.07 & 0.385 & 0.245 & 138 & 19.2 & 7.36 & 5.48 \\
\end{tabular}
\end{ruledtabular}
\end{table*}

A chain needs many thousands of gradient evaluations, so the cost of one evaluation sets the wall-clock time of an analysis,
and a fast evaluation helps only if it is accurate enough for the data. We therefore compare both the accuracy and the cost
of \gravitax\ (Table~\ref{tab:speed}) with those of the other differentiable codes that compute lensed CMB spectra, on one
H200 GPU. The errors are over the same 64 cosmologies for every code, drawn from a box of $\pm2\sigma$ around the
\textit{Planck} 2018 means for TT,TE,EE+lowE+lensing \cite{planck2018parameters}, with every output compared with \class\ at
its reference precision. The times are over batches of $B$ other cosmologies from the same box, the same batches for every
code. We
use the latest releases of \texttt{DISCO-EB}, 2.5.0 \cite{discoeb_v2_repo}, which solves its equations with the
\texttt{modax} library \cite{modax2026}, and of \texttt{DISCO-CMB}, 0.2.0 and 0.2.1 \cite{disco_cmb}, which give the same spectra.

Accuracy and speed trade against each other, so we compare the codes at equal accuracy in two ways. First, at the accuracy
of the defaults of \texttt{DISCO-EB}, we run \gravitax\ with its default setting. This setting loosens the solver tolerances,
samples the multipoles more coarsely and lowers the precision in parts of the solver and of the line-of-sight projection.
We choose these options so that no error is larger than that of \texttt{DISCO-EB}. Second, at the accuracy of the balanced
setting of \gravitax, we compare with the most accurate setting of \texttt{DISCO-EB} that we found, as no public setting
reaches that accuracy. It has solver tolerances of $10^{-6}$, hierarchies to $\ell = 40$, five momentum bins, 384
wavenumbers and tables in double precision. This setting is still less accurate than the balanced setting of \gravitax\ in every
spectrum. Times are compared only within one comparison.

At the accuracy of the defaults of \texttt{DISCO-EB}, \gravitax\ is the faster code in every cell of Table~\ref{tab:speed}, for the
CMB spectra and their derivatives and for the matter power spectrum and its
derivatives. The advantage is largest for small batches, up to a factor of three, and shrinks for large batches, where both
codes fill the GPU; in two cells the difference is about 5 per cent, comparable to the scatter between repeated runs. For the matter power spectrum and its
derivatives, the errors of \gravitax\ are also two to three times smaller than those of \texttt{DISCO-EB} at its documented
setting.

At the accuracy of the balanced setting of \gravitax, against the most accurate setting of \texttt{DISCO-EB},
\gravitax\ is again the faster code at every batch size timed, by 1.3 to 2.2 times. \texttt{ABCMB}, at a similar accuracy, is
fifteen to a hundred times slower than \gravitax\ and runs out of memory for large batches, and CLAX, which runs one cosmology at a time through its public interface, is several
hundred times slower.

In
Table~\ref{tab:speed} both codes differentiate with respect to the same five parameters, $\omega_\mathrm{b}$,
$\omega_\mathrm{c}$, $h$, $\ln(10^{10}A_\mathrm{s})$ and $n_\mathrm{s}$, with the redshift of reionisation held fixed in
\texttt{DISCO-CMB} and $\tau_\mathrm{reio}$ in \gravitax.

The times of \gravitax\ are medians over three runs of repeated calls after a first call that compiles, and those of
\texttt{DISCO-EB} the fastest repeated call in any of our runs.

The analyses of this work assume massless neutrinos, but \gravitax\ also evolves massive ones (Sec.~\ref{sec:code}).
Appendix~\ref{app:mnu} gives its accuracy over 446 cosmologies with the sum of the masses between 0.06 and 0.30\,eV.

\section{Likelihood, sampler and reference analyses}\label{sec:inference}
The likelihood is an idealised benchmark built from public specifications. Its CMB part contains the lensed temperature
and polarisation spectra of a simulated experiment with the noise and beams of the Simons Observatory
\cite{ade2019simons}, with a Gaussian prior on $\tau_\mathrm{reio}$ \cite{planck2018parameters} and without foreground or calibration
parameters. Its survey part
contains the cosmic shear, galaxy--galaxy lensing and clustering spectra of a Stage~IV survey of
Ref.~\cite{piras2023cosmopower} in ten tomographic bins, with an intrinsic-alignment amplitude \cite{hirata2004intrinsic, bridle2007dark}, a galaxy bias, a shear
calibration, and a redshift shift for the sources and one for the lenses, in each bin. The CMB part uses the lensed TT, TE and EE spectra, and the survey part 30 logarithmic bins in multipole between 30 and 3000. The data are noiseless
spectra computed with \camb~2.0.5 at the posterior means of \textit{Planck} 2018 for TT,TE,EE+lowE+lensing+BAO
\cite{planck2018parameters}, with $\tau_\mathrm{reio}$ from TT,TE,EE+lowE+lensing; all analyses assume massless neutrinos.

With one survey the likelihood has 58
parameters: six cosmological parameters, the two baryonic parameters of \texttt{HMcode} \cite{mead2015accurate, mead2016accurate} used in Ref.~\cite{piras2023cosmopower}, $c_\mathrm{min}$ and $\eta_0$,
and 50 nuisance parameters. The other two surveys of Ref.~\cite{piras2023cosmopower}, each with its own nuisance
parameters, bring the total to 158. This is one more than in the 157-parameter emulator-based analysis of the same three surveys in Ref.~\cite{piras2023cosmopower}, our closest point of comparison, which
has no CMB experiment and so does not vary $\tau_\mathrm{reio}$. Table~\ref{tab:priors} lists all parameters with their fiducial values and priors. The likelihood is written in \jax\ (Sec.~\ref{sec:deriv}), so that automatic differentiation
carries the derivatives of \gravitax\ through it to all parameters.

\squeezetable
\begin{table}
\caption{Parameters of the likelihood, with their fiducial values, at which the simulated data are computed, and their
priors: $\mathcal{U}(a, b)$ is uniform between $a$ and $b$, and $\mathcal{N}(\bar x, \sigma)$ Gaussian with mean $\bar x$ and
standard deviation $\sigma$. S1, S2 and S3 are the three surveys of Ref.~\cite{piras2023cosmopower}; the analyses with 58
and 90 parameters use S1, that with 158 parameters all three, and only that with 90 parameters the amplitudes of $\mu$
and $\Sigma$. Fixed: no massive neutrinos, $N_\mathrm{eff} = 3.044$, $Y_\mathrm{He} = 0.245$, $T_\mathrm{CMB} = 2.7255\,\mathrm{K}$,
pivot scale $0.05\,\mathrm{Mpc}^{-1}$. The redshift shifts are those of the sources
and of the lenses.}
\label{tab:priors}
\begin{ruledtabular}
\begin{tabular}{lll}
Parameter & Fiducial & Prior \\
\hline
$\omega_\mathrm{b}$ & 0.02242 & $\mathcal{U}(0.01875, 0.02625)$ \\
$\omega_\mathrm{c}$ & 0.11933 & $\mathcal{U}(0.05, 0.255)$ \\
$h$ & 0.6766 & $\mathcal{U}(0.64, 0.82)$ \\
$n_\mathrm{s}$ & 0.9665 & $\mathcal{U}(0.84, 1.1)$ \\
$\ln(10^{10}A_\mathrm{s})$ & 3.047 & $\mathcal{U}(1.61, 3.91)$ \\
$\tau_\mathrm{reio}$ & 0.0544 & $\mathcal{N}(0.0544, 0.0073)$ \\
$c_\mathrm{min}$ (\texttt{HMcode}) & 2.6 & $\mathcal{U}(2, 4)$ \\
$\eta_0$ (\texttt{HMcode}) & 0.7 & $\mathcal{U}(0.5, 1)$ \\
$\mu_{ij}$, $\Sigma_{ij}$ (32) & 0 & $\mathcal{N}(0, 0.3)$ \\
\hline
\multicolumn{3}{l}{Nuisance parameters, in each tomographic bin $i = 1, \dots, 10$} \\
Intrinsic alignment, S1 & $1 - 0.1\,i$ & $\mathcal{U}(-6, 6)$ \\
Intrinsic alignment, S2 & $6.45 - 0.5\,i$ & $\mathcal{U}(0, 10)$ \\
Intrinsic alignment, S3 & $1.1 - 0.1\,i$ & $\mathcal{U}(0, 6)$ \\
Galaxy bias, S1 & 1 & $\mathcal{U}(0.1, 5)$ \\
Galaxy bias, S2 & $1.2 + 0.1\,i$ & $\mathcal{U}(0.8, 3)$ \\
Galaxy bias, S3 & $1.25 + 0.05\,i$ & $\mathcal{U}(0.8, 3)$ \\
Shear calibration, S1 & 0.01 & $\mathcal{N}(0.01, 0.02)$ \\
Shear calibration, S2 & 0 & $\mathcal{N}(0, 0.002)$ \\
Shear calibration, S3 & 0 & $\mathcal{N}(0, 0.003)$ \\
Redshift shifts, S1 & 0 & $\mathcal{N}(0, 10^{-4})$ \\
Redshift shifts, S2 and S3 & 0 & $\mathcal{N}(0, 10^{-3})$ \\
\end{tabular}
\end{ruledtabular}
\end{table}

\gravitax\ evaluates the likelihood and its gradient for 16 chains at once, as one batch on one H200 GPU, and we run 32
chains in total. We sample with ChEES-HMC \cite{hoffman2021adaptive}, an adaptive variant of HMC in
which all chains take the same number of steps along their trajectories, so that the batch never waits for its slowest
chain, as implemented in \texttt{BlackJAX} \cite{cabezas2024blackjax}. The mass matrix is the curvature of the
log-posterior at the fiducial point, computed with the derivatives of the code. The chains stop when the rank-normalised
$\hat R$ \cite{vehtari2021rank} falls below 1.01 and the effective sample size passes fixed thresholds for every
parameter.

The reference analyses sample the same likelihood with Metropolis--Hastings in \texttt{Cobaya}
\cite{torrado2021cobaya, lewis2002cosmological}, with fast--slow dragging \cite{neal2005dragging, lewis2013efficient}, the standard way of sampling such
likelihoods on CPUs: with \camb~2.0.5 in \lcdm, and with \mgcamb\ (commit \texttt{cb1a03e} of the public repository, built on \camb~1.5.2) for modified gravity, in
\texttt{Cobaya}~3.6.2. Both Boltzmann codes run at increased accuracy (\texttt{AccuracyBoost} and \texttt{lAccuracyBoost} of 2, \texttt{lens\_potential\_accuracy} of 1
and wavenumbers up to $105\,\mathrm{Mpc}^{-1}$), so that their numerical errors stay far below the differences between posteriors that we test for; \gravitax\
runs, likewise, with solver tolerances ten times tighter than its default (Table~\ref{tab:config}). For the binned $\mu$ and $\Sigma$ of Eq.~\eqref{eq:bins} we
extended \mgcamb\ with a short patch that implements the same bins and caches their values; the patch is available from the author on request. Every reference chain starts from a Fisher-type
estimate of the posterior covariance, learns the proposal while sampling, and stops under the same kind
of criterion as the HMC chains. We compare two posteriors through the means and widths of their marginals.

\section{\texorpdfstring{\lcdm}{LCDM} with 158 parameters}\label{sec:lcdm}

\begin{figure*}[tp]
\centering
\includegraphics[width=\textwidth]{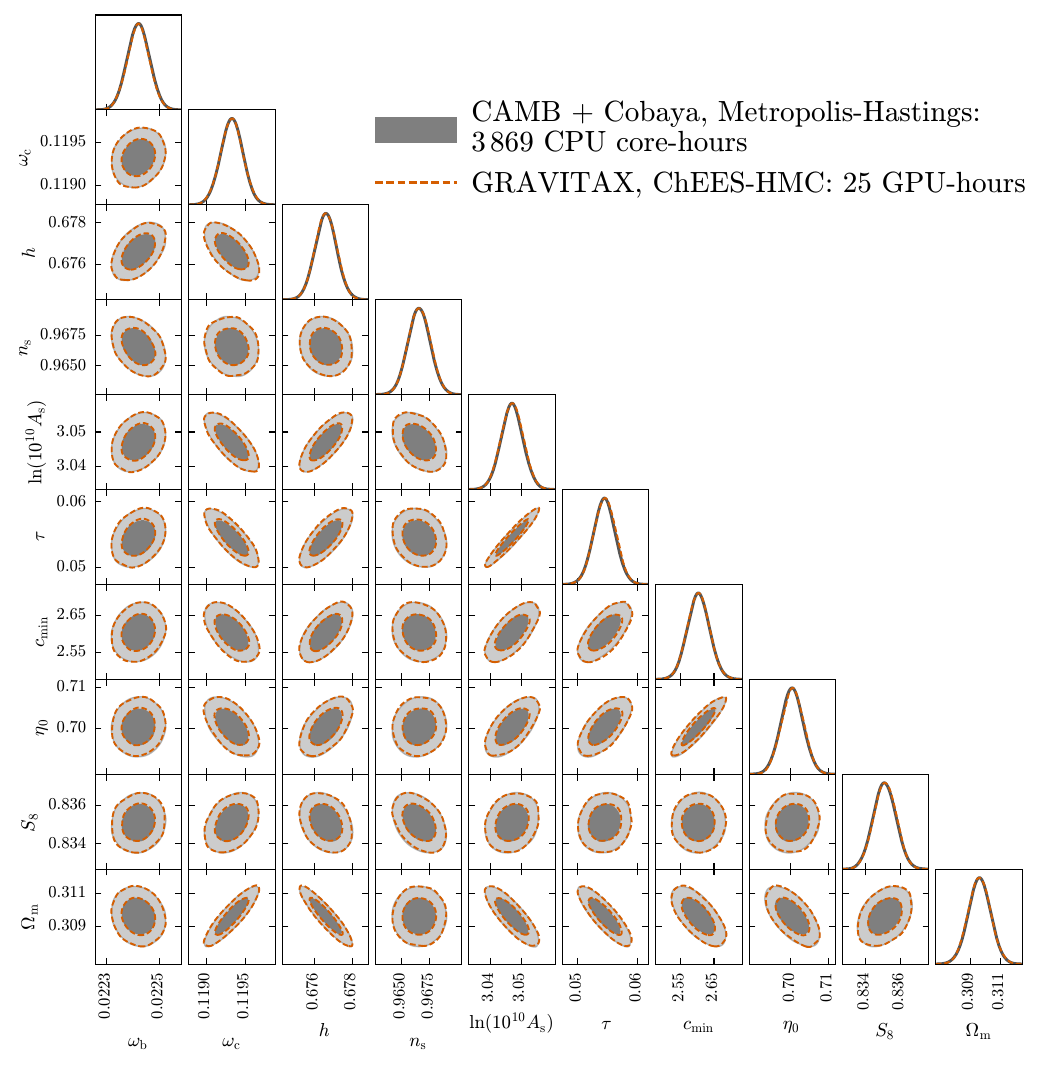}
\caption{Marginalised posteriors of the six cosmological parameters, the two baryonic parameters of \texttt{HMcode},
$S_8 = \sigma_8(\Omega_\mathrm{m}/0.3)^{1/2}$ and $\Omega_\mathrm{m}$, from the 158-parameter likelihood of a simulated CMB experiment and three Stage~IV
3$\times$2pt surveys. Dashed lines: HMC with \gravitax\ solving the Einstein--Boltzmann equations at every step. Grey,
filled: Metropolis--Hastings with \camb\ in \texttt{Cobaya}, on the same likelihood. The legend gives the total cost of
each set of chains, warm-up and burn-in included (Table~\ref{tab:cost}).}
\label{fig:lcdm}
\end{figure*}

We first test the method in \lcdm\ with three Stage~IV surveys.
Figure~\ref{fig:lcdm} compares the posteriors of the cosmological and baryonic parameters obtained from the
158-parameter likelihood with \gravitax\ and HMC, and with \camb\ and \texttt{Cobaya}. The two sets of contours lie on
top of each other, including the narrow degeneracies that the CMB leaves along the angular size of the sound horizon and
along $A_\mathrm{s}e^{-2\tau_\mathrm{reio}}$ (broken by the prior on $\tau_\mathrm{reio}$, the lensing of the CMB and the surveys) and the
strong correlation between the two baryonic parameters of \texttt{HMcode}. Every marginal mean agrees within 0.07
standard deviations and every width within 5 per cent, for the cosmological and baryonic parameters as well as for the nuisance parameters
that the data constrain, and the agreement is the same with one survey and 58 parameters (not shown).

We repeated the comparison with \texttt{HMcode}-2020 \cite{mead2021hmcode}, whose single feedback parameter
$\log_{10}T_\mathrm{AGN}$ replaces $c_\mathrm{min}$ and $\eta_0$, with a uniform prior between 7.3 and 8.3 and simulated
data regenerated with \camb~2.0.5 at 7.8. With one survey (57 parameters), every marginal mean agrees within a tenth of a standard deviation, $S_8$ and $\log_{10}T_\mathrm{AGN}$ included, and every width within 3.2 per cent. With all three surveys (157 parameters), the means agree within 0.15
standard deviations and the widths within 3.5 per cent. The largest offsets, in $\tau_\mathrm{reio}$, $S_8$ and $\log_{10}T_\mathrm{AGN}$, are of similar size in absolute terms as with one survey; they are larger in units of the standard deviation because the posterior is 1.5 to 3.3 times narrower.

\begin{table*}[tp]
\caption{Cost of the posteriors of this work. Effective samples: the smallest bulk effective sample size of the eight
cosmological and baryonic parameters, from \texttt{ArviZ} \cite{kumar2019arviz} for each chain and summed over the
chains, with the same estimator for every column. A Boltzmann evaluation is one cosmology; every evaluation of
\gravitax\ returns the likelihood and its gradient, computed in batches of 16 cosmologies. Evaluations and hours include the warm-up of the
HMC chains and the burn-in of the references. GPU-hours do not count the CPU cores of the host, about ten for each GPU,
which run the stage before the perturbations. The cost of a step of the references is the median time of a step of ten
single-threaded processes run together on an otherwise idle AMD EPYC 9745, measured in the same way for \camb\ and for
\mgcamb; their totals are the number of steps times this cost. The CPU cores listed are those the reference chains ran on: 64 single-threaded chains for \camb, 14 chains on 16 threads each for \mgcamb. The \mgcamb\ reference runs our extension of the code to the bins of $\mu$ and
$\Sigma$ (Sec.~\ref{sec:inference}).}
\label{tab:cost}
\begin{ruledtabular}
\begin{tabular}{lrrrrrr}
 & \multicolumn{4}{c}{\lcdm} & \multicolumn{2}{c}{$\mu$ and $\Sigma$} \\
 & \multicolumn{2}{c}{58 parameters} & \multicolumn{2}{c}{158 parameters} & \multicolumn{2}{c}{90 parameters} \\
 & \gravitax & \camb & \gravitax & \camb & \gravitax & \mgcamb \\
\hline
Sampler & HMC & \texttt{Cobaya} & HMC & \texttt{Cobaya} & HMC & \texttt{Cobaya} \\
Hardware & H200 GPU & 64 CPU cores & H200 GPU & 64 CPU cores & H200 GPU & 224 CPU cores \\
Boltzmann evaluations & 79\,952 & 333\,496 & 108\,000 & 314\,954 & 92\,688 & 851\,372 \\
Likelihood evaluations & 79\,952 & $1.21\times10^{8}$ & 108\,000 & $2.29\times10^{8}$ & 92\,688 & $3.72\times10^{7}$ \\
Effective samples & 14\,276 & 8\,993 & 14\,079 & 8\,186 & 10\,700 & 3\,590 \\
Cost per evaluation & 0.83 GPU-s & 36.4 core-s & 0.83 GPU-s & 44.2 core-s & 1.09 GPU-s & 84.8 core-s \\
Total & 18.5 GPU-h & 3\,372 core-h & 25.0 GPU-h & 3\,869 core-h & 28.0 GPU-h & 20\,051 core-h \\
Per 1000 effective samples & 1.29 GPU-h & 375 core-h & 1.77 GPU-h & 473 core-h & 2.62 GPU-h & 5\,585 core-h \\
\end{tabular}
\end{ruledtabular}
\end{table*}

The main gain is in cost (Table~\ref{tab:cost}). Per effective sample, one GPU-hour of the gradient-based chains does
the work of about 270 to 290 CPU core-hours of Metropolis--Hastings, with 158 as with 58 parameters. In
wall-clock time, the 158-parameter HMC chains needed 25 GPU-hours, about a day on a single GPU, while the reference chains would
need at least two and a half days on a 64-core node. An HMC step costs more
than a Metropolis step but carries much more information: the \gravitax\ chains turn a tenth to a fifth of their
likelihood evaluations into effective samples, against a few per cent of the evaluations of \camb\ in the reference chains.

The cost of an evaluation hardly depends on the number of parameters of the likelihood (Sec.~\ref{sec:deriv}): it is the same with 158
parameters as with 58, because the hundred additional nuisance parameters enter only after the Einstein--Boltzmann
equations have been solved. An evaluation in the
chains, at the analysis setting, returns the likelihood and its gradient with respect to all parameters
in about 0.8 GPU-seconds per cosmology. The
analysis setting is built for accuracy over the whole prior of Table~\ref{tab:priors}, which is about forty times wider
in $\omega_\mathrm{c}$ than the region allowed by current data; analyses with narrower priors could use the faster default
setting of Sec.~\ref{sec:speed} and run faster still. The three days on three GPUs of the emulator-based analysis of the same three surveys
\cite{piras2023cosmopower} came from another sampler and earlier GPUs, and cannot be compared directly with
Table~\ref{tab:cost}; per call, an emulator is much cheaper than a solution of the Einstein--Boltzmann equations.

\section{Modified gravity in bins of redshift and scale}\label{sec:musigma}

Sections~\ref{sec:validation}--\ref{sec:lcdm} test \gravitax\ in general relativity. This section adds modified gravity: the parametrisation of $\mu$ and $\Sigma$ (Sec.~\ref{sec:mg}), the derivatives and integration steps that its bins require (Sec.~\ref{sec:mgderiv}), and the sampling of the resulting posterior.

\subsection{Modified gravity in time and scale}\label{sec:mg}
In the conformal Newtonian gauge, with line element $ds^2 = a^2[-(1+2\Psi)\,d\tau^2 + (1-2\Phi)\,d\mathbf{x}^2]$, we
write the two modified Einstein equations as
\begin{equation}
k^2\Psi = -\frac{\mu}{2}\,(D + 2P), \qquad k^2(\Phi+\Psi) = -\Sigma\,(D + P),
\label{eq:musigma}
\end{equation}
where $D$ is the comoving density perturbation summed over all species and $P$ the corresponding anisotropic stress,
both multiplied by $8\pi G a^2\rho$, as in \mgcamb\ \cite{zhao2009searching, hojjati2011testing, zucca2019mgcamb, wang2023mgcamb}. Non-relativistic matter
responds to $\Psi$ alone, so that $\mu$ changes the rate at which structure grows, while light responds to the Weyl
potential $\Phi + \Psi$, so that $\Sigma$ changes its deflection and, with it, cosmic shear, galaxy--galaxy lensing, the
lensing of the CMB and the integrated Sachs--Wolfe (ISW) effect. Different probes are therefore sensitive to different
combinations of the two functions. Cosmic shear depends on two powers of $\Sigma$ and on the growth controlled by
$\mu$, galaxy--galaxy lensing on one power of $\Sigma$ and on the galaxy bias, and galaxy clustering on the growth and
the bias alone, so that their combination separates $\mu$ from $\Sigma$; the lensing of the CMB adds a probe of
$\Sigma$ at higher redshift.

Following the binning in redshift and scale of Refs.~\cite{zhao2009searching, pogosian2010how}, we bin each function in
four bins of redshift and four of wavenumber, twice as many in each direction as the analyses of current data (Sec.~\ref{sec:intro}),
\begin{equation}
\begin{split}
\mu(a,k) - 1 &= S(a) \sum_{i,j=0}^{3} \mu_{ij}\, T_i(\ln a)\, T_j(\ln k), \\
T(x) &= \frac12\left[\tanh\frac{x - x_\mathrm{lo}}{w} - \tanh\frac{x - x_\mathrm{hi}}{w}\right],
\end{split}
\label{eq:bins}
\end{equation}
where $x_\mathrm{lo}$ and $x_\mathrm{hi}$ are the edges of each bin, and likewise $\Sigma - 1$ with amplitudes
$\Sigma_{ij}$. The index $i$ counts redshift bins from the highest redshift and $j$ wavenumber bins from the largest scale. The redshift edges,
at $z = 0$, 0.41, 1, 1.83 and 3, are equally spaced in $\ln(1+z)$, and the wavenumber edges are at 0.003, 0.01, 0.03,
0.1 and $10\,\mathrm{Mpc}^{-1}$. The edges of the bins are smooth, with widths $w = 0.1$ in $\ln a$ and 0.3 in $\ln k$,
so that the solution and its derivatives are smooth functions of the amplitudes, and the switch $S(a)$ returns both
functions to general relativity before $z = 30$. Each amplitude has a
Gaussian prior of zero mean and standard deviation 0.3. The corresponding equations in the synchronous gauge, in which
\gravitax\ works, are given in Appendix~\ref{app:mgeq}. The nonlinear matter power spectrum follows from \texttt{HMcode}
\cite{mead2015accurate, mead2016accurate} applied to the modified linear spectrum. \texttt{HMcode} was calibrated on simulations in general relativity and, in its
extension \cite{mead2016accurate}, on simulations of dark energy, massive neutrinos and screened modified gravity, but not on
binned $\mu$ and $\Sigma$. Using it here is therefore an assumption, shared by the \mgcamb\ reference, which allows
us to keep the nonlinear data that a cut to linear scales \cite{des2023extensions} would remove. The recent nonlinear extension of \mgcamb\ instead uses the halo-model
reaction \cite{cataneo2019road} of \texttt{ReACT} \cite{bose2020road, wang2024mgcamb}.

\subsection{Derivatives and integration steps with binned \texorpdfstring{$\mu$}{mu} and \texorpdfstring{$\Sigma$}{Sigma}}\label{sec:mgderiv}
Modified gravity adds 32 parameters inside the equations, but the structure of the bins keeps the cost down. For a
single Fourier mode the wavenumber factor of Eq.~\eqref{eq:bins} is a fixed number, so that for that mode
\begin{equation}
\begin{split}
\mu(a, k) - 1 &= S(a) \sum_{i=0}^{3} c_i(k)\, T_i(\ln a), \\
c_i(k) &= \sum_{j=0}^{3} \mu_{ij}\, T_j(\ln k),
\end{split}
\label{eq:factor}
\end{equation}
and likewise for $\Sigma - 1$. At fixed $k$, the 16 amplitudes of $\mu$ therefore enter the equations only through
four combinations $c_i(k)$, one for each redshift bin, and those of $\Sigma$ through four more. The solver integrates the
derivatives with respect to these eight combinations and to the four \lcdm\ parameters, and obtains those with respect
to the 32 amplitudes afterwards, from $\partial \mathbf{y}/\partial \mu_{ij} = T_j(\ln k)\, \partial \mathbf{y}/\partial c_i$
and its analogue for $\Sigma$. The derivatives then cost as much as twelve parameters, not 36.

HMC also needs a gradient that is the derivative of the likelihood it samples. An adaptive solver chooses its steps
from the solution itself, so that the steps change in small discrete jumps as the parameters change. The
computed spectra are then smooth functions of the parameters only between these jumps, and the likelihood acquires
irregularities at the level of the solver tolerance, which its derivatives do not capture. They are negligible for the CMB
spectra. For the matter power spectrum they shift the posterior means in \lcdm\
by less than a hundredth of a standard deviation, and we keep the adaptive solver there, but with modified gravity they make
the derivative of the likelihood with respect to the amplitude of $\mu$ in one of the bins 5 per cent too small.

For modified gravity we therefore fix the steps. We record the steps accepted by the adaptive solver at the fiducial
cosmology for several settings of the 32 amplitudes, between zero and three standard deviations of their priors, merge
them into one set of steps for each Fourier mode, and use this set for every cosmology that the chains visit. Every evaluation checks how far the times at which the solution is needed fall outside the recorded steps, and a
cosmology for which one of them falls more than twelve step lengths outside is excluded from the posterior; this happened in 7 of the 37\,040 evaluations of the warm-up
and in none of the 55\,648 of the sampling. The matter power spectra are
then smooth functions of all the parameters, and the gradient is the exact derivative of the likelihood that the
sampler sees. Errors in the gradient could in any case lower the acceptance rate of HMC
but not bias its samples, since the Metropolis step uses the exact likelihood \cite{neal2011mcmc}.

\subsection{Sampling the 90-parameter posterior}\label{sec:mgsample}
We now add the 32 amplitudes of $\mu$ and $\Sigma$ to the 58-parameter likelihood, with four times as many bins, jointly in redshift and scale, as the
largest such analyses sampled so far \cite{zhao2010probing, daniel2010confronting, garciaquintero2020current, ishak2025desi}. The simulated data are the same as in
Sec.~\ref{sec:lcdm}, generated in general relativity, so that every amplitude vanishes at the input. For a batch
of 16 cosmologies, \gravitax\ returns the likelihood and its gradient with respect to all 90 parameters in about 17
seconds on one H200 GPU. The amplitudes, together with the fixed steps of the matter power spectrum
(Sec.~\ref{sec:mgderiv}), raise the cost of an evaluation by only about a third, because the structure of the bins reduces
the amplitudes to eight additional sets of derivatives per Fourier mode (Eq.~\eqref{eq:factor}). The spectra depend
non-linearly on the two bins of $\Sigma$ at the highest redshifts and on the largest scales, $\Sigma_{00}$ and
$\Sigma_{10}$ (Sec.~\ref{sec:recon}), and we set the mass matrix along these two directions to the measured curvature of
the log-posterior.

\begin{figure*}[tp]
\centering
\includegraphics[width=\textwidth]{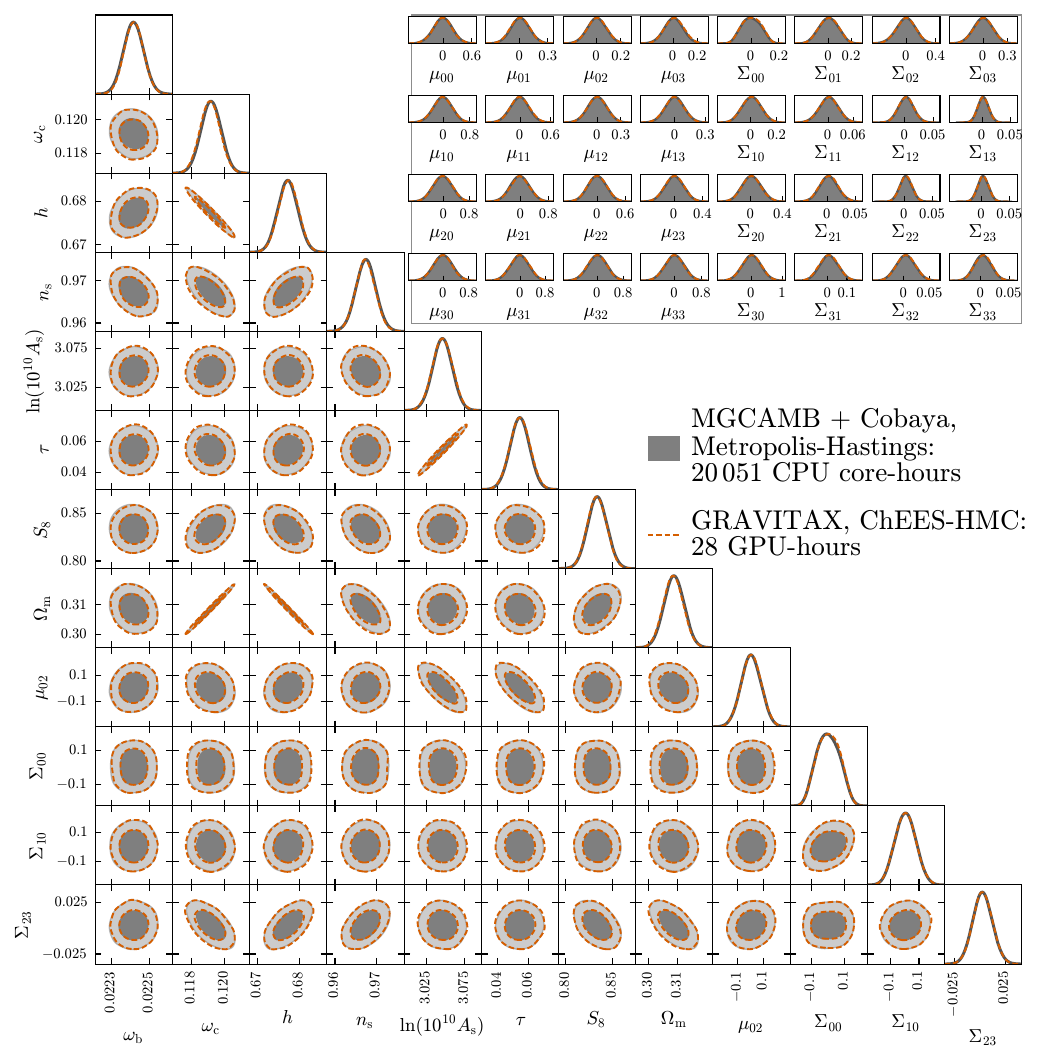}
\caption{Marginalised posteriors of the cosmological parameters and of four of the 32 amplitudes, from the 90-parameter
likelihood: $\mu_{02}$ and $\Sigma_{23}$, among the best-measured amplitudes, and $\Sigma_{00}$ and $\Sigma_{10}$, the two
bins of $\Sigma$ at the highest redshifts and on the largest scales. The block at the top right shows the posteriors of all 32
amplitudes: rows are the redshift bins, from $1.83 < z < 3$ (top) to $0 < z < 0.41$ (bottom), and columns the four
wavenumber bins of $\mu$, then those of $\Sigma$, from the largest scales; each of these panels has its own range. HMC with \gravitax\ (dashed) against Metropolis--Hastings with \mgcamb\ in \texttt{Cobaya} (grey, filled). The legend gives the total cost of each set
of chains, warm-up and burn-in included (Table~\ref{tab:cost}).}
\label{fig:mgcamb}
\end{figure*}

\begin{figure*}[tp]
\centering
\includegraphics[width=\textwidth]{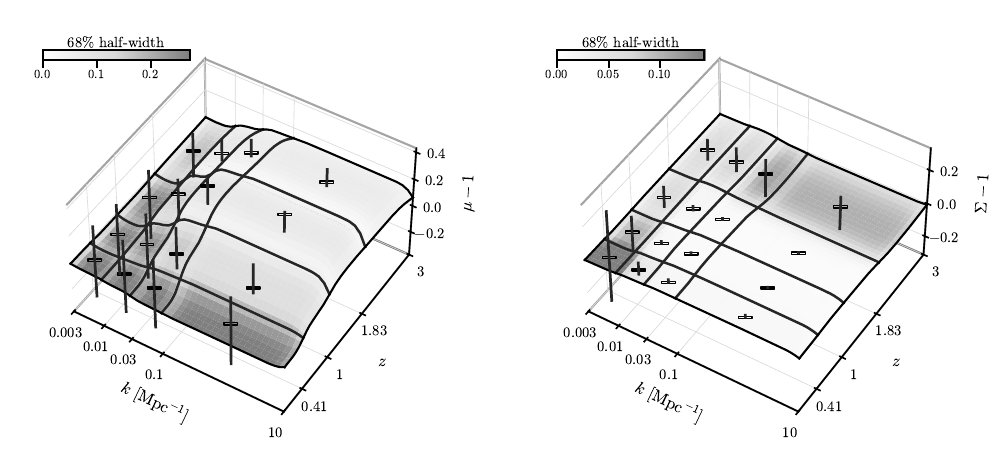}
\caption{Overview of the reconstruction of $\mu - 1$ (left) and $\Sigma - 1$ (right) from simulated data with the injected
departure of Eq.~\eqref{eq:inj}, over wavenumber and redshift. The surface is the posterior median, shaded by the half-width
of the 68 per cent band; the lines on it are the edges of the four bins of redshift and four of scale. Bars: 68 per cent
intervals at the centre of each bin. Rectangles: the injected functions as represented by the bins, at the same points.
Short bars mark tightly measured bins. Ticks on the wavenumber and redshift axes mark the edges of the bins of Eq.~\eqref{eq:bins}. Figure~\ref{fig:recon} shows the same posterior, with the intervals at full resolution, as functions of redshift in each bin of scale.}
\label{fig:recon3d}
\end{figure*}

\begin{figure*}[tp]
\centering
\includegraphics[width=\textwidth]{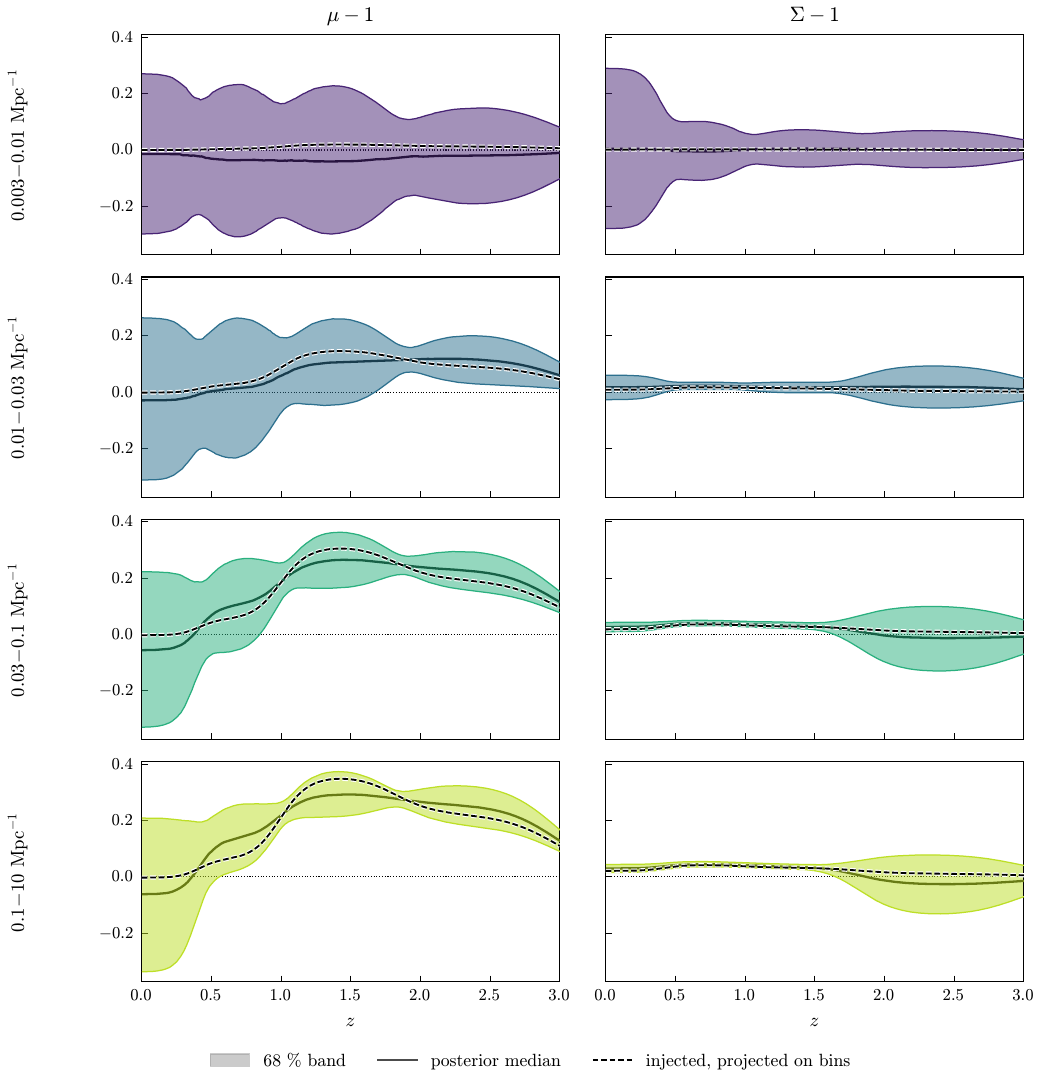}
\caption{Reconstruction of $\mu - 1$ (left) and $\Sigma - 1$ (right) from simulated data with the injected departure of
Eq.~\eqref{eq:inj}, as functions of redshift in the four bins of scale (rows, from the largest scales at the top), each
evaluated at the geometric mean of the edges of its bin. Bands: 68 per cent credible interval; solid: posterior median;
dashed: the injected functions projected onto the bins, that is, the amplitudes of the 32 bins that best reproduce
Eq.~\eqref{eq:inj}; dotted: zero. All panels share the same vertical scale.}
\label{fig:recon}
\end{figure*}

\subsection{Comparison with MGCAMB}\label{sec:mgcamb}
Figure~\ref{fig:mgcamb} compares the posterior obtained with \gravitax\ with that of \texttt{Cobaya} and \mgcamb. The two
agree on all 90 parameters and on the derived $S_8$ and $\Omega_\mathrm{m}$. The widths agree within 5 per cent, and the marginal
means agree within 0.11 standard deviations. Per effective sample of the
cosmological and baryonic parameters, one GPU-hour here does the work of about 2100 CPU core-hours
(Table~\ref{tab:cost}), seven to eight times more than in \lcdm; in wall-clock time, the reference chains would need at least 13 days on a 64-core node, against
about 28 hours for \gravitax\ on a single GPU. Most of this increase comes from the sampler. Every amplitude requires a new call
to \mgcamb, so that the slow block of Metropolis--Hastings grows from eight parameters to forty, and the reference
chains need about six times as many steps per effective sample as with 58 parameters. The HMC chains are much less
sensitive to the 32 additional parameters: from 58 to 90 parameters, their cost per effective sample only doubles.

\subsection{Reconstruction of an injected departure from general relativity}\label{sec:recon}
To test whether the analysis can recover a departure from general relativity that is not built from the bins, we
generate new simulated data with a large, smooth modification of both functions,
\begin{equation}
\mu(a,k) - 1 = A_\mu\, S(a)\, \exp\!\left[-\frac{(\ln a - \ln a_\mu)^2}{2w_\mu^2}\right] \frac{k^2}{k^2 + k_\mathrm{p}^2},
\label{eq:inj}
\end{equation}
and the same form for $\Sigma - 1$: a bump in $\mu$ of height $A_\mu = 0.35$ centred at $z = 1.6$, and a weaker one in
$\Sigma$, of height 0.04, centred at $z = 0.8$, both suppressed on scales larger than $k_\mathrm{p} =
0.02\,\mathrm{Mpc}^{-1}$.

Figure~\ref{fig:recon3d} gives an overview of the result, and Fig.~\ref{fig:recon} shows it in detail. Wherever the data constrain the functions, that is, where the posterior is
narrower than half the prior, both the maximum of the posterior and its median recover the injected functions, as
represented by the bins, within 0.7 posterior standard deviations, and the injected functions lie inside the 68 per cent
band at all of these points.

The bins of Eq.~\eqref{eq:bins}, which we keep for this reconstruction, have edges of width $w = 0.1$ in $\ln a$, and two
consequences of these narrow edges are visible in the result. First, each bin contributes an almost flat step to the
reconstructed functions, so that a smooth departure is reconstructed as a staircase. Second, a function $\Sigma$ that
changes quickly in time sources a change of the Weyl potential $\phi \propto \Phi + \Psi$, $\phi' \supset \Sigma'\phi_\mathrm{GR}$
(Appendix~\ref{app:mgeq}), and with it an ISW signal in the CMB even during matter domination, when the potentials of
general relativity are constant. This signal constrains $\Sigma_{00}$, the bin at $1.83 < z < 3$ on the largest scales,
through the large-scale CMB temperature, and since it adds power for either sign of the amplitude it makes the posterior
of $\Sigma_{00}$ slightly flatter than a Gaussian (Fig.~\ref{fig:mgcamb}).

\subsection{Where the data measure \texorpdfstring{$\mu$}{mu} and \texorpdfstring{$\Sigma$}{Sigma}}
The width of the reconstructed functions in Fig.~\ref{fig:recon} follows the physics of Sec.~\ref{sec:mg}.
$\Sigma$ is measured best where the survey measures
lensing: between $z = 0.41$ and 1.83, on all but the largest scales, it is fixed to one or two per cent. At higher
redshift, where the sources thin out, and on the largest scales, it is known to about ten per cent; only on the largest
scales below $z = 0.41$ is it not constrained at all. The constraints on $\mu$ follow a different pattern,
being tightest at the highest redshifts and on the smallest scales, and absent below $z = 0.41$. Since $\mu$ changes
the rate of growth, and growth accumulates, a modification at early times changes all the structure that forms
afterwards, and with it every lensing and clustering signal at lower redshift, while a late modification has little time
to act.

On the same data, the posteriors of the \lcdm\ parameters are wider with $\mu$ and $\Sigma$ free than in \lcdm, and
that of $S_8$ widens most. The amplitude of structure today, $\sigma_8$, depends on $\mu$ through the growth of
structure, and the lensing signal from which the data infer it depends on $\Sigma$. Part of this widening comes from the
prior. The data do not constrain $\mu$ below $z = 0.41$, so its amplitudes there remain spread over their prior; since
they still change the growth at these redshifts, they spread $\sigma_8$ and $S_8$ as well.

\section{Conclusions}\label{sec:conclusions}

We have presented \gravitax, a new differentiable Einstein--Boltzmann code, and shown that with it the
Einstein--Boltzmann equations can be solved at every step of a gradient-based sampler. We demonstrated this on joint
likelihoods of the CMB and of large-scale structure: in \lcdm, with 58 parameters for one Stage~IV survey and 158 for
three, and with $\mu$ and $\Sigma$ free in four bins of redshift and four of scale, with 90. We validated both analyses
against the standard analysis, Metropolis--Hastings sampling with \camb\ and \mgcamb\ in \texttt{Cobaya}, on the same
simulated likelihood.

\begin{itemize}[leftmargin=*]
\item \textbf{Agreement with the standard analysis.} In \lcdm\ the marginal mean and width of every parameter that
the data constrain agree with those of the reference, the means within 0.07 standard deviations
and the widths within 5 per cent. With binned $\mu$ and $\Sigma$ every width does too, and every
mean agrees within 0.11 standard deviations. The derived $S_8$ and $\Omega_\mathrm{m}$ agree in both cases.

\item \textbf{Cost.} Per effective sample, one GPU-hour of the gradient-based chains does the work of about 270 to 290
CPU core-hours of Metropolis--Hastings in \lcdm, and of about 2100 with binned $\mu$ and $\Sigma$, where every bin enters
the most expensive part of the model. Gradient-based inference can therefore help reduce the environmental impact of
cosmological analyses \cite{portegieszwart2020ecological}: at the rated maximum power of
the processors (600\,W per GPU, 3.1\,W per CPU core \cite{nvidia2024h200, amd2024epyc9745}), the chains with binned $\mu$ and $\Sigma$ would use at most about
18\,kWh, against about 190\,kWh for as
many effective samples with \mgcamb.

\item \textbf{Flexibility.} Since nothing is trained in advance, the analysis can be repeated for a new model, binning
or prior range without a new emulator; only the fixed steps of the matter power spectrum must be recorded again
(Sec.~\ref{sec:mgderiv}). New physics enters as a change of the right-hand side of the equations, written once in
\textsc{Python} and compiled with its Jacobian by \gradsolve, as for the binned $\mu$ and $\Sigma$ of
this work.

\item \textbf{Accuracy.} The exact derivatives agree with finite differences of the spectra of \gravitax\ itself. At its accurate setting, for 99 per
cent of the cosmologies drawn over the prior volume, the CMB spectra of \gravitax\ differ from a high-precision run of \camb\ by less than 0.005 of the
errors of the Simons Observatory at every multipole up to $\ell = 5000$, of the same size as the difference between \camb\ and
\class, and its matter power spectra by less than 0.035 per cent up to $k = 10\,\mathrm{Mpc}^{-1}$. Within two standard deviations of the \textit{Planck} 2018
cosmology, at its balanced setting, its errors are about two to five times smaller than those of \texttt{DISCO-EB} at its defaults, the fastest
other differentiable code we tested. At its default setting, matched to the accuracy of the defaults of \texttt{DISCO-EB}, \gravitax\ computes the lensed
CMB spectra, the matter power spectrum and the derivatives of the CMB spectra faster than \texttt{DISCO-EB} at every batch size we timed. At its balanced setting it is also faster than the most accurate setting of \texttt{DISCO-EB} at every batch size timed, with smaller errors in every spectrum (Sec.~\ref{sec:speed}).
\end{itemize}

With binned $\mu$ and $\Sigma$, the analysis also maps where the data measure each function, $\Sigma$ through lensing at
intermediate redshifts and $\mu$ through the growth it accumulates, best at high redshift and on small scales.

The present analyses have limitations. The modified-gravity analysis assumes that \texttt{HMcode} describes nonlinear scales in
the presence of binned $\mu$ and $\Sigma$, an assumption that the injection test shares, since the same prescription
generates its data. The likelihood must be written
in \jax\ for its gradient to be available. HMC samples do not by themselves provide the Bayesian evidence needed
to compare general relativity with its modifications; the evidence can, however, be computed from the same samples with
the learned harmonic mean estimator \cite{mcewen2021machine, polanska2023learned}, as already demonstrated for Stage~IV
analyses with emulators \cite{piras2024future}, and nested sampling accelerated on GPUs offers an independent route
\cite{lovick2025high}.

Which tool to use depends on what an analysis
needs. Classical Boltzmann codes such as \camb\ and \class\ remain the reference for accuracy and cover the widest range
of models. Where an accurate emulator exists for the model at hand, it is the most efficient choice for sampling. A
differentiable solver is useful where gradients are needed for a model that no emulator covers, as in this work, and it
can also help to develop emulators for such models, for instance by computing their training and validation sets in
large batches on GPUs.

The binned reconstructions of $\mu$ and $\Sigma$ that are already performed with current data (see, e.g.,
Refs.~\cite{garciaquintero2020current, ishak2025desi, gallavotti2026reconstruction, gallavotti2026letter}) can be
carried out with the solver in the chain and with more bins in redshift and scale.

\begin{acknowledgments}
We thank Julien Lesgourgues and Antony Lewis for discussions and for comments on the draft. This work was supported by a Leverhulme Trust Research Leadership Award, grant number RL-2025-056. We acknowledge the use of \texttt{GetDist} \cite{lewis2025getdist} for the plots of
marginalised posteriors.
\end{acknowledgments}

\noindent\textbf{Data availability.} \gravitax, in version 1.0.0, the release this article describes, is publicly available at
\url{https://github.com/ECLIPSE-AI4Science/gravitax}. The GPU kernels of \gravitax\ run with \gradsolve, available at \url{https://github.com/ECLIPSE-AI4Science/gradsolve}. Since \gravitax\ solves the Einstein--Boltzmann equations and computes their derivatives with \gradsolve, we ask its users to cite the \gradsolve\ paper \cite{spuriomancini2026gradsolve} together with this one. Since \gravitax\ also builds on the equations, conventions and methods of \camb\ and \class, we ask its users to cite \camb\ \cite{lewis2000efficient, lewis2026camb} and \class\ \cite{lesgourgues2011cosmic, blas2011cosmic} as well, the users of its nonlinear matter power spectrum to cite the papers of \texttt{HMcode} \cite{mead2015accurate, mead2016accurate, mead2021hmcode} or \texttt{HALOFIT} \cite{smith2003stable, takahashi2012revising, bird2012massive}, whichever they use, and the users of its equations for $\mu$ and $\Sigma$ to cite also the papers of \mgcamb\ \cite{zhao2009searching, hojjati2011testing, zucca2019mgcamb, wang2023mgcamb}, whose parametrisation and conventions they follow.

\appendix

\section{Numerical settings}\label{app:config}
Table~\ref{tab:config} lists the numerical settings of \gravitax\ and of the reference codes.

\squeezetable
\begin{table*}[tp]
\caption{Numerical settings of \gravitax: the analysis setting, used for every analysis of this work and, with the CMB
spectra to $\ell = 5000$, for Figs.~\ref{fig:derivex}, \ref{fig:accderivcamb}, \ref{fig:accderiv} and \ref{fig:mnuderiv},
and the balanced setting of Table~\ref{tab:speed}, which concerns the CMB spectra only. The accurate preset gives the spectra of Figs.~\ref{fig:acc} and~\ref{fig:mnupct} and the matter power spectra of
Figs.~\ref{fig:accderivcamb}, \ref{fig:accderiv} and~\ref{fig:mnuderiv}. Below, the reference codes.}
\label{tab:config}
\begin{ruledtabular}
\begin{tabular}{p{0.15\textwidth}p{0.47\textwidth}p{0.28\textwidth}}
Setting & Analysis & Balanced \\
\hline
Range; validation & priors of Table~\ref{tab:priors} (Sec.~\ref{sec:validation}) & $\pm2\sigma$ around \textit{Planck} 2018; 64 cosmologies (Table~\ref{tab:speed}) \\
Hierarchies, CMB & photons and polarisation to $\ell = 15$, massless neutrinos to $\ell = 25$ (60 variables per mode) & as analysis \\
Hierarchies, $P(k)$ & photons and polarisation to $\ell = 12$, massless neutrinos to $\ell = 50$ (79 variables per mode) & \\
Massive neutrinos & four momenta, each to $\ell = 20$; dispersive fluid from $k\tau = 31$ for $k \ge 0.05\,\mathrm{Mpc}^{-1}$ (144 variables per mode, then 63) & as analysis \\
Wavenumbers, CMB & 149 in four panels, $10^{-5}$--$0.5\,\mathrm{Mpc}^{-1}$; projection on 7443 wavenumbers and 5234 distances & 149; projection on 6058 and 2115 \\
Solver tolerance & per-mode tolerances scaled by $1/10$ & not scaled; step-size control relaxed after conformal time 1000\,Mpc \\
Recombination & \texttt{RECFAST}, 880 fixed Rosenbrock steps; in the chains and against \camb, with the helium-rate correction of \camb~2 & \texttt{RECFAST}, adaptive steps (relative tolerance $10^{-8}$) \\
Multipoles & every $\ell$ to 29, then spacings growing to 20 & as analysis \\
Lensing & 8192 angles; $C_L^{\phi\phi}$ in the Limber approximation above $L = 40$ ($L = 380$ in the chains) & as analysis \\
Line-of-sight projection & double precision & single precision, with corrections for rounding errors; kernels kept in blocks above $10^{-12}$ (47 per cent) \\
Matter power spectrum & 73 redshifts, 0 to 3.6; adaptive steps (58, 158 parameters) or fixed steps recorded at the fiducial (90 parameters, injection test, Fig.~\ref{fig:derivex}) & \\
Accurate preset (Fig.~\ref{fig:acc}) & \multicolumn{2}{p{0.77\textwidth}}{CMB: lensed spectra to $\ell = 5000$, unlensed spectra and $C_L^{\phi\phi}$ to 8000, 16\,384 angles; photons and polarisation to $\ell = 60$ and massless neutrinos to $\ell = 80$ (205 variables per mode); 203 wavenumbers to $0.7\,\mathrm{Mpc}^{-1}$ (the panel from $8\times10^{-3}$ to $0.5\,\mathrm{Mpc}^{-1}$ split at $0.1\,\mathrm{Mpc}^{-1}$ into 44 and 68 nodes); 952 multipoles; Weyl potential above $k = 0.5\,\mathrm{Mpc}^{-1}$ from the matter power spectrum; $C_L^{\phi\phi}$ splined in $L$ with a continuous second derivative; $P(k)$: photons and polarisation to $\ell = 30$, massless neutrinos to $\ell = 100$ (165 variables per mode), 264 wavenumber nodes, 106 of them above $0.4\,\mathrm{Mpc}^{-1}$; massive neutrinos: hierarchies to $\ell = 50$, with no fluid for the CMB and the fluid only above $k = 1\,\mathrm{Mpc}^{-1}$ for $P(k)$} \\
\hline
Reference, CMB (Sec.~\ref{sec:validation}) & \multicolumn{2}{p{0.77\textwidth}}{\class~3.3.4 at \texttt{cl\_ref.pre}, \texttt{RECFAST}, \texttt{l\_logstep} 1.013, \texttt{l\_linstep} 10, \texttt{l\_max\_scalars} 6500, \texttt{delta\_l\_max} 1500, \texttt{num\_mu\_minus\_lmax} 2000, \texttt{k\_max\_limber\_over\_l\_max\_scalars} 0.003, \texttt{q\_logstep\_limber} 1.0125} \\
Reference, CMB (Table~\ref{tab:speed}) & \multicolumn{2}{p{0.77\textwidth}}{\class~3.3.4 at \texttt{cl\_ref.pre}, \texttt{RECFAST} (\texttt{HyRec} \cite{alihaimoud2011hyrec, lee2020hyrec2} for \texttt{ABCMB})} \\
Reference, \camb\ in the right columns of Figs.~\ref{fig:acc} and~\ref{fig:mnupct} & \multicolumn{2}{p{0.77\textwidth}}{\camb~2.0.5 with \texttt{AccuracyBoost} and \texttt{lAccuracyBoost} of 2, \texttt{lSampleBoost} 10, \texttt{lens\_potential\_accuracy} 8, $\ell \le 7000$; \texttt{RECFAST} as in \class\ (hydrogen and helium fudge factors 1.125 and 0.86)} \\
Reference, $P(k)$ & \multicolumn{2}{p{0.77\textwidth}}{\camb~2.0.5 with \texttt{AccuracyBoost} and \texttt{lAccuracyBoost} of 2, $k \le 105\,\mathrm{Mpc}^{-1}$, \texttt{HMcode}} \\
\end{tabular}
\end{ruledtabular}
\end{table*}

\section{Exact derivatives against finite differences}\label{app:fd}
\begin{figure*}[tp]
\centering
\includegraphics[width=\textwidth]{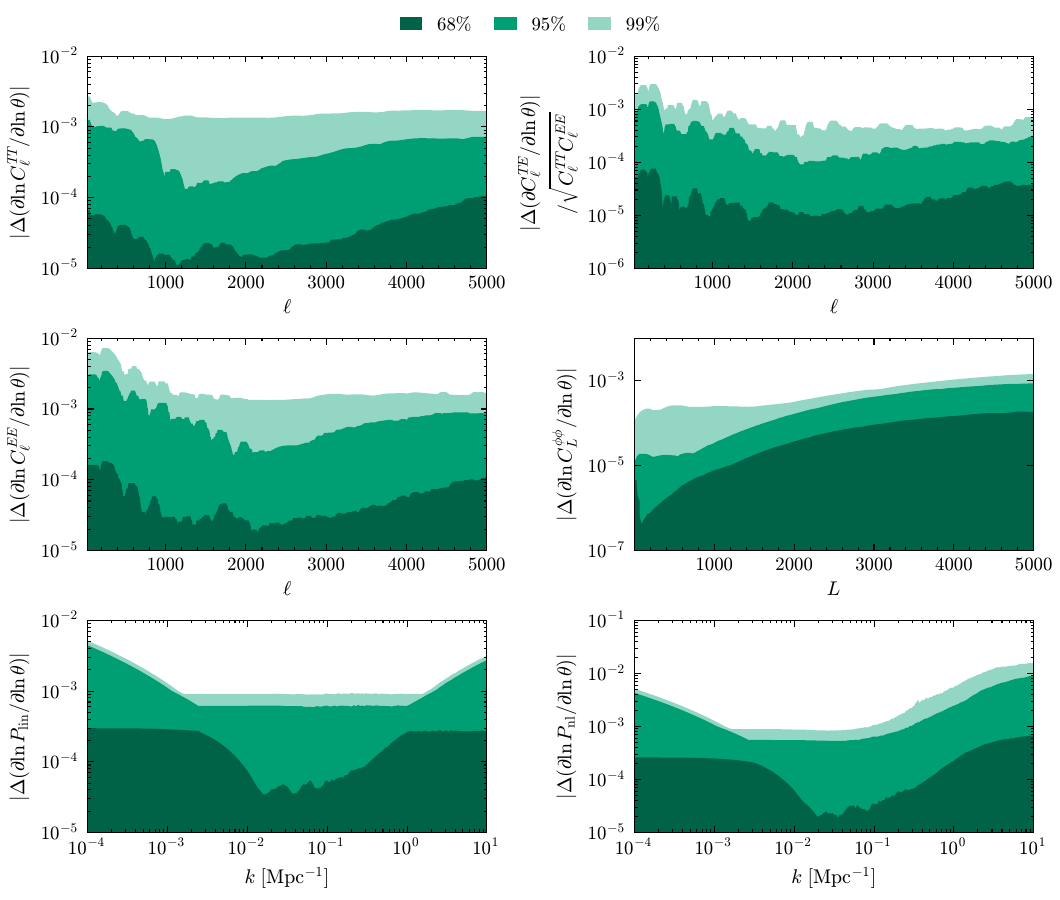}
\caption{Consistency of the exact derivatives of \gravitax\ with central finite differences of its own spectra, computed with the same route and build and one step, of relative size $10^{-3}$ for the CMB spectra and $10^{-2}$ for the matter power spectra. CMB spectra: 90 cosmologies of the hypercube of Fig.~\ref{fig:acc} at the analysis setting with the CMB spectra to $\ell = 5000$ (Table~\ref{tab:config}); matter power spectra: 1000 cosmologies at the accurate setting, for $10^{-4} \le k \le 10\,\mathrm{Mpc}^{-1}$. The dark, medium and light bands enclose, at each multipole or wavenumber, the 68th, 95th and 99th percentiles over all pairs of cosmology and of the six \lcdm\ parameters (for the nonlinear power spectrum also the two parameters of \texttt{HMcode}) of the absolute difference $|\Delta(\partial\ln C/\partial\ln\theta)|$ between the exact derivative and the finite difference ($\partial\ln P/\partial\ln\theta$ for the matter power spectra); the CMB bands are smoothed by taking the maximum of each percentile over $\pm 25$ multipoles. The difference is absolute because the derivatives cross zero, where a relative difference diverges; for TE, $\partial C_\ell^{TE}/\partial\ln\theta$ is divided by $(C_\ell^{TT}C_\ell^{EE})^{1/2}$. The numbers include the truncation error of the finite differences themselves. The nonlinear power spectrum is shown without the derivative with respect to $h$, whose finite differences at this step are limited by the step; for \texttt{HMcode} alone, at smaller steps, they agree with the derivative to $10^{-5}$.}
\label{fig:accderiv}
\end{figure*}

We validate the derivatives against central finite differences of the spectra of \gravitax\ at the same cosmologies,
computed with solver tolerances a hundred times tighter than those of the chains (Fig.~\ref{fig:accderiv}). This test
checks that the gradient is the derivative of the spectra that \gravitax\ computes, which is what HMC needs; it does not
involve another code. For 99 per cent of the pairs of cosmology and parameter, pooled over multipoles or wavenumbers, the absolute difference of the logarithmic derivatives is below 0.0017, 0.0008, 0.0023 and 0.0010 in TT, TE, EE and $C_L^{\phi\phi}$ (to $\ell = 5000$), and below 0.0028 and 0.0061 in the linear and nonlinear matter power spectra (1000 cosmologies, $k \le 10\,\mathrm{Mpc}^{-1}$). These numbers include the truncation error of the finite differences, and the nonlinear matter power spectrum is shown without the derivative with respect to $h$, whose finite differences are limited by their step. The derivatives with
respect to the 32 amplitudes of $\mu$ and $\Sigma$, tested with the adaptive solver on 100 (CMB) and 250 (matter power
spectrum) of these cosmologies, agree with finite differences to better than $6\times10^{-4}$ of the largest derivative
for 99 per cent of them; the fixed steps of the 90-parameter chains are tested near the posterior
(Sec.~\ref{sec:mgderiv}).

\section{Massive neutrinos}\label{app:mnu}
\begin{figure*}[tp]
\centering
\includegraphics[width=\textwidth]{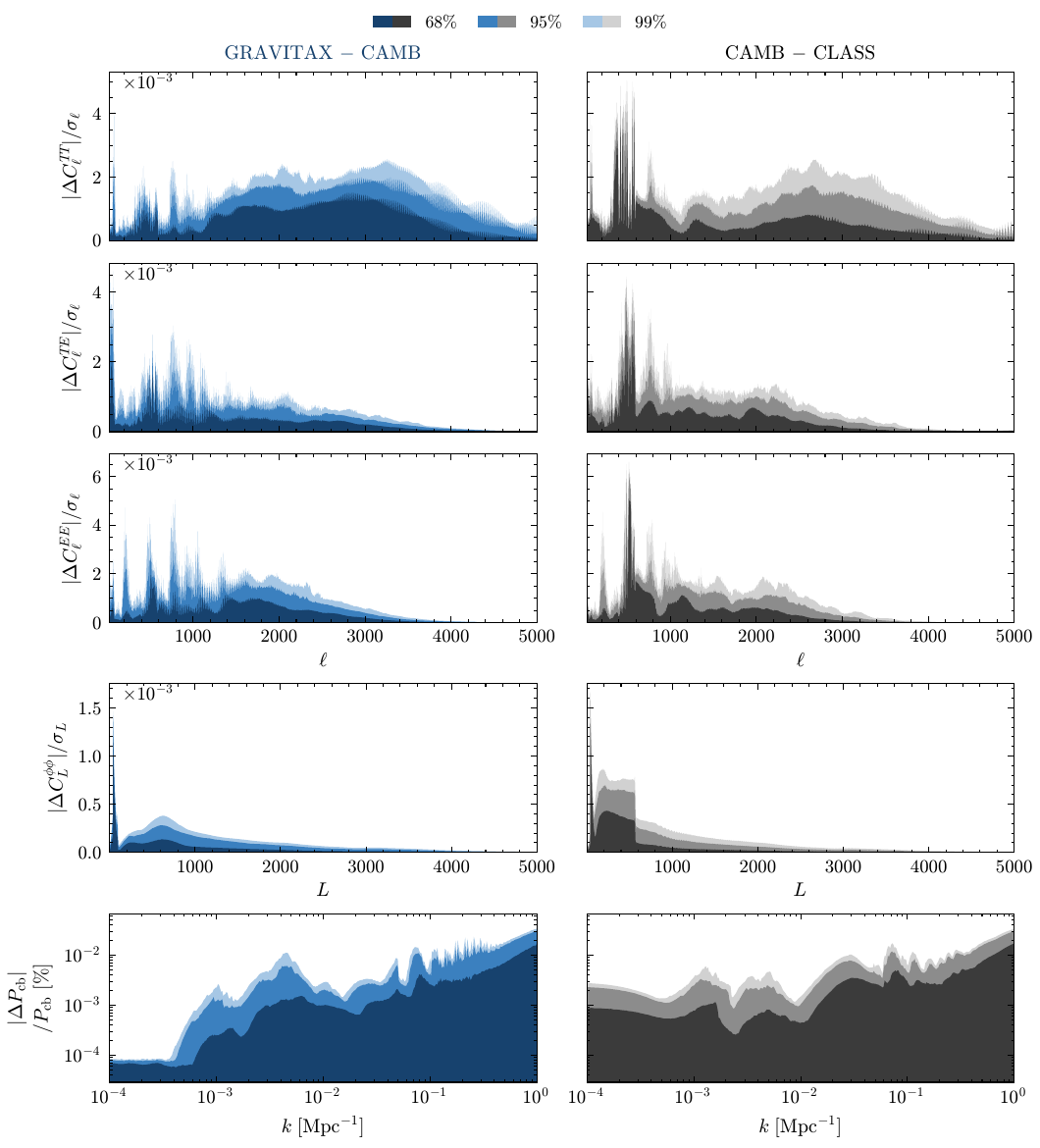}
\caption{Accuracy of the spectra of \gravitax\ with massive neutrinos at its accurate setting, in the form of
Fig.~\ref{fig:acc}, for 446 cosmologies drawn from a Latin hypercube over the priors of Table~\ref{tab:priors} and the sum
of the masses of three degenerate neutrinos, uniform between 0.06 and 0.30\,eV ($N_\mathrm{eff} = 3.044$). Left:
differences between \gravitax\ and the precise run of \camb~2.0.5 of Fig.~\ref{fig:acc}, with the same massive states.
Right, for scale: differences between \camb~2.0.5 at \texttt{AccuracyBoost} 2 and \class~3.3.4 at its reference precision,
with massive-neutrino hierarchies to $\ell = 50$ and the fluid approximation off. Top four rows: absolute differences of
the lensed TT, TE and EE spectra, in units of $\sigma_\ell$ of Eq.~\eqref{eq:sigmal}, and of the lensing potential, in
units of $\sigma_L$ of Eq.~\eqref{eq:sigmaL}. Bottom row: absolute relative difference of the linear power spectrum of cold
dark matter and baryons at $z = 0$, in per cent, for $10^{-4} \le k \le 1\,\mathrm{Mpc}^{-1}$. In each panel the dark,
medium and light areas enclose the 68th, 95th and 99th percentiles over the cosmologies at each multipole or wavenumber.
Each row shares its vertical axis.}
\label{fig:mnupct}
\end{figure*}

\begin{figure*}[tp]
\centering
\includegraphics[width=\textwidth]{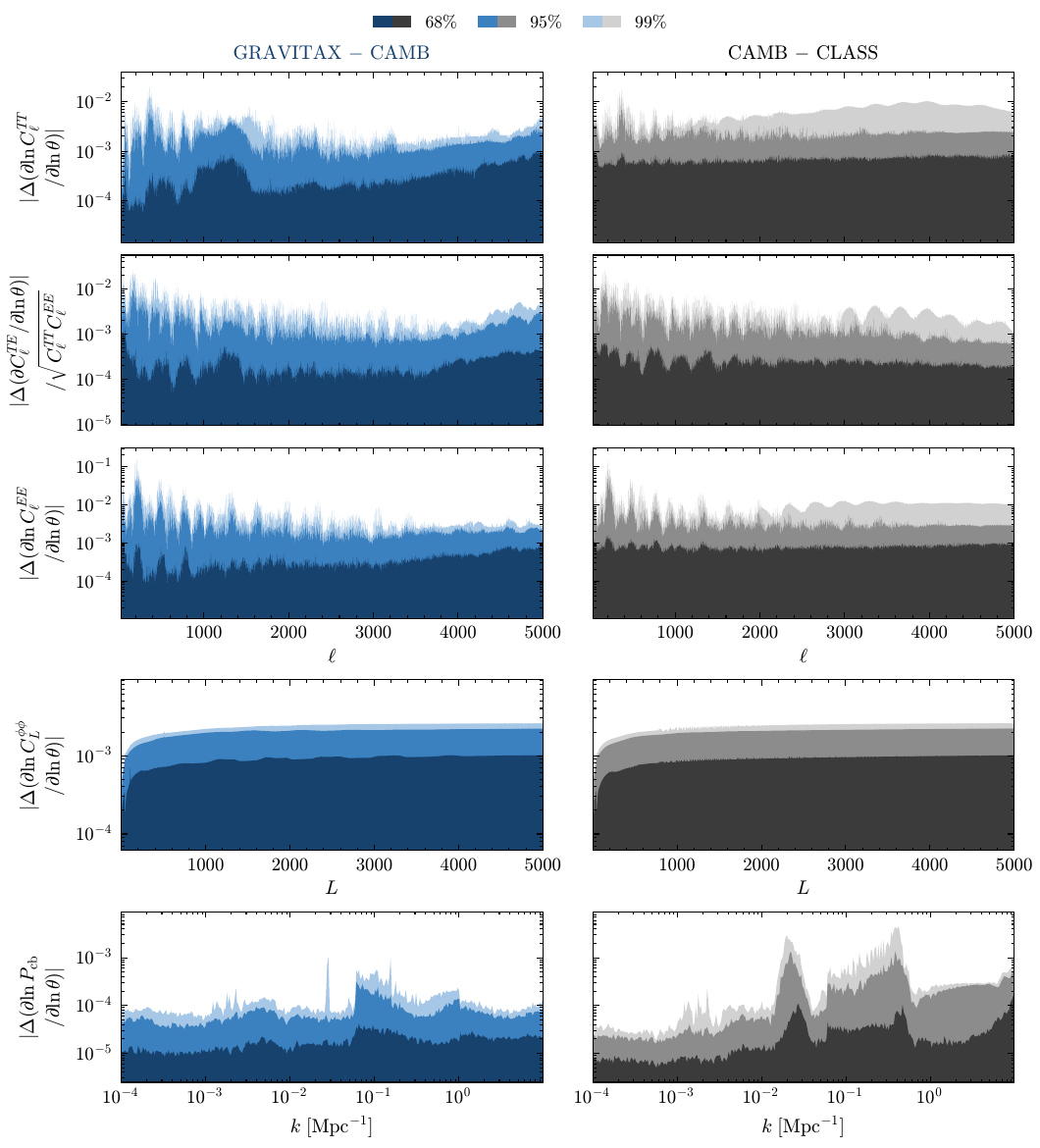}
\caption{Accuracy of the exact derivatives of \gravitax\ with massive neutrinos, in the form of
Fig.~\ref{fig:accderivcamb} and at its settings (Table~\ref{tab:config}), at 30 of the cosmologies of Fig.~\ref{fig:mnupct}, for the six \lcdm\ parameters and the sum
of the neutrino masses. Left: absolute differences between the logarithmic derivatives of \gravitax\ and those of
\camb~2.0.5, from central finite differences at the step $h$ of the right column for the CMB spectra and extrapolated to
zero step for the matter power spectrum. Right, for scale: absolute differences between central finite differences of
\camb\ and of \class~3.3.4 at the same step. The shaded areas enclose the 68th, 95th and 99th percentiles over all pairs of cosmology and parameter at
each multipole or wavenumber; for TE, $\partial C_\ell^{TE}/\partial\ln\theta$ is divided by
$(C_\ell^{TT}C_\ell^{EE})^{1/2}$. Bottom row: linear power spectrum of cold dark matter and baryons at $z = 0$, for
$10^{-4} \le k \le 10\,\mathrm{Mpc}^{-1}$. Each row shares its vertical axis.}
\label{fig:mnuderiv}
\end{figure*}

Figures~\ref{fig:mnupct} and~\ref{fig:mnuderiv} show the accuracy of \gravitax\ with massive neutrinos, in the form of
Figs.~\ref{fig:acc} and~\ref{fig:accderivcamb}, for cosmologies drawn from the priors of Table~\ref{tab:priors} with the
sum of the masses of three degenerate states between 0.06 and 0.30\,eV, with \gravitax\ at the settings of those
figures. For the spectra the reference is the precise run of \camb\ of Fig.~\ref{fig:acc}, with the same
massive states. Over $\ell \ge 30$, the 99th percentile of the difference of the lensed TT, TE and EE spectra is at most 0.0041, 0.0046
and 0.0051\,$\sigma_\ell$, and that of the lensing potential at most 0.0015\,$\sigma_L$, of the same size as the
differences between \camb\ and \class, 0.0051, 0.0044 and 0.0066\,$\sigma_\ell$ and 0.0017\,$\sigma_L$. The linear power
spectrum of cold dark matter and baryons differs by at most 0.034 per cent up to $k = 1\,\mathrm{Mpc}^{-1}$, as do those
of \camb\ and \class. The exact derivatives with respect to the six \lcdm\ parameters and the sum of the neutrino masses
agree with those of \camb\ about as closely as \camb\ and \class\ agree with each other.

\section{Modified gravity, synchronous gauge}\label{app:mgeq}
\gravitax\ evolves the perturbations in the synchronous gauge comoving with the cold dark matter, with the variables of
\camb\ \cite{challinor1999cmb, lewis2002evolution}, whereas $\mu$ and $\Sigma$ are defined in the conformal Newtonian gauge
(Eq.~\eqref{eq:musigma}). The relations between the two gauges are geometric and hold in any theory of gravity, so only the
two Einstein equations change. This appendix gives them.

We follow the notation of Ma and Bertschinger \cite{ma1995cosmological}. The synchronous-gauge line element is
$ds^2 = a^2[-d\tau^2 + (\delta_{ij} + h_{ij})\,dx^i dx^j]$, and each Fourier mode of wavevector $\mathbf{k}$ has
\begin{equation}
h_{ij} = \hat{k}_i \hat{k}_j\, h + \left(\hat{k}_i \hat{k}_j - \tfrac{1}{3}\delta_{ij}\right) 6\eta ,
\label{eq:hij}
\end{equation}
where $\tau$ is conformal time, $\hat{\mathbf{k}} = \mathbf{k}/k$, $h$ is the trace of $h_{ij}$ and $\eta$ is the second
scalar metric perturbation. A prime denotes a derivative with respect to $\tau$, and $\mathcal{H} = a'/a$. \camb\ evolves $\eta$, the metric shear $z = h'/(2k)$ (not the redshift), and $\sigma = k\alpha$ with
$\alpha = (h' + 6\eta')/(2k^2)$. The function $\alpha$ carries the synchronous gauge to the conformal Newtonian gauge, in
which the two potentials of Eq.~\eqref{eq:musigma} are
\begin{equation}
\Phi = \eta - \mathcal{H}\alpha , \qquad \Psi = \alpha' + \mathcal{H}\alpha .
\label{eq:gauge}
\end{equation}

The modified equations use the abbreviations
\begin{equation}
\begin{aligned}
\delta\mu &= \mu - 1, & \delta\Sigma &= \Sigma - 1, & \delta A &= \delta\mu/2 - \delta\Sigma, \\
B &= \delta\mu - \delta\Sigma, & \Gamma &= 8\pi G a^2(\bar\rho + \bar p),
\end{aligned}
\label{eq:aux}
\end{equation}
where $\bar\rho$ and $\bar p$ are the total background density and pressure, so that $\Gamma$ is the background
$\rho + p$ in the units of $D$ and $P$. The first four quantities vanish in general relativity. A subscript GR marks the
value that the general-relativity equations give for the same matter variables and the same $\eta$, and a subscript MG
the value in the modified theory.

Eq.~\eqref{eq:musigma} fixes $\Phi$ in terms of $D$ and $P$, and $\Phi = \eta - \mathcal{H}\alpha$ then gives the shear,
\begin{equation}
\sigma_\mathrm{MG} = \sigma_\mathrm{GR} - \frac{\delta A\, D + B\, P}{k\mathcal{H}} .
\end{equation}
Differentiating $\Phi$ and using the conservation of the total stress-energy tensor gives the derivative of $\eta$. In general relativity
it is $\eta' = \delta q/(2k)$, where $\delta q$ is the total momentum density in the normalisation of \camb, and in the
modified theory it acquires a correction $\Delta$,
\begin{equation}
\begin{split}
k\,\eta'_\mathrm{MG} &= \frac{\delta q}{2} + k\,\Delta , \qquad \Delta = \frac{\mathcal{M}}{N}, \\
\mathcal{M} &= \delta\mu\,\mathcal{H}\Psi_\mathrm{GR} + \delta A\, G_1 + \frac{\delta A'\, D + B'\, P}{k^2} \\
&\quad + B\left[\frac{P'_0}{k^2} + c_P\left(\frac{\alpha}{k} - \frac{3\,\delta q}{2k^4}\right)\right] ,
\end{split}
\end{equation}
with
\begin{equation}
\begin{split}
G_1 &= -[\mathcal{H}(D + 2P) + k\,\delta q]/k^2 - \alpha\,\Gamma , \\
\Psi_\mathrm{GR} &= -(D + 2P)/(2k^2)
\end{split}
\end{equation}
and
\begin{equation}
N = 1 + \frac{3\Gamma}{2k^2} - \frac{3\,\delta A\,\Gamma}{k^2} + \frac{3\,B\,c_P}{k^3} .
\label{eq:N}
\end{equation}
Here $\Psi_\mathrm{GR}$ is the value of $\Psi$ of Eq.~\eqref{eq:musigma} at $\mu = 1$, and $P' = P'_0 + c_P z$ is the
derivative of the anisotropic stress taken from the equations the solver evolves, with $c_P$ the coefficient of $z$. Every
term of $\Delta$ carries $\delta\mu$, $\delta\Sigma$ or their derivatives, so $\Delta$ vanishes exactly in general
relativity. The shear used by all species is then
$z_\mathrm{MG} = z_\mathrm{GR} - (\delta A\, D + B\, P)/(k\mathcal{H}) - 3\Delta/k$.

The line-of-sight sources are built from the Weyl potential. In the normalisation of \camb\ it is
$\phi = (\Phi + \Psi)/2$, half the sum used in Sec.~\ref{sec:mg}, and Eq.~\eqref{eq:musigma} gives
$\phi_\mathrm{GR} = -(D + P)/(2k^2)$ in general relativity and
\begin{equation}
\phi = \Sigma\phi_\mathrm{GR} , \qquad \phi' = \Sigma'\phi_\mathrm{GR} + \Sigma\left[\phi'_\mathrm{GR} - \frac{3\Gamma\Delta}{2k^2}\right]
\end{equation}
in the modified theory, where $\phi'_\mathrm{GR}$ is the general-relativistic expression for the derivative, evaluated
with $k\eta' = \delta q/2$. The expression for $\phi'$ is the one from which the ISW and lensing sources are built. For $k$ below about $0.003\,\mathrm{Mpc}^{-1}$
the denominator $N$ of Eq.~\eqref{eq:N} can vanish within the prior, which is why the lowest wavenumber edge of the bins is at $0.003\,\mathrm{Mpc}^{-1}$. These equations
agree with those of \mgcamb\ \cite{wang2023mgcamb} after a change of variables; two further checks that do not depend on
\mgcamb\ hold along the solution: the constraint $\alpha' + \mathcal{H}\alpha = \Psi$ with the modified $\Psi$, and the
equality of the ISW source with $(\Phi + \Psi)'$.

\clearpage
\bibliography{references}

\begin{thebibliography}{139}%
\makeatletter
\providecommand \@ifxundefined [1]{%
 \@ifx{#1\undefined}
}%
\providecommand \@ifnum [1]{%
 \ifnum #1\expandafter \@firstoftwo
 \else \expandafter \@secondoftwo
 \fi
}%
\providecommand \@ifx [1]{%
 \ifx #1\expandafter \@firstoftwo
 \else \expandafter \@secondoftwo
 \fi
}%
\providecommand \natexlab [1]{#1}%
\providecommand \enquote  [1]{``#1''}%
\providecommand \bibnamefont  [1]{#1}%
\providecommand \bibfnamefont [1]{#1}%
\providecommand \citenamefont [1]{#1}%
\providecommand \href@noop [0]{\@secondoftwo}%
\providecommand \href [0]{\begingroup \@sanitize@url \@href}%
\providecommand \@href[1]{\@@startlink{#1}\@@href}%
\providecommand \@@href[1]{\endgroup#1\@@endlink}%
\providecommand \@sanitize@url [0]{\catcode `\\12\catcode `\$12\catcode
  `\&12\catcode `\#12\catcode `\^12\catcode `\_12\catcode `\%12\relax}%
\providecommand \@@startlink[1]{}%
\providecommand \@@endlink[0]{}%
\providecommand \url  [0]{\begingroup\@sanitize@url \@url }%
\providecommand \@url [1]{\endgroup\@href {#1}{\urlprefix }}%
\providecommand \urlprefix  [0]{URL }%
\providecommand \Eprint [0]{\href }%
\providecommand \doibase [0]{https://doi.org/}%
\providecommand \selectlanguage [0]{\@gobble}%
\providecommand \bibinfo  [0]{\@secondoftwo}%
\providecommand \bibfield  [0]{\@secondoftwo}%
\providecommand \translation [1]{[#1]}%
\providecommand \BibitemOpen [0]{}%
\providecommand \bibitemStop [0]{}%
\providecommand \bibitemNoStop [0]{.\EOS\space}%
\providecommand \EOS [0]{\spacefactor3000\relax}%
\providecommand \BibitemShut  [1]{\csname bibitem#1\endcsname}%
\let\auto@bib@innerbib\@empty
\bibitem [{\citenamefont {Laureijs}\ \emph {et~al.}(2011)\citenamefont
  {Laureijs} \emph {et~al.}}]{laureijs2011euclid}%
  \BibitemOpen
  \bibfield  {author} {\bibinfo {author} {\bibfnamefont {R.}~\bibnamefont
  {Laureijs}} \emph {et~al.},\ }\href@noop {} {\bibinfo {title} {{Euclid
  Definition Study Report}}} (\bibinfo {year} {2011}),\ \Eprint
  {https://arxiv.org/abs/1110.3193} {arXiv:1110.3193} \BibitemShut {NoStop}%
\bibitem [{\citenamefont {{Euclid Collaboration}}\ \emph
  {et~al.}(2025)\citenamefont {{Euclid Collaboration}}, \citenamefont {Mellier}
  \emph {et~al.}}]{mellier2025euclid}%
  \BibitemOpen
  \bibfield  {author} {\bibinfo {author} {\bibnamefont {{Euclid
  Collaboration}}}, \bibinfo {author} {\bibfnamefont {Y.}~\bibnamefont
  {Mellier}}, \emph {et~al.},\ }\bibfield  {title} {\bibinfo {title} {{Euclid.
  I. Overview of the Euclid mission}},\ }\href
  {https://doi.org/10.1051/0004-6361/202450810} {\bibfield  {journal} {\bibinfo
   {journal} {Astronomy \& Astrophysics}\ }\textbf {\bibinfo {volume} {697}},\
  \bibinfo {pages} {A1} (\bibinfo {year} {2025})},\ \Eprint
  {https://arxiv.org/abs/2405.13491} {arXiv:2405.13491} \BibitemShut {NoStop}%
\bibitem [{\citenamefont {{DESI Collaboration}}\ \emph
  {et~al.}(2016)\citenamefont {{DESI Collaboration}}, \citenamefont
  {Aghamousa}, \citenamefont {Aguilar} \emph {et~al.}}]{desi2016science}%
  \BibitemOpen
  \bibfield  {author} {\bibinfo {author} {\bibnamefont {{DESI Collaboration}}},
  \bibinfo {author} {\bibfnamefont {A.}~\bibnamefont {Aghamousa}}, \bibinfo
  {author} {\bibfnamefont {J.}~\bibnamefont {Aguilar}}, \emph {et~al.},\
  }\bibfield  {title} {\bibinfo {title} {{The DESI Experiment Part I: Science,
  Targeting, and Survey Design}},\ }\href@noop {} {\bibfield  {journal}
  {\bibinfo  {journal} {arXiv e-prints}\ } (\bibinfo {year} {2016})},\ \Eprint
  {https://arxiv.org/abs/1611.00036} {arXiv:1611.00036} \BibitemShut {NoStop}%
\bibitem [{\citenamefont {{LSST Science Collaboration}}\ \emph
  {et~al.}(2009)\citenamefont {{LSST Science Collaboration}}, \citenamefont
  {Abell} \emph {et~al.}}]{lsst2009science}%
  \BibitemOpen
  \bibfield  {author} {\bibinfo {author} {\bibnamefont {{LSST Science
  Collaboration}}}, \bibinfo {author} {\bibfnamefont {P.~A.}\ \bibnamefont
  {Abell}}, \emph {et~al.},\ }\href@noop {} {\bibinfo {title} {{LSST Science
  Book, Version 2.0}}} (\bibinfo {year} {2009}),\ \Eprint
  {https://arxiv.org/abs/0912.0201} {arXiv:0912.0201} \BibitemShut {NoStop}%
\bibitem [{\citenamefont {Spergel}\ \emph {et~al.}(2015)\citenamefont {Spergel}
  \emph {et~al.}}]{spergel2015wide}%
  \BibitemOpen
  \bibfield  {author} {\bibinfo {author} {\bibfnamefont {D.}~\bibnamefont
  {Spergel}} \emph {et~al.},\ }\href@noop {} {\bibinfo {title} {{Wide-Field
  InfraRed Survey Telescope-Astrophysics Focused Telescope Assets WFIRST-AFTA
  2015 Report}}} (\bibinfo {year} {2015}),\ \Eprint
  {https://arxiv.org/abs/1503.03757} {arXiv:1503.03757} \BibitemShut {NoStop}%
\bibitem [{\citenamefont {Louis}\ \emph {et~al.}(2025)\citenamefont {Louis},
  \citenamefont {La~Posta}, \citenamefont {Atkins} \emph
  {et~al.}}]{louis2025act}%
  \BibitemOpen
  \bibfield  {author} {\bibinfo {author} {\bibfnamefont {T.}~\bibnamefont
  {Louis}}, \bibinfo {author} {\bibfnamefont {A.}~\bibnamefont {La~Posta}},
  \bibinfo {author} {\bibfnamefont {Z.}~\bibnamefont {Atkins}}, \emph
  {et~al.},\ }\bibfield  {title} {\bibinfo {title} {{The Atacama Cosmology
  Telescope: DR6 power spectra, likelihoods and $\Lambda$CDM parameters}},\
  }\href {https://doi.org/10.1088/1475-7516/2025/11/062} {\bibfield  {journal}
  {\bibinfo  {journal} {Journal of Cosmology and Astroparticle Physics}\
  }\textbf {\bibinfo {volume} {2025}}\bibfield  {number} {\bibinfo  {number} {
  (11)},\ \bibinfo {pages} {062}},\ }\Eprint {https://arxiv.org/abs/2503.14452}
  {arXiv:2503.14452} \BibitemShut {NoStop}%
\bibitem [{\citenamefont {Benson}\ \emph {et~al.}(2014)\citenamefont {Benson},
  \citenamefont {Ade}, \citenamefont {Ahmed} \emph {et~al.}}]{benson2014spt3g}%
  \BibitemOpen
  \bibfield  {author} {\bibinfo {author} {\bibfnamefont {B.~A.}\ \bibnamefont
  {Benson}}, \bibinfo {author} {\bibfnamefont {P.~A.~R.}\ \bibnamefont {Ade}},
  \bibinfo {author} {\bibfnamefont {Z.}~\bibnamefont {Ahmed}}, \emph {et~al.},\
  }\bibfield  {title} {\bibinfo {title} {{SPT-3G: a next-generation cosmic
  microwave background polarization experiment on the South Pole telescope}},\
  }in\ \href@noop {} {\emph {\bibinfo {booktitle} {Millimeter, Submillimeter,
  and Far-Infrared Detectors and Instrumentation for Astronomy VII}}},\
  \bibinfo {series} {Proc. SPIE}, Vol.\ \bibinfo {volume} {9153}\ (\bibinfo
  {year} {2014})\ p.\ \bibinfo {pages} {91531P},\ \Eprint
  {https://arxiv.org/abs/1407.2973} {arXiv:1407.2973} \BibitemShut {NoStop}%
\bibitem [{\citenamefont {{Simons Observatory Collaboration}}\ \emph
  {et~al.}(2019)\citenamefont {{Simons Observatory Collaboration}},
  \citenamefont {Ade} \emph {et~al.}}]{ade2019simons}%
  \BibitemOpen
  \bibfield  {author} {\bibinfo {author} {\bibnamefont {{Simons Observatory
  Collaboration}}}, \bibinfo {author} {\bibfnamefont {P.}~\bibnamefont {Ade}},
  \emph {et~al.},\ }\bibfield  {title} {\bibinfo {title} {{The Simons
  Observatory: science goals and forecasts}},\ }\href@noop {} {\bibfield
  {journal} {\bibinfo  {journal} {Journal of Cosmology and Astroparticle
  Physics}\ }\textbf {\bibinfo {volume} {2019}}\bibfield  {number} {\bibinfo
  {number} { (02)},\ \bibinfo {pages} {056}},\ }\Eprint
  {https://arxiv.org/abs/1808.07445} {arXiv:1808.07445} \BibitemShut {NoStop}%
\bibitem [{\citenamefont {Amendola}\ \emph {et~al.}(2008)\citenamefont
  {Amendola}, \citenamefont {Kunz},\ and\ \citenamefont
  {Sapone}}]{amendola2008measuring}%
  \BibitemOpen
  \bibfield  {author} {\bibinfo {author} {\bibfnamefont {L.}~\bibnamefont
  {Amendola}}, \bibinfo {author} {\bibfnamefont {M.}~\bibnamefont {Kunz}},\
  and\ \bibinfo {author} {\bibfnamefont {D.}~\bibnamefont {Sapone}},\
  }\bibfield  {title} {\bibinfo {title} {Measuring the dark side (with weak
  lensing)},\ }\href {https://doi.org/10.1088/1475-7516/2008/04/013} {\bibfield
   {journal} {\bibinfo  {journal} {JCAP}\ }\textbf {\bibinfo {volume}
  {2008}}\bibfield  {number} {\bibinfo  {number} { (04)},\ \bibinfo {pages}
  {013}},\ }\Eprint {https://arxiv.org/abs/0704.2421} {0704.2421} \BibitemShut
  {NoStop}%
\bibitem [{\citenamefont {Bertschinger}\ and\ \citenamefont
  {Zukin}(2008)}]{bertschinger2008distinguishing}%
  \BibitemOpen
  \bibfield  {author} {\bibinfo {author} {\bibfnamefont {E.}~\bibnamefont
  {Bertschinger}}\ and\ \bibinfo {author} {\bibfnamefont {P.}~\bibnamefont
  {Zukin}},\ }\bibfield  {title} {\bibinfo {title} {Distinguishing modified
  gravity from dark energy},\ }\href
  {https://doi.org/10.1103/PhysRevD.78.024015} {\bibfield  {journal} {\bibinfo
  {journal} {Phys. Rev. D}\ }\textbf {\bibinfo {volume} {78}},\ \bibinfo
  {pages} {024015} (\bibinfo {year} {2008})},\ \Eprint
  {https://arxiv.org/abs/0801.2431} {0801.2431} \BibitemShut {NoStop}%
\bibitem [{\citenamefont {Pogosian}\ \emph {et~al.}(2010)\citenamefont
  {Pogosian}, \citenamefont {Silvestri}, \citenamefont {Koyama},\ and\
  \citenamefont {Zhao}}]{pogosian2010how}%
  \BibitemOpen
  \bibfield  {author} {\bibinfo {author} {\bibfnamefont {L.}~\bibnamefont
  {Pogosian}}, \bibinfo {author} {\bibfnamefont {A.}~\bibnamefont {Silvestri}},
  \bibinfo {author} {\bibfnamefont {K.}~\bibnamefont {Koyama}},\ and\ \bibinfo
  {author} {\bibfnamefont {G.-B.}\ \bibnamefont {Zhao}},\ }\bibfield  {title}
  {\bibinfo {title} {How to optimally parametrize deviations from general
  relativity in the evolution of cosmological perturbations},\ }\href
  {https://doi.org/10.1103/PhysRevD.81.104023} {\bibfield  {journal} {\bibinfo
  {journal} {Phys. Rev. D}\ }\textbf {\bibinfo {volume} {81}},\ \bibinfo
  {pages} {104023} (\bibinfo {year} {2010})},\ \Eprint
  {https://arxiv.org/abs/1002.2382} {1002.2382} \BibitemShut {NoStop}%
\bibitem [{\citenamefont {{Planck Collaboration}}\ \emph
  {et~al.}(2016)\citenamefont {{Planck Collaboration}}, \citenamefont {Ade}
  \emph {et~al.}}]{planck2015darkenergy}%
  \BibitemOpen
  \bibfield  {author} {\bibinfo {author} {\bibnamefont {{Planck
  Collaboration}}}, \bibinfo {author} {\bibfnamefont {P.~A.~R.}\ \bibnamefont
  {Ade}}, \emph {et~al.},\ }\bibfield  {title} {\bibinfo {title} {Planck 2015
  results. {XIV}. dark energy and modified gravity},\ }\href
  {https://doi.org/10.1051/0004-6361/201525814} {\bibfield  {journal} {\bibinfo
   {journal} {Astron. Astrophys.}\ }\textbf {\bibinfo {volume} {594}},\
  \bibinfo {pages} {A14} (\bibinfo {year} {2016})},\ \Eprint
  {https://arxiv.org/abs/1502.01590} {1502.01590} \BibitemShut {NoStop}%
\bibitem [{\citenamefont {Zhao}\ \emph {et~al.}(2009)\citenamefont {Zhao},
  \citenamefont {Pogosian}, \citenamefont {Silvestri},\ and\ \citenamefont
  {Zylberberg}}]{zhao2009searching}%
  \BibitemOpen
  \bibfield  {author} {\bibinfo {author} {\bibfnamefont {G.-B.}\ \bibnamefont
  {Zhao}}, \bibinfo {author} {\bibfnamefont {L.}~\bibnamefont {Pogosian}},
  \bibinfo {author} {\bibfnamefont {A.}~\bibnamefont {Silvestri}},\ and\
  \bibinfo {author} {\bibfnamefont {J.}~\bibnamefont {Zylberberg}},\ }\bibfield
   {title} {\bibinfo {title} {Searching for modified growth patterns with
  tomographic surveys},\ }\href {https://doi.org/10.1103/PhysRevD.79.083513}
  {\bibfield  {journal} {\bibinfo  {journal} {Phys. Rev. D}\ }\textbf {\bibinfo
  {volume} {79}},\ \bibinfo {pages} {083513} (\bibinfo {year} {2009})},\
  \Eprint {https://arxiv.org/abs/0809.3791} {0809.3791} \BibitemShut {NoStop}%
\bibitem [{\citenamefont {Zhao}\ \emph {et~al.}(2010)\citenamefont {Zhao},
  \citenamefont {Giannantonio}, \citenamefont {Pogosian}, \citenamefont
  {Silvestri}, \citenamefont {Bacon}, \citenamefont {Koyama}, \citenamefont
  {Nichol},\ and\ \citenamefont {Song}}]{zhao2010probing}%
  \BibitemOpen
  \bibfield  {author} {\bibinfo {author} {\bibfnamefont {G.-B.}\ \bibnamefont
  {Zhao}}, \bibinfo {author} {\bibfnamefont {T.}~\bibnamefont {Giannantonio}},
  \bibinfo {author} {\bibfnamefont {L.}~\bibnamefont {Pogosian}}, \bibinfo
  {author} {\bibfnamefont {A.}~\bibnamefont {Silvestri}}, \bibinfo {author}
  {\bibfnamefont {D.~J.}\ \bibnamefont {Bacon}}, \bibinfo {author}
  {\bibfnamefont {K.}~\bibnamefont {Koyama}}, \bibinfo {author} {\bibfnamefont
  {R.~C.}\ \bibnamefont {Nichol}},\ and\ \bibinfo {author} {\bibfnamefont
  {Y.-S.}\ \bibnamefont {Song}},\ }\bibfield  {title} {\bibinfo {title}
  {{Probing modifications of general relativity using current cosmological
  observations}},\ }\href {https://doi.org/10.1103/PhysRevD.81.103510}
  {\bibfield  {journal} {\bibinfo  {journal} {Physical Review D}\ }\textbf
  {\bibinfo {volume} {81}},\ \bibinfo {pages} {103510} (\bibinfo {year}
  {2010})},\ \Eprint {https://arxiv.org/abs/1003.0001} {arXiv:1003.0001}
  \BibitemShut {NoStop}%
\bibitem [{\citenamefont {Daniel}\ and\ \citenamefont
  {Linder}(2010)}]{daniel2010confronting}%
  \BibitemOpen
  \bibfield  {author} {\bibinfo {author} {\bibfnamefont {S.~F.}\ \bibnamefont
  {Daniel}}\ and\ \bibinfo {author} {\bibfnamefont {E.~V.}\ \bibnamefont
  {Linder}},\ }\bibfield  {title} {\bibinfo {title} {{Confronting general
  relativity with further cosmological data}},\ }\href
  {https://doi.org/10.1103/PhysRevD.82.103523} {\bibfield  {journal} {\bibinfo
  {journal} {Physical Review D}\ }\textbf {\bibinfo {volume} {82}},\ \bibinfo
  {pages} {103523} (\bibinfo {year} {2010})},\ \Eprint
  {https://arxiv.org/abs/1008.0397} {arXiv:1008.0397} \BibitemShut {NoStop}%
\bibitem [{\citenamefont {Garcia-Quintero}\ \emph {et~al.}(2020)\citenamefont
  {Garcia-Quintero}, \citenamefont {Ishak},\ and\ \citenamefont
  {Ning}}]{garciaquintero2020current}%
  \BibitemOpen
  \bibfield  {author} {\bibinfo {author} {\bibfnamefont {C.}~\bibnamefont
  {Garcia-Quintero}}, \bibinfo {author} {\bibfnamefont {M.}~\bibnamefont
  {Ishak}},\ and\ \bibinfo {author} {\bibfnamefont {O.}~\bibnamefont {Ning}},\
  }\bibfield  {title} {\bibinfo {title} {{Current constraints on deviations
  from General Relativity using binning in redshift and scale}},\ }\href@noop
  {} {\bibfield  {journal} {\bibinfo  {journal} {Journal of Cosmology and
  Astroparticle Physics}\ }\textbf {\bibinfo {volume} {2020}}\bibfield
  {number} {\bibinfo  {number} { (12)},\ \bibinfo {pages} {018}},\ }\Eprint
  {https://arxiv.org/abs/2010.12519} {arXiv:2010.12519} \BibitemShut {NoStop}%
\bibitem [{\citenamefont {Ishak}\ \emph {et~al.}(2025)\citenamefont {Ishak},
  \citenamefont {Pan}, \citenamefont {Calderon} \emph
  {et~al.}}]{ishak2025desi}%
  \BibitemOpen
  \bibfield  {author} {\bibinfo {author} {\bibfnamefont {M.}~\bibnamefont
  {Ishak}}, \bibinfo {author} {\bibfnamefont {J.}~\bibnamefont {Pan}}, \bibinfo
  {author} {\bibfnamefont {R.}~\bibnamefont {Calderon}}, \emph {et~al.},\
  }\bibfield  {title} {\bibinfo {title} {{Modified gravity constraints from the
  full shape modeling of clustering measurements from DESI 2024}},\ }\href
  {https://doi.org/10.1088/1475-7516/2025/09/053} {\bibfield  {journal}
  {\bibinfo  {journal} {Journal of Cosmology and Astroparticle Physics}\
  }\textbf {\bibinfo {volume} {2025}}\bibfield  {number} {\bibinfo  {number} {
  (09)},\ \bibinfo {pages} {053}},\ }\Eprint {https://arxiv.org/abs/2411.12026}
  {arXiv:2411.12026} \BibitemShut {NoStop}%
\bibitem [{\citenamefont {Pogosian}\ \emph {et~al.}(2022)\citenamefont
  {Pogosian}, \citenamefont {Raveri}, \citenamefont {Koyama}, \citenamefont
  {Martinelli}, \citenamefont {Silvestri}, \citenamefont {Zhao}, \citenamefont
  {Li}, \citenamefont {Peirone},\ and\ \citenamefont
  {Zucca}}]{pogosian2022imprints}%
  \BibitemOpen
  \bibfield  {author} {\bibinfo {author} {\bibfnamefont {L.}~\bibnamefont
  {Pogosian}}, \bibinfo {author} {\bibfnamefont {M.}~\bibnamefont {Raveri}},
  \bibinfo {author} {\bibfnamefont {K.}~\bibnamefont {Koyama}}, \bibinfo
  {author} {\bibfnamefont {M.}~\bibnamefont {Martinelli}}, \bibinfo {author}
  {\bibfnamefont {A.}~\bibnamefont {Silvestri}}, \bibinfo {author}
  {\bibfnamefont {G.-B.}\ \bibnamefont {Zhao}}, \bibinfo {author}
  {\bibfnamefont {J.}~\bibnamefont {Li}}, \bibinfo {author} {\bibfnamefont
  {S.}~\bibnamefont {Peirone}},\ and\ \bibinfo {author} {\bibfnamefont
  {A.}~\bibnamefont {Zucca}},\ }\bibfield  {title} {\bibinfo {title} {{Imprints
  of cosmological tensions in reconstructed gravity}},\ }\href@noop {}
  {\bibfield  {journal} {\bibinfo  {journal} {Nature Astronomy}\ }\textbf
  {\bibinfo {volume} {6}},\ \bibinfo {pages} {1484} (\bibinfo {year} {2022})},\
  \Eprint {https://arxiv.org/abs/2107.12992} {arXiv:2107.12992} \BibitemShut
  {NoStop}%
\bibitem [{\citenamefont {Raveri}\ \emph {et~al.}(2023)\citenamefont {Raveri},
  \citenamefont {Pogosian}, \citenamefont {Martinelli}, \citenamefont {Koyama},
  \citenamefont {Silvestri},\ and\ \citenamefont {Zhao}}]{raveri2023principal}%
  \BibitemOpen
  \bibfield  {author} {\bibinfo {author} {\bibfnamefont {M.}~\bibnamefont
  {Raveri}}, \bibinfo {author} {\bibfnamefont {L.}~\bibnamefont {Pogosian}},
  \bibinfo {author} {\bibfnamefont {M.}~\bibnamefont {Martinelli}}, \bibinfo
  {author} {\bibfnamefont {K.}~\bibnamefont {Koyama}}, \bibinfo {author}
  {\bibfnamefont {A.}~\bibnamefont {Silvestri}},\ and\ \bibinfo {author}
  {\bibfnamefont {G.-B.}\ \bibnamefont {Zhao}},\ }\bibfield  {title} {\bibinfo
  {title} {{Principal reconstructed modes of dark energy and gravity}},\
  }\href@noop {} {\bibfield  {journal} {\bibinfo  {journal} {Journal of
  Cosmology and Astroparticle Physics}\ }\textbf {\bibinfo {volume}
  {2023}}\bibfield  {number} {\bibinfo  {number} { (02)},\ \bibinfo {pages}
  {061}},\ }\Eprint {https://arxiv.org/abs/2107.12990} {arXiv:2107.12990}
  \BibitemShut {NoStop}%
\bibitem [{\citenamefont {Gallavotti}\ and\ \citenamefont
  {Silvestri}(2026{\natexlab{a}})}]{gallavotti2026reconstruction}%
  \BibitemOpen
  \bibfield  {author} {\bibinfo {author} {\bibfnamefont {M.~L.}\ \bibnamefont
  {Gallavotti}}\ and\ \bibinfo {author} {\bibfnamefont {A.}~\bibnamefont
  {Silvestri}},\ }\bibfield  {title} {\bibinfo {title} {{Reconstruction of
  Dynamical Dark Energy and Gravity from latest cosmological data}},\
  }\href@noop {} {\bibfield  {journal} {\bibinfo  {journal} {arXiv e-prints}\ }
  (\bibinfo {year} {2026}{\natexlab{a}})},\ \Eprint
  {https://arxiv.org/abs/2611.18558} {arXiv:2611.18558} \BibitemShut {NoStop}%
\bibitem [{\citenamefont {Farhang}\ and\ \citenamefont
  {Khosravi}(2023)}]{farhang2023reconstruction}%
  \BibitemOpen
  \bibfield  {author} {\bibinfo {author} {\bibfnamefont {M.}~\bibnamefont
  {Farhang}}\ and\ \bibinfo {author} {\bibfnamefont {N.}~\bibnamefont
  {Khosravi}},\ }\bibfield  {title} {\bibinfo {title} {{Reconstruction of a
  scale-dependent gravitational phase transition}},\ }\href@noop {} {\bibfield
  {journal} {\bibinfo  {journal} {The Astrophysical Journal}\ }\textbf
  {\bibinfo {volume} {958}},\ \bibinfo {pages} {6} (\bibinfo {year} {2023})},\
  \Eprint {https://arxiv.org/abs/2306.14014} {arXiv:2306.14014} \BibitemShut
  {NoStop}%
\bibitem [{\citenamefont {{Euclid Collaboration}}\ \emph
  {et~al.}(2026)\citenamefont {{Euclid Collaboration}}, \citenamefont
  {Albuquerque}, \citenamefont {Frusciante} \emph {et~al.}}]{euclidprep103}%
  \BibitemOpen
  \bibfield  {author} {\bibinfo {author} {\bibnamefont {{Euclid
  Collaboration}}}, \bibinfo {author} {\bibfnamefont {I.~S.}\ \bibnamefont
  {Albuquerque}}, \bibinfo {author} {\bibfnamefont {N.}~\bibnamefont
  {Frusciante}}, \emph {et~al.},\ }\bibfield  {title} {\bibinfo {title}
  {{Euclid preparation: CIII. Constraining parameterised models of
  modifications of gravity with the spectroscopic and photometric primary
  probes}},\ }\href@noop {} {\bibfield  {journal} {\bibinfo  {journal}
  {Astronomy \& Astrophysics}\ }\textbf {\bibinfo {volume} {713}},\ \bibinfo
  {pages} {A214} (\bibinfo {year} {2026})},\ \Eprint
  {https://arxiv.org/abs/2506.03008} {arXiv:2506.03008} \BibitemShut {NoStop}%
\bibitem [{\citenamefont {Duane}\ \emph {et~al.}(1987)\citenamefont {Duane},
  \citenamefont {Kennedy}, \citenamefont {Pendleton},\ and\ \citenamefont
  {Roweth}}]{duane1987hybrid}%
  \BibitemOpen
  \bibfield  {author} {\bibinfo {author} {\bibfnamefont {S.}~\bibnamefont
  {Duane}}, \bibinfo {author} {\bibfnamefont {A.~D.}\ \bibnamefont {Kennedy}},
  \bibinfo {author} {\bibfnamefont {B.~J.}\ \bibnamefont {Pendleton}},\ and\
  \bibinfo {author} {\bibfnamefont {D.}~\bibnamefont {Roweth}},\ }\bibfield
  {title} {\bibinfo {title} {{Hybrid Monte Carlo}},\ }\href@noop {} {\bibfield
  {journal} {\bibinfo  {journal} {Physics Letters B}\ }\textbf {\bibinfo
  {volume} {195}},\ \bibinfo {pages} {216} (\bibinfo {year}
  {1987})}\BibitemShut {NoStop}%
\bibitem [{\citenamefont {Neal}(2011)}]{neal2011mcmc}%
  \BibitemOpen
  \bibfield  {author} {\bibinfo {author} {\bibfnamefont {R.~M.}\ \bibnamefont
  {Neal}},\ }\bibfield  {title} {\bibinfo {title} {{MCMC using Hamiltonian
  dynamics}},\ }in\ \href@noop {} {\emph {\bibinfo {booktitle} {Handbook of
  Markov Chain Monte Carlo}}}\ (\bibinfo  {publisher} {Chapman and Hall/CRC},\
  \bibinfo {year} {2011})\ \Eprint {https://arxiv.org/abs/1206.1901}
  {arXiv:1206.1901} \BibitemShut {NoStop}%
\bibitem [{\citenamefont {Hoffman}\ and\ \citenamefont
  {Gelman}(2014)}]{hoffman2014no}%
  \BibitemOpen
  \bibfield  {author} {\bibinfo {author} {\bibfnamefont {M.~D.}\ \bibnamefont
  {Hoffman}}\ and\ \bibinfo {author} {\bibfnamefont {A.}~\bibnamefont
  {Gelman}},\ }\bibfield  {title} {\bibinfo {title} {{The No-U-Turn sampler:
  adaptively setting path lengths in Hamiltonian Monte Carlo}},\ }\href@noop {}
  {\bibfield  {journal} {\bibinfo  {journal} {Journal of Machine Learning
  Research}\ }\textbf {\bibinfo {volume} {15}},\ \bibinfo {pages} {1593}
  (\bibinfo {year} {2014})},\ \Eprint {https://arxiv.org/abs/1111.4246}
  {arXiv:1111.4246} \BibitemShut {NoStop}%
\bibitem [{\citenamefont {Blei}\ \emph {et~al.}(2017)\citenamefont {Blei},
  \citenamefont {Kucukelbir},\ and\ \citenamefont
  {McAuliffe}}]{blei2017variational}%
  \BibitemOpen
  \bibfield  {author} {\bibinfo {author} {\bibfnamefont {D.~M.}\ \bibnamefont
  {Blei}}, \bibinfo {author} {\bibfnamefont {A.}~\bibnamefont {Kucukelbir}},\
  and\ \bibinfo {author} {\bibfnamefont {J.~D.}\ \bibnamefont {McAuliffe}},\
  }\bibfield  {title} {\bibinfo {title} {{Variational inference: a review for
  statisticians}},\ }\href {https://doi.org/10.1080/01621459.2017.1285773}
  {\bibfield  {journal} {\bibinfo  {journal} {Journal of the American
  Statistical Association}\ }\textbf {\bibinfo {volume} {112}},\ \bibinfo
  {pages} {859} (\bibinfo {year} {2017})},\ \Eprint
  {https://arxiv.org/abs/1601.00670} {arXiv:1601.00670} \BibitemShut {NoStop}%
\bibitem [{\citenamefont {Beskos}\ \emph {et~al.}(2013)\citenamefont {Beskos},
  \citenamefont {Pillai}, \citenamefont {Roberts}, \citenamefont {Sanz-Serna},\
  and\ \citenamefont {Stuart}}]{beskos2013optimal}%
  \BibitemOpen
  \bibfield  {author} {\bibinfo {author} {\bibfnamefont {A.}~\bibnamefont
  {Beskos}}, \bibinfo {author} {\bibfnamefont {N.~S.}\ \bibnamefont {Pillai}},
  \bibinfo {author} {\bibfnamefont {G.~O.}\ \bibnamefont {Roberts}}, \bibinfo
  {author} {\bibfnamefont {J.~M.}\ \bibnamefont {Sanz-Serna}},\ and\ \bibinfo
  {author} {\bibfnamefont {A.~M.}\ \bibnamefont {Stuart}},\ }\bibfield  {title}
  {\bibinfo {title} {{Optimal tuning of the hybrid Monte Carlo algorithm}},\
  }\href@noop {} {\bibfield  {journal} {\bibinfo  {journal} {Bernoulli}\
  }\textbf {\bibinfo {volume} {19}},\ \bibinfo {pages} {1501} (\bibinfo {year}
  {2013})},\ \Eprint {https://arxiv.org/abs/1001.4460} {arXiv:1001.4460}
  \BibitemShut {NoStop}%
\bibitem [{\citenamefont {Skilling}(2004)}]{skilling2004nested}%
  \BibitemOpen
  \bibfield  {author} {\bibinfo {author} {\bibfnamefont {J.}~\bibnamefont
  {Skilling}},\ }\bibfield  {title} {\bibinfo {title} {{Nested Sampling}},\
  }in\ \href {https://doi.org/10.1063/1.1835238} {\emph {\bibinfo {booktitle}
  {Bayesian Inference and Maximum Entropy Methods in Science and
  Engineering}}},\ \bibinfo {series} {American Institute of Physics Conference
  Series}, Vol.\ \bibinfo {volume} {735}\ (\bibinfo {year} {2004})\ pp.\
  \bibinfo {pages} {395--405}\BibitemShut {NoStop}%
\bibitem [{\citenamefont {Skilling}(2006)}]{skilling2006nested}%
  \BibitemOpen
  \bibfield  {author} {\bibinfo {author} {\bibfnamefont {J.}~\bibnamefont
  {Skilling}},\ }\bibfield  {title} {\bibinfo {title} {{Nested sampling for
  general Bayesian computation}},\ }\href {https://doi.org/10.1214/06-BA127}
  {\bibfield  {journal} {\bibinfo  {journal} {Bayesian Analysis}\ }\textbf
  {\bibinfo {volume} {1}},\ \bibinfo {pages} {833} (\bibinfo {year}
  {2006})}\BibitemShut {NoStop}%
\bibitem [{\citenamefont {Feroz}\ and\ \citenamefont
  {Hobson}(2008)}]{feroz2008multimodal}%
  \BibitemOpen
  \bibfield  {author} {\bibinfo {author} {\bibfnamefont {F.}~\bibnamefont
  {Feroz}}\ and\ \bibinfo {author} {\bibfnamefont {M.~P.}\ \bibnamefont
  {Hobson}},\ }\bibfield  {title} {\bibinfo {title} {{Multimodal nested
  sampling: an efficient and robust alternative to Markov Chain Monte Carlo
  methods for astronomical data analyses}},\ }\href
  {https://doi.org/10.1111/j.1365-2966.2007.12353.x} {\bibfield  {journal}
  {\bibinfo  {journal} {Monthly Notices of the Royal Astronomical Society}\
  }\textbf {\bibinfo {volume} {384}},\ \bibinfo {pages} {449} (\bibinfo {year}
  {2008})},\ \Eprint {https://arxiv.org/abs/0704.3704} {arXiv:0704.3704}
  \BibitemShut {NoStop}%
\bibitem [{\citenamefont {Feroz}\ \emph {et~al.}(2009)\citenamefont {Feroz},
  \citenamefont {Hobson},\ and\ \citenamefont {Bridges}}]{feroz2009multinest}%
  \BibitemOpen
  \bibfield  {author} {\bibinfo {author} {\bibfnamefont {F.}~\bibnamefont
  {Feroz}}, \bibinfo {author} {\bibfnamefont {M.~P.}\ \bibnamefont {Hobson}},\
  and\ \bibinfo {author} {\bibfnamefont {M.}~\bibnamefont {Bridges}},\
  }\bibfield  {title} {\bibinfo {title} {{MULTINEST: an efficient and robust
  Bayesian inference tool for cosmology and particle physics}},\ }\href
  {https://doi.org/10.1111/j.1365-2966.2009.14548.x} {\bibfield  {journal}
  {\bibinfo  {journal} {Monthly Notices of the Royal Astronomical Society}\
  }\textbf {\bibinfo {volume} {398}},\ \bibinfo {pages} {1601} (\bibinfo {year}
  {2009})},\ \Eprint {https://arxiv.org/abs/0809.3437} {arXiv:0809.3437}
  \BibitemShut {NoStop}%
\bibitem [{\citenamefont {Feroz}\ \emph {et~al.}(2019)\citenamefont {Feroz},
  \citenamefont {Hobson}, \citenamefont {Cameron},\ and\ \citenamefont
  {Pettitt}}]{feroz2019importance}%
  \BibitemOpen
  \bibfield  {author} {\bibinfo {author} {\bibfnamefont {F.}~\bibnamefont
  {Feroz}}, \bibinfo {author} {\bibfnamefont {M.~P.}\ \bibnamefont {Hobson}},
  \bibinfo {author} {\bibfnamefont {E.}~\bibnamefont {Cameron}},\ and\ \bibinfo
  {author} {\bibfnamefont {A.~N.}\ \bibnamefont {Pettitt}},\ }\bibfield
  {title} {\bibinfo {title} {{Importance Nested Sampling and the MultiNest
  Algorithm}},\ }\href {https://doi.org/10.21105/astro.1306.2144} {\bibfield
  {journal} {\bibinfo  {journal} {The Open Journal of Astrophysics}\ }\textbf
  {\bibinfo {volume} {2}},\ \bibinfo {pages} {10} (\bibinfo {year} {2019})},\
  \Eprint {https://arxiv.org/abs/1306.2144} {arXiv:1306.2144} \BibitemShut
  {NoStop}%
\bibitem [{\citenamefont {Handley}\ \emph
  {et~al.}(2015{\natexlab{a}})\citenamefont {Handley}, \citenamefont {Hobson},\
  and\ \citenamefont {Lasenby}}]{handley2015polychorda}%
  \BibitemOpen
  \bibfield  {author} {\bibinfo {author} {\bibfnamefont {W.~J.}\ \bibnamefont
  {Handley}}, \bibinfo {author} {\bibfnamefont {M.~P.}\ \bibnamefont
  {Hobson}},\ and\ \bibinfo {author} {\bibfnamefont {A.~N.}\ \bibnamefont
  {Lasenby}},\ }\bibfield  {title} {\bibinfo {title} {{PolyChord: nested
  sampling for cosmology}},\ }\href {https://doi.org/10.1093/mnrasl/slv047}
  {\bibfield  {journal} {\bibinfo  {journal} {Monthly Notices of the Royal
  Astronomical Society}\ }\textbf {\bibinfo {volume} {450}},\ \bibinfo {pages}
  {L61} (\bibinfo {year} {2015}{\natexlab{a}})},\ \bibinfo {note}
  {\url{https://github.com/PolyChord/PolyChordLite}},\ \Eprint
  {https://arxiv.org/abs/1502.01856} {arXiv:1502.01856} \BibitemShut {NoStop}%
\bibitem [{\citenamefont {Handley}\ \emph
  {et~al.}(2015{\natexlab{b}})\citenamefont {Handley}, \citenamefont {Hobson},\
  and\ \citenamefont {Lasenby}}]{handley2015polychordb}%
  \BibitemOpen
  \bibfield  {author} {\bibinfo {author} {\bibfnamefont {W.~J.}\ \bibnamefont
  {Handley}}, \bibinfo {author} {\bibfnamefont {M.~P.}\ \bibnamefont
  {Hobson}},\ and\ \bibinfo {author} {\bibfnamefont {A.~N.}\ \bibnamefont
  {Lasenby}},\ }\bibfield  {title} {\bibinfo {title} {{PolyChord:
  next-generation nested sampling}},\ }\href
  {https://doi.org/10.1093/mnras/stv1911} {\bibfield  {journal} {\bibinfo
  {journal} {Monthly Notices of the Royal Astronomical Society}\ }\textbf
  {\bibinfo {volume} {453}},\ \bibinfo {pages} {4384} (\bibinfo {year}
  {2015}{\natexlab{b}})},\ \Eprint {https://arxiv.org/abs/1506.00171}
  {arXiv:1506.00171} \BibitemShut {NoStop}%
\bibitem [{\citenamefont {Mootoovaloo}\ \emph {et~al.}(2024)\citenamefont
  {Mootoovaloo}, \citenamefont {Ruiz-Zapatero}, \citenamefont
  {Garc\'ia-Garc\'ia},\ and\ \citenamefont
  {Alonso}}]{mootoovaloo2024assessment}%
  \BibitemOpen
  \bibfield  {author} {\bibinfo {author} {\bibfnamefont {A.}~\bibnamefont
  {Mootoovaloo}}, \bibinfo {author} {\bibfnamefont {J.}~\bibnamefont
  {Ruiz-Zapatero}}, \bibinfo {author} {\bibfnamefont {C.}~\bibnamefont
  {Garc\'ia-Garc\'ia}},\ and\ \bibinfo {author} {\bibfnamefont
  {D.}~\bibnamefont {Alonso}},\ }\bibfield  {title} {\bibinfo {title}
  {{Assessment of gradient-based samplers in standard cosmological
  likelihoods}},\ }\href {https://doi.org/10.1093/mnras/stae2138} {\bibfield
  {journal} {\bibinfo  {journal} {Monthly Notices of the Royal Astronomical
  Society}\ }\textbf {\bibinfo {volume} {534}},\ \bibinfo {pages} {1668}
  (\bibinfo {year} {2024})},\ \Eprint {https://arxiv.org/abs/2406.04725}
  {arXiv:2406.04725} \BibitemShut {NoStop}%
\bibitem [{\citenamefont {Campagne}\ \emph {et~al.}(2023)\citenamefont
  {Campagne}, \citenamefont {Lanusse}, \citenamefont {Zuntz}, \citenamefont
  {Boucaud}, \citenamefont {Casas}, \citenamefont {Karamanis}, \citenamefont
  {Kirkby}, \citenamefont {Lanzieri}, \citenamefont {Peel},\ and\ \citenamefont
  {Li}}]{campagne2023jaxcosmo}%
  \BibitemOpen
  \bibfield  {author} {\bibinfo {author} {\bibfnamefont {J.-E.}\ \bibnamefont
  {Campagne}}, \bibinfo {author} {\bibfnamefont {F.}~\bibnamefont {Lanusse}},
  \bibinfo {author} {\bibfnamefont {J.}~\bibnamefont {Zuntz}}, \bibinfo
  {author} {\bibfnamefont {A.}~\bibnamefont {Boucaud}}, \bibinfo {author}
  {\bibfnamefont {S.}~\bibnamefont {Casas}}, \bibinfo {author} {\bibfnamefont
  {M.}~\bibnamefont {Karamanis}}, \bibinfo {author} {\bibfnamefont
  {D.}~\bibnamefont {Kirkby}}, \bibinfo {author} {\bibfnamefont
  {D.}~\bibnamefont {Lanzieri}}, \bibinfo {author} {\bibfnamefont
  {A.}~\bibnamefont {Peel}},\ and\ \bibinfo {author} {\bibfnamefont
  {Y.}~\bibnamefont {Li}},\ }\bibfield  {title} {\bibinfo {title} {{JAX-COSMO:
  An end-to-end differentiable and GPU accelerated cosmology library}},\ }\href
  {https://doi.org/10.21105/astro.2302.05163} {\bibfield  {journal} {\bibinfo
  {journal} {The Open Journal of Astrophysics}\ }\textbf {\bibinfo {volume}
  {6}},\ \bibinfo {pages} {15} (\bibinfo {year} {2023})},\ \bibinfo {note}
  {\url{https://github.com/DifferentiableUniverseInitiative/jax_cosmo}},\
  \Eprint {https://arxiv.org/abs/2302.05163} {arXiv:2302.05163} \BibitemShut
  {NoStop}%
\bibitem [{\citenamefont {Ruiz-Zapatero}\ \emph {et~al.}(2024)\citenamefont
  {Ruiz-Zapatero}, \citenamefont {Alonso}, \citenamefont {Garc\'ia-Garc\'ia},
  \citenamefont {Nicola}, \citenamefont {Mootoovaloo}, \citenamefont
  {Sullivan}, \citenamefont {Bonici},\ and\ \citenamefont
  {Ferreira}}]{ruizzapatero2024limberjack}%
  \BibitemOpen
  \bibfield  {author} {\bibinfo {author} {\bibfnamefont {J.}~\bibnamefont
  {Ruiz-Zapatero}}, \bibinfo {author} {\bibfnamefont {D.}~\bibnamefont
  {Alonso}}, \bibinfo {author} {\bibfnamefont {C.}~\bibnamefont
  {Garc\'ia-Garc\'ia}}, \bibinfo {author} {\bibfnamefont {A.}~\bibnamefont
  {Nicola}}, \bibinfo {author} {\bibfnamefont {A.}~\bibnamefont {Mootoovaloo}},
  \bibinfo {author} {\bibfnamefont {J.~M.}\ \bibnamefont {Sullivan}}, \bibinfo
  {author} {\bibfnamefont {M.}~\bibnamefont {Bonici}},\ and\ \bibinfo {author}
  {\bibfnamefont {P.~G.}\ \bibnamefont {Ferreira}},\ }\bibfield  {title}
  {\bibinfo {title} {{LimberJack.jl: auto-differentiable methods for angular
  power spectra analyses}},\ }\href {https://doi.org/10.21105/astro.2310.08306}
  {\bibfield  {journal} {\bibinfo  {journal} {The Open Journal of
  Astrophysics}\ }\textbf {\bibinfo {volume} {7}},\ \bibinfo {pages} {11}
  (\bibinfo {year} {2024})},\ \bibinfo {note}
  {\url{https://github.com/JaimeRZP/LimberJack.jl}},\ \Eprint
  {https://arxiv.org/abs/2310.08306} {arXiv:2310.08306} \BibitemShut {NoStop}%
\bibitem [{\citenamefont {Reymond}\ \emph {et~al.}(2026)\citenamefont
  {Reymond}, \citenamefont {Reeves}, \citenamefont {Zhang},\ and\ \citenamefont
  {Refregier}}]{reymond2026swiftcl}%
  \BibitemOpen
  \bibfield  {author} {\bibinfo {author} {\bibfnamefont {L.}~\bibnamefont
  {Reymond}}, \bibinfo {author} {\bibfnamefont {A.}~\bibnamefont {Reeves}},
  \bibinfo {author} {\bibfnamefont {P.}~\bibnamefont {Zhang}},\ and\ \bibinfo
  {author} {\bibfnamefont {A.}~\bibnamefont {Refregier}},\ }\bibfield  {title}
  {\bibinfo {title} {{SwiftC$_\ell$: fast differentiable angular power spectra
  beyond Limber}},\ }\href {https://doi.org/10.1088/1475-7516/2026/01/043}
  {\bibfield  {journal} {\bibinfo  {journal} {Journal of Cosmology and
  Astroparticle Physics}\ }\textbf {\bibinfo {volume} {2026}}\bibfield
  {number} {\bibinfo  {number} { (01)},\ \bibinfo {pages} {043}},\ }\bibinfo
  {note} {\url{https://cosmo-gitlab.phys.ethz.ch/cosmo_public/swiftcl}},\
  \Eprint {https://arxiv.org/abs/2505.22718} {arXiv:2505.22718} \BibitemShut
  {NoStop}%
\bibitem [{\citenamefont {Chiarenza}\ \emph {et~al.}(2026)\citenamefont
  {Chiarenza}, \citenamefont {Bonici}, \citenamefont {Camera}, \citenamefont
  {Fabbian}, \citenamefont {Garc{\'i}a-Garc{\'i}a}, \citenamefont {Krolewski},\
  and\ \citenamefont {Percival}}]{chiarenza2026blast}%
  \BibitemOpen
  \bibfield  {author} {\bibinfo {author} {\bibfnamefont {S.}~\bibnamefont
  {Chiarenza}}, \bibinfo {author} {\bibfnamefont {M.}~\bibnamefont {Bonici}},
  \bibinfo {author} {\bibfnamefont {S.}~\bibnamefont {Camera}}, \bibinfo
  {author} {\bibfnamefont {G.}~\bibnamefont {Fabbian}}, \bibinfo {author}
  {\bibfnamefont {C.}~\bibnamefont {Garc{\'i}a-Garc{\'i}a}}, \bibinfo {author}
  {\bibfnamefont {A.}~\bibnamefont {Krolewski}},\ and\ \bibinfo {author}
  {\bibfnamefont {W.~J.}\ \bibnamefont {Percival}},\ }\bibfield  {title}
  {\bibinfo {title} {{Blast.jl: Differentiable Non-Limber Power Spectra for
  Joint Clustering, Shear, and CMB lensing Analyses}},\ }\href@noop {}
  {\bibfield  {journal} {\bibinfo  {journal} {The Open Journal of
  Astrophysics}\ }\textbf {\bibinfo {volume} {9}} (\bibinfo {year} {2026})},\
  \bibinfo {note} {\url{https://github.com/sofiachiarenza/Blast.jl}},\ \Eprint
  {https://arxiv.org/abs/2609.01855} {arXiv:2609.01855} \BibitemShut {NoStop}%
\bibitem [{\citenamefont {Balkenhol}\ \emph {et~al.}(2024)\citenamefont
  {Balkenhol}, \citenamefont {Trendafilova}, \citenamefont {Benabed},\ and\
  \citenamefont {Galli}}]{balkenhol2024candl}%
  \BibitemOpen
  \bibfield  {author} {\bibinfo {author} {\bibfnamefont {L.}~\bibnamefont
  {Balkenhol}}, \bibinfo {author} {\bibfnamefont {C.}~\bibnamefont
  {Trendafilova}}, \bibinfo {author} {\bibfnamefont {K.}~\bibnamefont
  {Benabed}},\ and\ \bibinfo {author} {\bibfnamefont {S.}~\bibnamefont
  {Galli}},\ }\bibfield  {title} {\bibinfo {title} {{candl: cosmic microwave
  background analysis with a differentiable likelihood}},\ }\href@noop {}
  {\bibfield  {journal} {\bibinfo  {journal} {Astronomy \& Astrophysics}\
  }\textbf {\bibinfo {volume} {686}},\ \bibinfo {pages} {A10} (\bibinfo {year}
  {2024})},\ \bibinfo {note} {\url{https://github.com/Lbalkenhol/candl}},\
  \Eprint {https://arxiv.org/abs/2401.13433} {arXiv:2401.13433} \BibitemShut
  {NoStop}%
\bibitem [{\citenamefont {Qi}\ \emph {et~al.}(2026)\citenamefont {Qi},
  \citenamefont {Zhang},\ and\ \citenamefont {Zhang}}]{qi2026hicosmo}%
  \BibitemOpen
  \bibfield  {author} {\bibinfo {author} {\bibfnamefont {J.-Z.}\ \bibnamefont
  {Qi}}, \bibinfo {author} {\bibfnamefont {J.-F.}\ \bibnamefont {Zhang}},\ and\
  \bibinfo {author} {\bibfnamefont {X.}~\bibnamefont {Zhang}},\ }\bibfield
  {title} {\bibinfo {title} {{HIcosmo: a differentiable JAX-based framework for
  cosmology inference}},\ }\href@noop {} {\bibfield  {journal} {\bibinfo
  {journal} {arXiv e-prints}\ } (\bibinfo {year} {2026})},\ \bibinfo {note}
  {\url{https://github.com/JingZhaoQi/hicosmo-jax}},\ \Eprint
  {https://arxiv.org/abs/2606.28175} {arXiv:2606.28175} \BibitemShut {NoStop}%
\bibitem [{\citenamefont {de~Mattia}\ \emph {et~al.}(2026)\citenamefont
  {de~Mattia} \emph {et~al.}}]{desilike_repo}%
  \BibitemOpen
  \bibfield  {author} {\bibinfo {author} {\bibfnamefont {A.}~\bibnamefont
  {de~Mattia}} \emph {et~al.},\ }\href@noop {} {\bibinfo {title} {{desilike:
  cosmological inference framework used by the Dark Energy Spectroscopic
  Instrument}}},\ \bibinfo {howpublished}
  {\url{https://github.com/cosmodesi/desilike}} (\bibinfo {year}
  {2026})\BibitemShut {NoStop}%
\bibitem [{\citenamefont {Lewis}\ \emph {et~al.}(2000)\citenamefont {Lewis},
  \citenamefont {Challinor},\ and\ \citenamefont
  {Lasenby}}]{lewis2000efficient}%
  \BibitemOpen
  \bibfield  {author} {\bibinfo {author} {\bibfnamefont {A.}~\bibnamefont
  {Lewis}}, \bibinfo {author} {\bibfnamefont {A.}~\bibnamefont {Challinor}},\
  and\ \bibinfo {author} {\bibfnamefont {A.}~\bibnamefont {Lasenby}},\
  }\bibfield  {title} {\bibinfo {title} {{Efficient computation of CMB
  anisotropies in closed FRW models}},\ }\href@noop {} {\bibfield  {journal}
  {\bibinfo  {journal} {The Astrophysical Journal}\ }\textbf {\bibinfo {volume}
  {538}},\ \bibinfo {pages} {473} (\bibinfo {year} {2000})},\ \Eprint
  {https://arxiv.org/abs/astro-ph/9911177} {arXiv:astro-ph/9911177}
  \BibitemShut {NoStop}%
\bibitem [{\citenamefont {Lewis}(2026)}]{lewis2026camb}%
  \BibitemOpen
  \bibfield  {author} {\bibinfo {author} {\bibfnamefont {A.}~\bibnamefont
  {Lewis}},\ }\bibfield  {title} {\bibinfo {title} {{CAMB 2: cosmological power
  spectra for high-precision surveys}},\ }\href
  {https://doi.org/10.1088/1475-7516/2026/10/013} {\bibfield  {journal}
  {\bibinfo  {journal} {Journal of Cosmology and Astroparticle Physics}\
  }\textbf {\bibinfo {volume} {2026}}\bibfield  {number} {\bibinfo  {number} {
  (10)},\ \bibinfo {pages} {013}},\ }\bibinfo {note}
  {\url{https://github.com/cmbant/CAMB}, version~2.0.5},\ \Eprint
  {https://arxiv.org/abs/2607.14854} {arXiv:2607.14854} \BibitemShut {NoStop}%
\bibitem [{\citenamefont {Lesgourgues}(2011)}]{lesgourgues2011cosmic}%
  \BibitemOpen
  \bibfield  {author} {\bibinfo {author} {\bibfnamefont {J.}~\bibnamefont
  {Lesgourgues}},\ }\bibfield  {title} {\bibinfo {title} {{The Cosmic Linear
  Anisotropy Solving System (CLASS) I: Overview}},\ }\href@noop {} {\bibfield
  {journal} {\bibinfo  {journal} {arXiv e-prints}\ } (\bibinfo {year}
  {2011})},\ \bibinfo {note} {\url{https://github.com/lesgourg/class_public},
  versions~3.3.4 and 3.4.3},\ \Eprint {https://arxiv.org/abs/1104.2932}
  {arXiv:1104.2932} \BibitemShut {NoStop}%
\bibitem [{\citenamefont {Blas}\ \emph {et~al.}(2011)\citenamefont {Blas},
  \citenamefont {Lesgourgues},\ and\ \citenamefont {Tram}}]{blas2011cosmic}%
  \BibitemOpen
  \bibfield  {author} {\bibinfo {author} {\bibfnamefont {D.}~\bibnamefont
  {Blas}}, \bibinfo {author} {\bibfnamefont {J.}~\bibnamefont {Lesgourgues}},\
  and\ \bibinfo {author} {\bibfnamefont {T.}~\bibnamefont {Tram}},\ }\bibfield
  {title} {\bibinfo {title} {{The Cosmic Linear Anisotropy Solving System
  (CLASS) II: approximation schemes}},\ }\href@noop {} {\bibfield  {journal}
  {\bibinfo  {journal} {Journal of Cosmology and Astroparticle Physics}\
  }\textbf {\bibinfo {volume} {2011}}\bibfield  {number} {\bibinfo  {number} {
  (07)},\ \bibinfo {pages} {034}},\ }\Eprint {https://arxiv.org/abs/1104.2933}
  {arXiv:1104.2933} \BibitemShut {NoStop}%
\bibitem [{\citenamefont {Storchi}\ \emph {et~al.}(2026)\citenamefont
  {Storchi}, \citenamefont {Campeti}, \citenamefont {Lattanzi}, \citenamefont
  {Antonini}, \citenamefont {Calore},\ and\ \citenamefont
  {Lubrano}}]{storchi2026gcamb}%
  \BibitemOpen
  \bibfield  {author} {\bibinfo {author} {\bibfnamefont {L.}~\bibnamefont
  {Storchi}}, \bibinfo {author} {\bibfnamefont {P.}~\bibnamefont {Campeti}},
  \bibinfo {author} {\bibfnamefont {M.}~\bibnamefont {Lattanzi}}, \bibinfo
  {author} {\bibfnamefont {N.}~\bibnamefont {Antonini}}, \bibinfo {author}
  {\bibfnamefont {E.}~\bibnamefont {Calore}},\ and\ \bibinfo {author}
  {\bibfnamefont {P.}~\bibnamefont {Lubrano}},\ }\bibfield  {title} {\bibinfo
  {title} {{gCAMB: A GPU-accelerated Boltzmann solver for next-generation
  cosmological surveys}},\ }\href@noop {} {\bibfield  {journal} {\bibinfo
  {journal} {Astronomy and Computing}\ }\textbf {\bibinfo {volume} {55}},\
  \bibinfo {pages} {101038} (\bibinfo {year} {2026})},\ \Eprint
  {https://arxiv.org/abs/2509.25110} {arXiv:2509.25110} \BibitemShut {NoStop}%
\bibitem [{\citenamefont {Albers}\ \emph {et~al.}(2019)\citenamefont {Albers},
  \citenamefont {Fidler}, \citenamefont {Lesgourgues}, \citenamefont
  {Sch{\"o}neberg},\ and\ \citenamefont {Torrado}}]{albers2019cosmicnet}%
  \BibitemOpen
  \bibfield  {author} {\bibinfo {author} {\bibfnamefont {J.}~\bibnamefont
  {Albers}}, \bibinfo {author} {\bibfnamefont {C.}~\bibnamefont {Fidler}},
  \bibinfo {author} {\bibfnamefont {J.}~\bibnamefont {Lesgourgues}}, \bibinfo
  {author} {\bibfnamefont {N.}~\bibnamefont {Sch{\"o}neberg}},\ and\ \bibinfo
  {author} {\bibfnamefont {J.}~\bibnamefont {Torrado}},\ }\bibfield  {title}
  {\bibinfo {title} {{CosmicNet. Part I. Physics-driven implementation of
  neural networks within Einstein-Boltzmann Solvers}},\ }\href@noop {}
  {\bibfield  {journal} {\bibinfo  {journal} {Journal of Cosmology and
  Astroparticle Physics}\ }\textbf {\bibinfo {volume} {2019}}\bibfield
  {number} {\bibinfo  {number} { (9)},\ \bibinfo {pages} {028}},\ }\Eprint
  {https://arxiv.org/abs/1907.05764} {arXiv:1907.05764} \BibitemShut {NoStop}%
\bibitem [{\citenamefont {G{\"u}nther}\ \emph {et~al.}(2022)\citenamefont
  {G{\"u}nther}, \citenamefont {Lesgourgues}, \citenamefont {Samaras},
  \citenamefont {Sch{\"o}neberg}, \citenamefont {Stadtmann}, \citenamefont
  {Fidler},\ and\ \citenamefont {Torrado}}]{gunther2022cosmicnet}%
  \BibitemOpen
  \bibfield  {author} {\bibinfo {author} {\bibfnamefont {S.}~\bibnamefont
  {G{\"u}nther}}, \bibinfo {author} {\bibfnamefont {J.}~\bibnamefont
  {Lesgourgues}}, \bibinfo {author} {\bibfnamefont {G.}~\bibnamefont
  {Samaras}}, \bibinfo {author} {\bibfnamefont {N.}~\bibnamefont
  {Sch{\"o}neberg}}, \bibinfo {author} {\bibfnamefont {F.}~\bibnamefont
  {Stadtmann}}, \bibinfo {author} {\bibfnamefont {C.}~\bibnamefont {Fidler}},\
  and\ \bibinfo {author} {\bibfnamefont {J.}~\bibnamefont {Torrado}},\
  }\bibfield  {title} {\bibinfo {title} {{CosmicNet II: emulating extended
  cosmologies with efficient and accurate neural networks}},\ }\href@noop {}
  {\bibfield  {journal} {\bibinfo  {journal} {Journal of Cosmology and
  Astroparticle Physics}\ }\textbf {\bibinfo {volume} {2022}}\bibfield
  {number} {\bibinfo  {number} { (11)},\ \bibinfo {pages} {035}},\ }\bibinfo
  {note} {\url{https://github.com/lesgourg/class_public/tree/classnet}},\
  \Eprint {https://arxiv.org/abs/2207.05707} {arXiv:2207.05707} \BibitemShut
  {NoStop}%
\bibitem [{\citenamefont {Fendt}\ and\ \citenamefont
  {Wandelt}(2007)}]{fendt2007pico}%
  \BibitemOpen
  \bibfield  {author} {\bibinfo {author} {\bibfnamefont {W.~A.}\ \bibnamefont
  {Fendt}}\ and\ \bibinfo {author} {\bibfnamefont {B.~D.}\ \bibnamefont
  {Wandelt}},\ }\bibfield  {title} {\bibinfo {title} {{Pico: Parameters for the
  Impatient Cosmologist}},\ }\href@noop {} {\bibfield  {journal} {\bibinfo
  {journal} {The Astrophysical Journal}\ }\textbf {\bibinfo {volume} {654}},\
  \bibinfo {pages} {2} (\bibinfo {year} {2007})},\ \bibinfo {note}
  {\url{https://github.com/marius311/pypico}},\ \Eprint
  {https://arxiv.org/abs/astro-ph/0606709} {arXiv:astro-ph/0606709}
  \BibitemShut {NoStop}%
\bibitem [{\citenamefont {Auld}\ \emph {et~al.}(2007)\citenamefont {Auld},
  \citenamefont {Bridges}, \citenamefont {Hobson},\ and\ \citenamefont
  {Gull}}]{auld2007cosmonet}%
  \BibitemOpen
  \bibfield  {author} {\bibinfo {author} {\bibfnamefont {T.}~\bibnamefont
  {Auld}}, \bibinfo {author} {\bibfnamefont {M.}~\bibnamefont {Bridges}},
  \bibinfo {author} {\bibfnamefont {M.~P.}\ \bibnamefont {Hobson}},\ and\
  \bibinfo {author} {\bibfnamefont {S.~F.}\ \bibnamefont {Gull}},\ }\bibfield
  {title} {\bibinfo {title} {{Fast cosmological parameter estimation using
  neural networks}},\ }\href@noop {} {\bibfield  {journal} {\bibinfo  {journal}
  {Monthly Notices of the Royal Astronomical Society}\ }\textbf {\bibinfo
  {volume} {376}},\ \bibinfo {pages} {L11} (\bibinfo {year} {2007})},\ \Eprint
  {https://arxiv.org/abs/astro-ph/0608174} {arXiv:astro-ph/0608174}
  \BibitemShut {NoStop}%
\bibitem [{\citenamefont {Spurio~Mancini}\ \emph {et~al.}(2022)\citenamefont
  {Spurio~Mancini}, \citenamefont {Piras}, \citenamefont {Alsing},
  \citenamefont {Joachimi},\ and\ \citenamefont
  {Hobson}}]{spuriomancini2022cosmopower}%
  \BibitemOpen
  \bibfield  {author} {\bibinfo {author} {\bibfnamefont {A.}~\bibnamefont
  {Spurio~Mancini}}, \bibinfo {author} {\bibfnamefont {D.}~\bibnamefont
  {Piras}}, \bibinfo {author} {\bibfnamefont {J.}~\bibnamefont {Alsing}},
  \bibinfo {author} {\bibfnamefont {B.}~\bibnamefont {Joachimi}},\ and\
  \bibinfo {author} {\bibfnamefont {M.~P.}\ \bibnamefont {Hobson}},\ }\bibfield
   {title} {\bibinfo {title} {{CosmoPower: emulating cosmological power spectra
  for accelerated Bayesian inference from next-generation surveys}},\
  }\href@noop {} {\bibfield  {journal} {\bibinfo  {journal} {Monthly Notices of
  the Royal Astronomical Society}\ }\textbf {\bibinfo {volume} {511}},\
  \bibinfo {pages} {1771} (\bibinfo {year} {2022})},\ \bibinfo {note}
  {\url{https://github.com/alessiospuriomancini/cosmopower}},\ \Eprint
  {https://arxiv.org/abs/2106.03846} {arXiv:2106.03846} \BibitemShut {NoStop}%
\bibitem [{\citenamefont {Nygaard}\ \emph {et~al.}(2023)\citenamefont
  {Nygaard}, \citenamefont {Holm}, \citenamefont {Hannestad},\ and\
  \citenamefont {Tram}}]{nygaard2023connect}%
  \BibitemOpen
  \bibfield  {author} {\bibinfo {author} {\bibfnamefont {A.}~\bibnamefont
  {Nygaard}}, \bibinfo {author} {\bibfnamefont {E.~B.}\ \bibnamefont {Holm}},
  \bibinfo {author} {\bibfnamefont {S.}~\bibnamefont {Hannestad}},\ and\
  \bibinfo {author} {\bibfnamefont {T.}~\bibnamefont {Tram}},\ }\bibfield
  {title} {\bibinfo {title} {{CONNECT: a neural network based framework for
  emulating cosmological observables and cosmological parameter inference}},\
  }\href@noop {} {\bibfield  {journal} {\bibinfo  {journal} {Journal of
  Cosmology and Astroparticle Physics}\ }\textbf {\bibinfo {volume}
  {2023}}\bibfield  {number} {\bibinfo  {number} { (5)},\ \bibinfo {pages}
  {025}},\ }\bibinfo {note}
  {\url{https://github.com/AarhusCosmology/connect_public}},\ \Eprint
  {https://arxiv.org/abs/2205.15726} {arXiv:2205.15726} \BibitemShut {NoStop}%
\bibitem [{\citenamefont {Bolliet}\ \emph {et~al.}(2024)\citenamefont
  {Bolliet}, \citenamefont {Spurio~Mancini}, \citenamefont {Hill},
  \citenamefont {Madhavacheril}, \citenamefont {Jense}, \citenamefont
  {Calabrese},\ and\ \citenamefont {Dunkley}}]{bolliet2024high}%
  \BibitemOpen
  \bibfield  {author} {\bibinfo {author} {\bibfnamefont {B.}~\bibnamefont
  {Bolliet}}, \bibinfo {author} {\bibfnamefont {A.}~\bibnamefont
  {Spurio~Mancini}}, \bibinfo {author} {\bibfnamefont {J.~C.}\ \bibnamefont
  {Hill}}, \bibinfo {author} {\bibfnamefont {M.}~\bibnamefont {Madhavacheril}},
  \bibinfo {author} {\bibfnamefont {H.~T.}\ \bibnamefont {Jense}}, \bibinfo
  {author} {\bibfnamefont {E.}~\bibnamefont {Calabrese}},\ and\ \bibinfo
  {author} {\bibfnamefont {J.}~\bibnamefont {Dunkley}},\ }\bibfield  {title}
  {\bibinfo {title} {{High-accuracy emulators for observables in $\Lambda$CDM,
  $N_\mathrm{eff}$, $\Sigma m_\nu$, and $w$ cosmologies}},\ }\href@noop {}
  {\bibfield  {journal} {\bibinfo  {journal} {Monthly Notices of the Royal
  Astronomical Society}\ }\textbf {\bibinfo {volume} {531}},\ \bibinfo {pages}
  {1351} (\bibinfo {year} {2024})},\ \bibinfo {note}
  {\url{https://github.com/cosmopower-organization}},\ \Eprint
  {https://arxiv.org/abs/2303.01591} {arXiv:2303.01591} \BibitemShut {NoStop}%
\bibitem [{\citenamefont {G{\"u}nther}\ \emph {et~al.}(2025)\citenamefont
  {G{\"u}nther}, \citenamefont {Balkenhol}, \citenamefont {Fidler},
  \citenamefont {Khalife}, \citenamefont {Lesgourgues}, \citenamefont
  {Mosbech},\ and\ \citenamefont {Sharma}}]{gunther2025ole}%
  \BibitemOpen
  \bibfield  {author} {\bibinfo {author} {\bibfnamefont {S.}~\bibnamefont
  {G{\"u}nther}}, \bibinfo {author} {\bibfnamefont {L.}~\bibnamefont
  {Balkenhol}}, \bibinfo {author} {\bibfnamefont {C.}~\bibnamefont {Fidler}},
  \bibinfo {author} {\bibfnamefont {A.~R.}\ \bibnamefont {Khalife}}, \bibinfo
  {author} {\bibfnamefont {J.}~\bibnamefont {Lesgourgues}}, \bibinfo {author}
  {\bibfnamefont {M.~R.}\ \bibnamefont {Mosbech}},\ and\ \bibinfo {author}
  {\bibfnamefont {R.~K.}\ \bibnamefont {Sharma}},\ }\bibfield  {title}
  {\bibinfo {title} {{OL\'E -- Online Learning Emulation in cosmology}},\
  }\href@noop {} {\bibfield  {journal} {\bibinfo  {journal} {Journal of
  Cosmology and Astroparticle Physics}\ }\textbf {\bibinfo {volume}
  {2025}}\bibfield  {number} {\bibinfo  {number} { (9)},\ \bibinfo {pages}
  {059}},\ }\bibinfo {note} {\url{https://github.com/svenguenther/OLE}},\
  \Eprint {https://arxiv.org/abs/2503.13183} {arXiv:2503.13183} \BibitemShut
  {NoStop}%
\bibitem [{\citenamefont {Graff}\ \emph {et~al.}(2012)\citenamefont {Graff},
  \citenamefont {Feroz}, \citenamefont {Hobson},\ and\ \citenamefont
  {Lasenby}}]{graff2012bambi}%
  \BibitemOpen
  \bibfield  {author} {\bibinfo {author} {\bibfnamefont {P.}~\bibnamefont
  {Graff}}, \bibinfo {author} {\bibfnamefont {F.}~\bibnamefont {Feroz}},
  \bibinfo {author} {\bibfnamefont {M.~P.}\ \bibnamefont {Hobson}},\ and\
  \bibinfo {author} {\bibfnamefont {A.}~\bibnamefont {Lasenby}},\ }\bibfield
  {title} {\bibinfo {title} {{BAMBI: blind accelerated multimodal Bayesian
  inference}},\ }\href@noop {} {\bibfield  {journal} {\bibinfo  {journal}
  {Monthly Notices of the Royal Astronomical Society}\ }\textbf {\bibinfo
  {volume} {421}},\ \bibinfo {pages} {169} (\bibinfo {year} {2012})},\ \Eprint
  {https://arxiv.org/abs/1110.2997} {arXiv:1110.2997} \BibitemShut {NoStop}%
\bibitem [{\citenamefont {Graff}\ \emph {et~al.}(2014)\citenamefont {Graff},
  \citenamefont {Feroz}, \citenamefont {Hobson},\ and\ \citenamefont
  {Lasenby}}]{graff2014skynet}%
  \BibitemOpen
  \bibfield  {author} {\bibinfo {author} {\bibfnamefont {P.}~\bibnamefont
  {Graff}}, \bibinfo {author} {\bibfnamefont {F.}~\bibnamefont {Feroz}},
  \bibinfo {author} {\bibfnamefont {M.~P.}\ \bibnamefont {Hobson}},\ and\
  \bibinfo {author} {\bibfnamefont {A.}~\bibnamefont {Lasenby}},\ }\bibfield
  {title} {\bibinfo {title} {{SKYNET: an efficient and robust neural network
  training tool for machine learning in astronomy}},\ }\href@noop {} {\bibfield
   {journal} {\bibinfo  {journal} {Monthly Notices of the Royal Astronomical
  Society}\ }\textbf {\bibinfo {volume} {441}},\ \bibinfo {pages} {1741}
  (\bibinfo {year} {2014})},\ \Eprint {https://arxiv.org/abs/1309.0790}
  {arXiv:1309.0790} \BibitemShut {NoStop}%
\bibitem [{\citenamefont {Pellejero-Iba{\~n}ez}\ \emph
  {et~al.}(2020)\citenamefont {Pellejero-Iba{\~n}ez}, \citenamefont {Angulo},
  \citenamefont {Aric{\'o}}, \citenamefont {Zennaro}, \citenamefont
  {Contreras},\ and\ \citenamefont {St{\"u}cker}}]{pellejero2020cosmological}%
  \BibitemOpen
  \bibfield  {author} {\bibinfo {author} {\bibfnamefont {M.}~\bibnamefont
  {Pellejero-Iba{\~n}ez}}, \bibinfo {author} {\bibfnamefont {R.~E.}\
  \bibnamefont {Angulo}}, \bibinfo {author} {\bibfnamefont {G.}~\bibnamefont
  {Aric{\'o}}}, \bibinfo {author} {\bibfnamefont {M.}~\bibnamefont {Zennaro}},
  \bibinfo {author} {\bibfnamefont {S.}~\bibnamefont {Contreras}},\ and\
  \bibinfo {author} {\bibfnamefont {J.}~\bibnamefont {St{\"u}cker}},\
  }\bibfield  {title} {\bibinfo {title} {{Cosmological parameter estimation via
  iterative emulation of likelihoods}},\ }\href
  {https://doi.org/10.1093/mnras/staa3075} {\bibfield  {journal} {\bibinfo
  {journal} {Monthly Notices of the Royal Astronomical Society}\ }\textbf
  {\bibinfo {volume} {499}},\ \bibinfo {pages} {5257} (\bibinfo {year}
  {2020})},\ \Eprint {https://arxiv.org/abs/1912.08806} {arXiv:1912.08806}
  \BibitemShut {NoStop}%
\bibitem [{\citenamefont {To}\ \emph {et~al.}(2023)\citenamefont {To},
  \citenamefont {Rozo}, \citenamefont {Krause}, \citenamefont {Wu},
  \citenamefont {Wechsler},\ and\ \citenamefont {Salcedo}}]{to2023linna}%
  \BibitemOpen
  \bibfield  {author} {\bibinfo {author} {\bibfnamefont {C.-H.}\ \bibnamefont
  {To}}, \bibinfo {author} {\bibfnamefont {E.}~\bibnamefont {Rozo}}, \bibinfo
  {author} {\bibfnamefont {E.}~\bibnamefont {Krause}}, \bibinfo {author}
  {\bibfnamefont {H.-Y.}\ \bibnamefont {Wu}}, \bibinfo {author} {\bibfnamefont
  {R.~H.}\ \bibnamefont {Wechsler}},\ and\ \bibinfo {author} {\bibfnamefont
  {A.~N.}\ \bibnamefont {Salcedo}},\ }\bibfield  {title} {\bibinfo {title}
  {{LINNA: Likelihood Inference Neural Network Accelerator}},\ }\href
  {https://doi.org/10.1088/1475-7516/2023/01/016} {\bibfield  {journal}
  {\bibinfo  {journal} {Journal of Cosmology and Astroparticle Physics}\
  }\textbf {\bibinfo {volume} {2023}}\bibfield  {number} {\bibinfo  {number} {
  (01)},\ \bibinfo {pages} {016}},\ }\bibinfo {note}
  {\url{https://github.com/chto/linna}},\ \Eprint
  {https://arxiv.org/abs/2203.05583} {arXiv:2203.05583} \BibitemShut {NoStop}%
\bibitem [{\citenamefont {El~Gammal}\ \emph {et~al.}(2023)\citenamefont
  {El~Gammal}, \citenamefont {Sch{\"o}neberg}, \citenamefont {Torrado},\ and\
  \citenamefont {Fidler}}]{elgammal2023gpry}%
  \BibitemOpen
  \bibfield  {author} {\bibinfo {author} {\bibfnamefont {J.}~\bibnamefont
  {El~Gammal}}, \bibinfo {author} {\bibfnamefont {N.}~\bibnamefont
  {Sch{\"o}neberg}}, \bibinfo {author} {\bibfnamefont {J.}~\bibnamefont
  {Torrado}},\ and\ \bibinfo {author} {\bibfnamefont {C.}~\bibnamefont
  {Fidler}},\ }\bibfield  {title} {\bibinfo {title} {{Fast and robust Bayesian
  inference using Gaussian processes with GPry}},\ }\href@noop {} {\bibfield
  {journal} {\bibinfo  {journal} {Journal of Cosmology and Astroparticle
  Physics}\ }\textbf {\bibinfo {volume} {2023}}\bibfield  {number} {\bibinfo
  {number} { (10)},\ \bibinfo {pages} {021}},\ }\bibinfo {note}
  {\url{https://github.com/jonaselgammal/GPry}},\ \Eprint
  {https://arxiv.org/abs/2211.02045} {arXiv:2211.02045} \BibitemShut {NoStop}%
\bibitem [{\citenamefont {Janken}\ \emph {et~al.}(2026)\citenamefont {Janken},
  \citenamefont {Hannestad}, \citenamefont {Tram},\ and\ \citenamefont
  {Nygaard}}]{janken2026client}%
  \BibitemOpen
  \bibfield  {author} {\bibinfo {author} {\bibfnamefont {L.}~\bibnamefont
  {Janken}}, \bibinfo {author} {\bibfnamefont {S.}~\bibnamefont {Hannestad}},
  \bibinfo {author} {\bibfnamefont {T.}~\bibnamefont {Tram}},\ and\ \bibinfo
  {author} {\bibfnamefont {A.}~\bibnamefont {Nygaard}},\ }\bibfield  {title}
  {\bibinfo {title} {{CLiENT: A new tool for emulating cosmological likelihoods
  using deep neural networks}},\ }\href
  {https://doi.org/10.1088/1475-7516/2026/08/018} {\bibfield  {journal}
  {\bibinfo  {journal} {Journal of Cosmology and Astroparticle Physics}\
  }\textbf {\bibinfo {volume} {2026}}\bibfield  {number} {\bibinfo  {number} {
  (08)},\ \bibinfo {pages} {018}},\ }\bibinfo {note}
  {\url{https://github.com/AarhusCosmology/client_public}},\ \Eprint
  {https://arxiv.org/abs/2512.17509} {arXiv:2512.17509} \BibitemShut {NoStop}%
\bibitem [{\citenamefont {Angulo}\ \emph {et~al.}(2021)\citenamefont {Angulo},
  \citenamefont {Zennaro}, \citenamefont {Contreras}, \citenamefont
  {Aric{\`o}}, \citenamefont {Pellejero-Iba{\~n}ez},\ and\ \citenamefont
  {St{\"u}cker}}]{angulo2021bacco}%
  \BibitemOpen
  \bibfield  {author} {\bibinfo {author} {\bibfnamefont {R.~E.}\ \bibnamefont
  {Angulo}}, \bibinfo {author} {\bibfnamefont {M.}~\bibnamefont {Zennaro}},
  \bibinfo {author} {\bibfnamefont {S.}~\bibnamefont {Contreras}}, \bibinfo
  {author} {\bibfnamefont {G.}~\bibnamefont {Aric{\`o}}}, \bibinfo {author}
  {\bibfnamefont {M.}~\bibnamefont {Pellejero-Iba{\~n}ez}},\ and\ \bibinfo
  {author} {\bibfnamefont {J.}~\bibnamefont {St{\"u}cker}},\ }\bibfield
  {title} {\bibinfo {title} {{The BACCO simulation project: exploiting the full
  power of large-scale structure for cosmology}},\ }\href@noop {} {\bibfield
  {journal} {\bibinfo  {journal} {Monthly Notices of the Royal Astronomical
  Society}\ }\textbf {\bibinfo {volume} {507}},\ \bibinfo {pages} {5869}
  (\bibinfo {year} {2021})},\ \bibinfo {note}
  {\url{https://bitbucket.org/rangulo/baccoemu}},\ \Eprint
  {https://arxiv.org/abs/2004.06245} {arXiv:2004.06245} \BibitemShut {NoStop}%
\bibitem [{\citenamefont {{Euclid Collaboration}}\ \emph
  {et~al.}(2021)\citenamefont {{Euclid Collaboration}}, \citenamefont
  {Knabenhans}, \citenamefont {Stadel} \emph
  {et~al.}}]{knabenhans2021euclidemulator2}%
  \BibitemOpen
  \bibfield  {author} {\bibinfo {author} {\bibnamefont {{Euclid
  Collaboration}}}, \bibinfo {author} {\bibfnamefont {M.}~\bibnamefont
  {Knabenhans}}, \bibinfo {author} {\bibfnamefont {J.}~\bibnamefont {Stadel}},
  \emph {et~al.},\ }\bibfield  {title} {\bibinfo {title} {{Euclid preparation:
  IX. EuclidEmulator2 -- power spectrum emulation with massive neutrinos and
  self-consistent dark energy perturbations}},\ }\href@noop {} {\bibfield
  {journal} {\bibinfo  {journal} {Monthly Notices of the Royal Astronomical
  Society}\ }\textbf {\bibinfo {volume} {505}},\ \bibinfo {pages} {2840}
  (\bibinfo {year} {2021})},\ \bibinfo {note}
  {\url{https://github.com/miknab/EuclidEmulator2}},\ \Eprint
  {https://arxiv.org/abs/2010.11288} {arXiv:2010.11288} \BibitemShut {NoStop}%
\bibitem [{\citenamefont {Moran}\ \emph {et~al.}(2023)\citenamefont {Moran},
  \citenamefont {Heitmann}, \citenamefont {Lawrence} \emph
  {et~al.}}]{moran2023miratitan}%
  \BibitemOpen
  \bibfield  {author} {\bibinfo {author} {\bibfnamefont {K.~R.}\ \bibnamefont
  {Moran}}, \bibinfo {author} {\bibfnamefont {K.}~\bibnamefont {Heitmann}},
  \bibinfo {author} {\bibfnamefont {E.}~\bibnamefont {Lawrence}}, \emph
  {et~al.},\ }\bibfield  {title} {\bibinfo {title} {{The Mira-Titan Universe --
  IV. High-precision power spectrum emulation}},\ }\href
  {https://doi.org/10.1093/mnras/stac3452} {\bibfield  {journal} {\bibinfo
  {journal} {Monthly Notices of the Royal Astronomical Society}\ }\textbf
  {\bibinfo {volume} {520}},\ \bibinfo {pages} {3443} (\bibinfo {year}
  {2023})},\ \bibinfo {note} {\url{https://github.com/lanl/CosmicEmu}},\
  \Eprint {https://arxiv.org/abs/2207.12345} {arXiv:2207.12345} \BibitemShut
  {NoStop}%
\bibitem [{\citenamefont {Bartlett}\ \emph
  {et~al.}(2024{\natexlab{a}})\citenamefont {Bartlett}, \citenamefont
  {Kammerer}, \citenamefont {Kronberger}, \citenamefont {Desmond},
  \citenamefont {Ferreira}, \citenamefont {Wandelt}, \citenamefont {Burlacu},
  \citenamefont {Alonso},\ and\ \citenamefont {Zennaro}}]{bartlett2024precise}%
  \BibitemOpen
  \bibfield  {author} {\bibinfo {author} {\bibfnamefont {D.~J.}\ \bibnamefont
  {Bartlett}}, \bibinfo {author} {\bibfnamefont {L.}~\bibnamefont {Kammerer}},
  \bibinfo {author} {\bibfnamefont {G.}~\bibnamefont {Kronberger}}, \bibinfo
  {author} {\bibfnamefont {H.}~\bibnamefont {Desmond}}, \bibinfo {author}
  {\bibfnamefont {P.~G.}\ \bibnamefont {Ferreira}}, \bibinfo {author}
  {\bibfnamefont {B.~D.}\ \bibnamefont {Wandelt}}, \bibinfo {author}
  {\bibfnamefont {B.}~\bibnamefont {Burlacu}}, \bibinfo {author} {\bibfnamefont
  {D.}~\bibnamefont {Alonso}},\ and\ \bibinfo {author} {\bibfnamefont
  {M.}~\bibnamefont {Zennaro}},\ }\bibfield  {title} {\bibinfo {title} {{A
  precise symbolic emulator of the linear matter power spectrum}},\ }\href
  {https://doi.org/10.1051/0004-6361/202348811} {\bibfield  {journal} {\bibinfo
   {journal} {Astronomy \& Astrophysics}\ }\textbf {\bibinfo {volume} {686}},\
  \bibinfo {pages} {A209} (\bibinfo {year} {2024}{\natexlab{a}})},\ \bibinfo
  {note} {\url{https://github.com/DeaglanBartlett/symbolic_pofk}},\ \Eprint
  {https://arxiv.org/abs/2311.15865} {arXiv:2311.15865} \BibitemShut {NoStop}%
\bibitem [{\citenamefont {Bartlett}\ \emph
  {et~al.}(2024{\natexlab{b}})\citenamefont {Bartlett}, \citenamefont
  {Wandelt}, \citenamefont {Zennaro}, \citenamefont {Ferreira},\ and\
  \citenamefont {Desmond}}]{bartlett2024syrenhalofit}%
  \BibitemOpen
  \bibfield  {author} {\bibinfo {author} {\bibfnamefont {D.~J.}\ \bibnamefont
  {Bartlett}}, \bibinfo {author} {\bibfnamefont {B.~D.}\ \bibnamefont
  {Wandelt}}, \bibinfo {author} {\bibfnamefont {M.}~\bibnamefont {Zennaro}},
  \bibinfo {author} {\bibfnamefont {P.~G.}\ \bibnamefont {Ferreira}},\ and\
  \bibinfo {author} {\bibfnamefont {H.}~\bibnamefont {Desmond}},\ }\bibfield
  {title} {\bibinfo {title} {{SYREN-HALOFIT: A fast, interpretable,
  high-precision formula for the $\Lambda$CDM nonlinear matter power
  spectrum}},\ }\href@noop {} {\bibfield  {journal} {\bibinfo  {journal}
  {Astronomy \& Astrophysics}\ }\textbf {\bibinfo {volume} {686}},\ \bibinfo
  {pages} {A150} (\bibinfo {year} {2024}{\natexlab{b}})},\ \bibinfo {note}
  {\url{https://github.com/DeaglanBartlett/symbolic_pofk}},\ \Eprint
  {https://arxiv.org/abs/2402.17492} {arXiv:2402.17492} \BibitemShut {NoStop}%
\bibitem [{\citenamefont {Sui}\ \emph {et~al.}(2025)\citenamefont {Sui},
  \citenamefont {Bartlett}, \citenamefont {Pandey}, \citenamefont {Desmond},
  \citenamefont {Ferreira},\ and\ \citenamefont {Wandelt}}]{sui2025syrennew}%
  \BibitemOpen
  \bibfield  {author} {\bibinfo {author} {\bibfnamefont {C.}~\bibnamefont
  {Sui}}, \bibinfo {author} {\bibfnamefont {D.~J.}\ \bibnamefont {Bartlett}},
  \bibinfo {author} {\bibfnamefont {S.}~\bibnamefont {Pandey}}, \bibinfo
  {author} {\bibfnamefont {H.}~\bibnamefont {Desmond}}, \bibinfo {author}
  {\bibfnamefont {P.~G.}\ \bibnamefont {Ferreira}},\ and\ \bibinfo {author}
  {\bibfnamefont {B.~D.}\ \bibnamefont {Wandelt}},\ }\bibfield  {title}
  {\bibinfo {title} {{SYREN-NEW: Precise formulae for the linear and nonlinear
  matter power spectra with massive neutrinos and dynamical dark energy}},\
  }\href {https://doi.org/10.1051/0004-6361/202452854} {\bibfield  {journal}
  {\bibinfo  {journal} {Astronomy \& Astrophysics}\ }\textbf {\bibinfo {volume}
  {698}},\ \bibinfo {pages} {A1} (\bibinfo {year} {2025})},\ \bibinfo {note}
  {\url{https://github.com/DeaglanBartlett/symbolic_pofk}},\ \Eprint
  {https://arxiv.org/abs/2410.14623} {arXiv:2410.14623} \BibitemShut {NoStop}%
\bibitem [{\citenamefont {Piras}\ and\ \citenamefont
  {Spurio~Mancini}(2023)}]{piras2023cosmopower}%
  \BibitemOpen
  \bibfield  {author} {\bibinfo {author} {\bibfnamefont {D.}~\bibnamefont
  {Piras}}\ and\ \bibinfo {author} {\bibfnamefont {A.}~\bibnamefont
  {Spurio~Mancini}},\ }\bibfield  {title} {\bibinfo {title} {{CosmoPower-JAX:
  high-dimensional Bayesian inference with differentiable cosmological
  emulators}},\ }\href {https://doi.org/10.21105/astro.2305.06347} {\bibfield
  {journal} {\bibinfo  {journal} {The Open Journal of Astrophysics}\ }\textbf
  {\bibinfo {volume} {6}},\ \bibinfo {pages} {20} (\bibinfo {year} {2023})},\
  \bibinfo {note} {\texttt{CosmoPower-JAX}:
  \url{https://github.com/dpiras/cosmopower-jax}},\ \Eprint
  {https://arxiv.org/abs/2305.06347} {arXiv:2305.06347} \BibitemShut {NoStop}%
\bibitem [{\citenamefont {Bonici}\ \emph {et~al.}(2024)\citenamefont {Bonici},
  \citenamefont {Bianchini},\ and\ \citenamefont
  {Ruiz-Zapatero}}]{bonici2024capse}%
  \BibitemOpen
  \bibfield  {author} {\bibinfo {author} {\bibfnamefont {M.}~\bibnamefont
  {Bonici}}, \bibinfo {author} {\bibfnamefont {F.}~\bibnamefont {Bianchini}},\
  and\ \bibinfo {author} {\bibfnamefont {J.}~\bibnamefont {Ruiz-Zapatero}},\
  }\bibfield  {title} {\bibinfo {title} {{Capse.jl: efficient and
  auto-differentiable CMB power spectra emulation}},\ }\href@noop {} {\bibfield
   {journal} {\bibinfo  {journal} {The Open Journal of Astrophysics}\ }\textbf
  {\bibinfo {volume} {7}},\ \bibinfo {pages} {10} (\bibinfo {year} {2024})},\
  \bibinfo {note} {\url{https://github.com/CosmologicalEmulators/Capse.jl}},\
  \Eprint {https://arxiv.org/abs/2307.14339} {arXiv:2307.14339} \BibitemShut
  {NoStop}%
\bibitem [{\citenamefont {Jense}\ \emph {et~al.}(2025)\citenamefont {Jense},
  \citenamefont {Harrison}, \citenamefont {Calabrese}, \citenamefont
  {Spurio~Mancini}, \citenamefont {Bolliet}, \citenamefont {Dunkley},\ and\
  \citenamefont {Hill}}]{jense2025complete}%
  \BibitemOpen
  \bibfield  {author} {\bibinfo {author} {\bibfnamefont {H.~T.}\ \bibnamefont
  {Jense}}, \bibinfo {author} {\bibfnamefont {I.}~\bibnamefont {Harrison}},
  \bibinfo {author} {\bibfnamefont {E.}~\bibnamefont {Calabrese}}, \bibinfo
  {author} {\bibfnamefont {A.}~\bibnamefont {Spurio~Mancini}}, \bibinfo
  {author} {\bibfnamefont {B.}~\bibnamefont {Bolliet}}, \bibinfo {author}
  {\bibfnamefont {J.}~\bibnamefont {Dunkley}},\ and\ \bibinfo {author}
  {\bibfnamefont {J.~C.}\ \bibnamefont {Hill}},\ }\bibfield  {title} {\bibinfo
  {title} {{A complete framework for cosmological emulation and inference with
  CosmoPower}},\ }\href {https://doi.org/10.1093/rasti/rzaf002} {\bibfield
  {journal} {\bibinfo  {journal} {RAS Techniques and Instruments}\ }\textbf
  {\bibinfo {volume} {4}},\ \bibinfo {pages} {rzaf002} (\bibinfo {year}
  {2025})},\ \bibinfo {note}
  {\url{https://github.com/cosmopower-organization/jense_2024_emulators}},\
  \Eprint {https://arxiv.org/abs/2405.07903} {arXiv:2405.07903} \BibitemShut
  {NoStop}%
\bibitem [{\citenamefont {Calabrese}\ \emph {et~al.}(2025)\citenamefont
  {Calabrese}, \citenamefont {Hill}, \citenamefont {Jense} \emph
  {et~al.}}]{calabrese2025act}%
  \BibitemOpen
  \bibfield  {author} {\bibinfo {author} {\bibfnamefont {E.}~\bibnamefont
  {Calabrese}}, \bibinfo {author} {\bibfnamefont {J.~C.}\ \bibnamefont {Hill}},
  \bibinfo {author} {\bibfnamefont {H.~T.}\ \bibnamefont {Jense}}, \emph
  {et~al.},\ }\bibfield  {title} {\bibinfo {title} {{The Atacama Cosmology
  Telescope: DR6 constraints on extended cosmological models}},\ }\href
  {https://doi.org/10.1088/1475-7516/2025/11/063} {\bibfield  {journal}
  {\bibinfo  {journal} {Journal of Cosmology and Astroparticle Physics}\
  }\textbf {\bibinfo {volume} {2025}}\bibfield  {number} {\bibinfo  {number} {
  (11)},\ \bibinfo {pages} {063}},\ }\Eprint {https://arxiv.org/abs/2503.14454}
  {arXiv:2503.14454} \BibitemShut {NoStop}%
\bibitem [{\citenamefont {Balkenhol}\ \emph {et~al.}(2023)\citenamefont
  {Balkenhol}, \citenamefont {Dutcher}, \citenamefont {Spurio~Mancini} \emph
  {et~al.}}]{balkenhol2023measurement}%
  \BibitemOpen
  \bibfield  {author} {\bibinfo {author} {\bibfnamefont {L.}~\bibnamefont
  {Balkenhol}}, \bibinfo {author} {\bibfnamefont {D.}~\bibnamefont {Dutcher}},
  \bibinfo {author} {\bibfnamefont {A.}~\bibnamefont {Spurio~Mancini}}, \emph
  {et~al.},\ }\bibfield  {title} {\bibinfo {title} {{Measurement of the CMB
  temperature power spectrum and constraints on cosmology from the SPT-3G 2018
  TT, TE, and EE dataset}},\ }\href
  {https://doi.org/10.1103/PhysRevD.108.023510} {\bibfield  {journal} {\bibinfo
   {journal} {Physical Review D}\ }\textbf {\bibinfo {volume} {108}},\ \bibinfo
  {pages} {023510} (\bibinfo {year} {2023})},\ \Eprint
  {https://arxiv.org/abs/2212.05642} {arXiv:2212.05642} \BibitemShut {NoStop}%
\bibitem [{\citenamefont {Camphuis}\ \emph {et~al.}(2026)\citenamefont
  {Camphuis}, \citenamefont {Quan}, \citenamefont {Balkenhol} \emph
  {et~al.}}]{camphuis2026spt3g}%
  \BibitemOpen
  \bibfield  {author} {\bibinfo {author} {\bibfnamefont {E.}~\bibnamefont
  {Camphuis}}, \bibinfo {author} {\bibfnamefont {W.}~\bibnamefont {Quan}},
  \bibinfo {author} {\bibfnamefont {L.}~\bibnamefont {Balkenhol}}, \emph
  {et~al.},\ }\bibfield  {title} {\bibinfo {title} {{SPT-3G D1: CMB temperature
  and polarization power spectra and cosmology from 2019 and 2020 observations
  of the SPT-3G main field}},\ }\href {https://doi.org/10.1103/7wt3-9v2y}
  {\bibfield  {journal} {\bibinfo  {journal} {Physical Review D}\ }\textbf
  {\bibinfo {volume} {113}},\ \bibinfo {pages} {083504} (\bibinfo {year}
  {2026})},\ \Eprint {https://arxiv.org/abs/2506.20707} {arXiv:2506.20707}
  \BibitemShut {NoStop}%
\bibitem [{\citenamefont {Wright}\ \emph {et~al.}(2025)\citenamefont {Wright},
  \citenamefont {St{\"o}lzner}, \citenamefont {Asgari} \emph
  {et~al.}}]{wright2025kidslegacy}%
  \BibitemOpen
  \bibfield  {author} {\bibinfo {author} {\bibfnamefont {A.~H.}\ \bibnamefont
  {Wright}}, \bibinfo {author} {\bibfnamefont {B.}~\bibnamefont
  {St{\"o}lzner}}, \bibinfo {author} {\bibfnamefont {M.}~\bibnamefont
  {Asgari}}, \emph {et~al.},\ }\bibfield  {title} {\bibinfo {title}
  {{KiDS-Legacy: Cosmological constraints from cosmic shear with the complete
  Kilo-Degree Survey}},\ }\href@noop {} {\bibfield  {journal} {\bibinfo
  {journal} {Astronomy \& Astrophysics}\ }\textbf {\bibinfo {volume} {703}},\
  \bibinfo {pages} {A158} (\bibinfo {year} {2025})},\ \Eprint
  {https://arxiv.org/abs/2503.19441} {arXiv:2503.19441} \BibitemShut {NoStop}%
\bibitem [{\citenamefont {Yi}\ \emph {et~al.}(2026)\citenamefont {Yi},
  \citenamefont {Koyama}, \citenamefont {Xiong},\ and\ \citenamefont
  {Zhao}}]{yi2026emulating}%
  \BibitemOpen
  \bibfield  {author} {\bibinfo {author} {\bibfnamefont {L.}~\bibnamefont
  {Yi}}, \bibinfo {author} {\bibfnamefont {K.}~\bibnamefont {Koyama}}, \bibinfo
  {author} {\bibfnamefont {Q.}~\bibnamefont {Xiong}},\ and\ \bibinfo {author}
  {\bibfnamefont {G.-B.}\ \bibnamefont {Zhao}},\ }\bibfield  {title} {\bibinfo
  {title} {{Emulating the nonlinear effects of modified gravity on the matter
  power spectrum for reconstruction}},\ }\href@noop {} {\bibfield  {journal}
  {\bibinfo  {journal} {arXiv e-prints}\ } (\bibinfo {year} {2026})},\ \Eprint
  {https://arxiv.org/abs/2607.29683} {arXiv:2607.29683} \BibitemShut {NoStop}%
\bibitem [{\citenamefont {Hahn}\ \emph {et~al.}(2024)\citenamefont {Hahn},
  \citenamefont {List},\ and\ \citenamefont {Porqueres}}]{hahn2024disco}%
  \BibitemOpen
  \bibfield  {author} {\bibinfo {author} {\bibfnamefont {O.}~\bibnamefont
  {Hahn}}, \bibinfo {author} {\bibfnamefont {F.}~\bibnamefont {List}},\ and\
  \bibinfo {author} {\bibfnamefont {N.}~\bibnamefont {Porqueres}},\ }\bibfield
  {title} {\bibinfo {title} {{DISCO-DJ I: a differentiable Einstein-Boltzmann
  solver for cosmology}},\ }\href
  {https://doi.org/10.1088/1475-7516/2024/06/063} {\bibfield  {journal}
  {\bibinfo  {journal} {Journal of Cosmology and Astroparticle Physics}\
  }\textbf {\bibinfo {volume} {2024}}\bibfield  {number} {\bibinfo  {number} {
  (06)},\ \bibinfo {pages} {063}},\ }\bibinfo {note}
  {\url{https://github.com/cosmo-sims/DISCO-DJ}},\ \Eprint
  {https://arxiv.org/abs/2311.03291} {arXiv:2311.03291} \BibitemShut {NoStop}%
\bibitem [{\citenamefont {Hahn}\ \emph {et~al.}(2026)\citenamefont {Hahn},
  \citenamefont {List}, \citenamefont {Porqueres},\ and\ \citenamefont
  {Berry}}]{discoeb_v2_repo}%
  \BibitemOpen
  \bibfield  {author} {\bibinfo {author} {\bibfnamefont {O.}~\bibnamefont
  {Hahn}}, \bibinfo {author} {\bibfnamefont {F.}~\bibnamefont {List}}, \bibinfo
  {author} {\bibfnamefont {N.}~\bibnamefont {Porqueres}},\ and\ \bibinfo
  {author} {\bibfnamefont {L.}~\bibnamefont {Berry}},\ }\href@noop {} {\bibinfo
  {title} {{DISCO-EB}}},\ \bibinfo {howpublished}
  {\url{https://github.com/cosmo-sims/DISCO-EB}, Python package
  \texttt{disco-eb}} (\bibinfo {year} {2026}),\ \bibinfo {note} {version
  2.5.0}\BibitemShut {NoStop}%
\bibitem [{\citenamefont {Berry}\ and\ \citenamefont {Hahn}(2026)}]{disco_cmb}%
  \BibitemOpen
  \bibfield  {author} {\bibinfo {author} {\bibfnamefont {L.}~\bibnamefont
  {Berry}}\ and\ \bibinfo {author} {\bibfnamefont {O.}~\bibnamefont {Hahn}},\
  }\href@noop {} {\bibinfo {title} {{DISCO-CMB}}},\ \bibinfo {howpublished}
  {\url{https://github.com/cosmo-sims/DISCO-CMB}, Python package
  \texttt{disco-cmb}} (\bibinfo {year} {2026}),\ \bibinfo {note} {versions
  0.2.0 and 0.2.1}\BibitemShut {NoStop}%
\bibitem [{\citenamefont {Berry}\ \emph {et~al.}(2026)\citenamefont {Berry},
  \citenamefont {Handley}, \citenamefont {Hahn},\ and\ \citenamefont
  {Sch{\"o}neberg}}]{modax2026}%
  \BibitemOpen
  \bibfield  {author} {\bibinfo {author} {\bibfnamefont {L.}~\bibnamefont
  {Berry}}, \bibinfo {author} {\bibfnamefont {W.}~\bibnamefont {Handley}},
  \bibinfo {author} {\bibfnamefont {O.}~\bibnamefont {Hahn}},\ and\ \bibinfo
  {author} {\bibfnamefont {N.}~\bibnamefont {Sch{\"o}neberg}},\ }\bibfield
  {title} {\bibinfo {title} {{Accelerating massive ensembles of ordinary
  differential equations}},\ }\href@noop {} {\bibfield  {journal} {\bibinfo
  {journal} {arXiv e-prints}\ } (\bibinfo {year} {2026})},\ \bibinfo {note}
  {\url{https://github.com/lawrenceberry/modax}},\ \Eprint
  {https://arxiv.org/abs/2609.35661} {arXiv:2609.35661} \BibitemShut {NoStop}%
\bibitem [{\citenamefont {Zhou}\ \emph {et~al.}(2026)\citenamefont {Zhou},
  \citenamefont {Giovanetti},\ and\ \citenamefont {Liu}}]{zhou2026abcmb}%
  \BibitemOpen
  \bibfield  {author} {\bibinfo {author} {\bibfnamefont {Z.}~\bibnamefont
  {Zhou}}, \bibinfo {author} {\bibfnamefont {C.}~\bibnamefont {Giovanetti}},\
  and\ \bibinfo {author} {\bibfnamefont {H.}~\bibnamefont {Liu}},\ }\bibfield
  {title} {\bibinfo {title} {{ABCMB: A Python+JAX Package for the Cosmic
  Microwave Background Power Spectrum}},\ }\href
  {https://doi.org/10.1088/1475-7516/2026/08/078} {\bibfield  {journal}
  {\bibinfo  {journal} {Journal of Cosmology and Astroparticle Physics}\
  }\textbf {\bibinfo {volume} {2026}}\bibfield  {number} {\bibinfo  {number} {
  (08)},\ \bibinfo {pages} {078}},\ }\bibinfo {note}
  {\url{https://github.com/TonyZhou729/ABCMB}, version~0.4.1},\ \Eprint
  {https://arxiv.org/abs/2602.15104} {arXiv:2602.15104} \BibitemShut {NoStop}%
\bibitem [{\citenamefont {Sletmoen}(2026)}]{sletmoen2025symboltz}%
  \BibitemOpen
  \bibfield  {author} {\bibinfo {author} {\bibfnamefont {H.}~\bibnamefont
  {Sletmoen}},\ }\bibfield  {title} {\bibinfo {title} {{SymBoltz.jl: a
  symbolic-numeric, approximation-free and differentiable linear
  Einstein-Boltzmann solver}},\ }\bibfield  {journal} {\bibinfo  {journal}
  {Astronomy \& Astrophysics}\ }\href
  {https://doi.org/10.1051/0004-6361/202557450} {10.1051/0004-6361/202557450}
  (\bibinfo {year} {2026}),\ \bibinfo {note}
  {\url{https://github.com/hersle/SymBoltz.jl}},\ \Eprint
  {https://arxiv.org/abs/2509.24740} {arXiv:2509.24740} \BibitemShut {NoStop}%
\bibitem [{\citenamefont {Li}\ \emph {et~al.}(2023)\citenamefont {Li},
  \citenamefont {Sullivan},\ and\ \citenamefont {Millea}}]{li2023bolt}%
  \BibitemOpen
  \bibfield  {author} {\bibinfo {author} {\bibfnamefont {Z.}~\bibnamefont
  {Li}}, \bibinfo {author} {\bibfnamefont {J.}~\bibnamefont {Sullivan}},\ and\
  \bibinfo {author} {\bibfnamefont {M.}~\bibnamefont {Millea}},\ }\href
  {https://doi.org/10.5281/zenodo.10065125} {\bibinfo {title}
  {{xzackli/Bolt.jl: citation}}},\ \bibinfo {howpublished} {Zenodo} (\bibinfo
  {year} {2023}),\ \bibinfo {note}
  {\url{https://github.com/xzackli/Bolt.jl}}\BibitemShut {NoStop}%
\bibitem [{\citenamefont {Mishra-Sharma}(2026)}]{clax_repo}%
  \BibitemOpen
  \bibfield  {author} {\bibinfo {author} {\bibfnamefont {S.}~\bibnamefont
  {Mishra-Sharma}},\ }\href@noop {} {\bibinfo {title} {{clax: a differentiable
  cosmological Boltzmann solver in JAX}}},\ \bibinfo {howpublished}
  {\url{https://github.com/smsharma/clax}} (\bibinfo {year} {2026}),\ \bibinfo
  {note} {commit \texttt{6ff13037}}\BibitemShut {NoStop}%
\bibitem [{\citenamefont {Nguyen}(2026{\natexlab{a}})}]{claxpt_repo}%
  \BibitemOpen
  \bibfield  {author} {\bibinfo {author} {\bibfnamefont {N.-M.}\ \bibnamefont
  {Nguyen}},\ }\href@noop {} {\bibinfo {title} {{CLAX-PT: a differentiable
  Boltzmann solver and one-loop EFT of large-scale structure in JAX}}},\
  \bibinfo {howpublished} {\url{https://github.com/MinhMPA/clax-pt}} (\bibinfo
  {year} {2026}{\natexlab{a}}),\ \bibinfo {note} {commit
  \texttt{adac791}}\BibitemShut {NoStop}%
\bibitem [{\citenamefont {Nguyen}(2026{\natexlab{b}})}]{nguyen2026physics}%
  \BibitemOpen
  \bibfield  {author} {\bibinfo {author} {\bibfnamefont {N.-M.}\ \bibnamefont
  {Nguyen}},\ }\bibfield  {title} {\bibinfo {title} {{Physics Is All You Need?
  A Case Study in Physicist-Supervised AI Development of Scientific
  Software}},\ }\href@noop {} {\bibfield  {journal} {\bibinfo  {journal} {arXiv
  e-prints}\ } (\bibinfo {year} {2026}{\natexlab{b}})},\ \Eprint
  {https://arxiv.org/abs/2605.30353} {arXiv:2605.30353} \BibitemShut {NoStop}%
\bibitem [{\citenamefont {Spurio~Mancini}(2026{\natexlab{a}})}]{gravitax_repo}%
  \BibitemOpen
  \bibfield  {author} {\bibinfo {author} {\bibfnamefont {A.}~\bibnamefont
  {Spurio~Mancini}},\ }\href@noop {} {\bibinfo {title} {{GRAVITAX}}},\ \bibinfo
  {howpublished} {\url{https://github.com/ECLIPSE-AI4Science/gravitax}}
  (\bibinfo {year} {2026}{\natexlab{a}})\BibitemShut {NoStop}%
\bibitem [{\citenamefont
  {Spurio~Mancini}(2026{\natexlab{b}})}]{spuriomancini2026gradsolve}%
  \BibitemOpen
  \bibfield  {author} {\bibinfo {author} {\bibfnamefont {A.}~\bibnamefont
  {Spurio~Mancini}},\ }\href@noop {} {\bibinfo {title} {{GRADSOLVE: fast exact
  gradients for ODE ensembles on GPUs}}} (\bibinfo {year}
  {2026}{\natexlab{b}}),\ \Eprint {https://arxiv.org/abs/2609.02876}
  {arXiv:2609.02876} \BibitemShut {NoStop}%
\bibitem [{\citenamefont {Bradbury}\ \emph {et~al.}(2018)\citenamefont
  {Bradbury}, \citenamefont {Frostig}, \citenamefont {Hawkins}, \citenamefont
  {Johnson}, \citenamefont {Leary}, \citenamefont {Maclaurin}, \citenamefont
  {Necula}, \citenamefont {Paszke}, \citenamefont {VanderPlas}, \citenamefont
  {Wanderman-Milne},\ and\ \citenamefont {Zhang}}]{bradbury2018jax}%
  \BibitemOpen
  \bibfield  {author} {\bibinfo {author} {\bibfnamefont {J.}~\bibnamefont
  {Bradbury}}, \bibinfo {author} {\bibfnamefont {R.}~\bibnamefont {Frostig}},
  \bibinfo {author} {\bibfnamefont {P.}~\bibnamefont {Hawkins}}, \bibinfo
  {author} {\bibfnamefont {M.~J.}\ \bibnamefont {Johnson}}, \bibinfo {author}
  {\bibfnamefont {C.}~\bibnamefont {Leary}}, \bibinfo {author} {\bibfnamefont
  {D.}~\bibnamefont {Maclaurin}}, \bibinfo {author} {\bibfnamefont
  {G.}~\bibnamefont {Necula}}, \bibinfo {author} {\bibfnamefont
  {A.}~\bibnamefont {Paszke}}, \bibinfo {author} {\bibfnamefont
  {J.}~\bibnamefont {VanderPlas}}, \bibinfo {author} {\bibfnamefont
  {S.}~\bibnamefont {Wanderman-Milne}},\ and\ \bibinfo {author} {\bibfnamefont
  {Q.}~\bibnamefont {Zhang}},\ }\href@noop {} {\bibinfo {title} {{JAX}:
  composable transformations of {Python+NumPy} programs}},\ \bibinfo
  {howpublished} {\url{http://github.com/jax-ml/jax}} (\bibinfo {year}
  {2018})\BibitemShut {NoStop}%
\bibitem [{\citenamefont {Challinor}\ and\ \citenamefont
  {Lasenby}(1999)}]{challinor1999cmb}%
  \BibitemOpen
  \bibfield  {author} {\bibinfo {author} {\bibfnamefont {A.}~\bibnamefont
  {Challinor}}\ and\ \bibinfo {author} {\bibfnamefont {A.}~\bibnamefont
  {Lasenby}},\ }\bibfield  {title} {\bibinfo {title} {{Cosmic microwave
  background anisotropies in the cold dark matter model: a covariant and
  gauge-invariant approach}},\ }\href {https://doi.org/10.1086/306841}
  {\bibfield  {journal} {\bibinfo  {journal} {The Astrophysical Journal}\
  }\textbf {\bibinfo {volume} {513}},\ \bibinfo {pages} {1} (\bibinfo {year}
  {1999})},\ \Eprint {https://arxiv.org/abs/astro-ph/9804301}
  {arXiv:astro-ph/9804301} \BibitemShut {NoStop}%
\bibitem [{\citenamefont {Lewis}\ and\ \citenamefont
  {Challinor}(2002)}]{lewis2002evolution}%
  \BibitemOpen
  \bibfield  {author} {\bibinfo {author} {\bibfnamefont {A.}~\bibnamefont
  {Lewis}}\ and\ \bibinfo {author} {\bibfnamefont {A.}~\bibnamefont
  {Challinor}},\ }\bibfield  {title} {\bibinfo {title} {{Evolution of
  cosmological dark matter perturbations}},\ }\href
  {https://doi.org/10.1103/PhysRevD.66.023531} {\bibfield  {journal} {\bibinfo
  {journal} {Physical Review D}\ }\textbf {\bibinfo {volume} {66}},\ \bibinfo
  {pages} {023531} (\bibinfo {year} {2002})},\ \Eprint
  {https://arxiv.org/abs/astro-ph/0203507} {arXiv:astro-ph/0203507}
  \BibitemShut {NoStop}%
\bibitem [{\citenamefont {Ma}\ and\ \citenamefont
  {Bertschinger}(1995)}]{ma1995cosmological}%
  \BibitemOpen
  \bibfield  {author} {\bibinfo {author} {\bibfnamefont {C.-P.}\ \bibnamefont
  {Ma}}\ and\ \bibinfo {author} {\bibfnamefont {E.}~\bibnamefont
  {Bertschinger}},\ }\bibfield  {title} {\bibinfo {title} {{Cosmological
  perturbation theory in the synchronous and conformal Newtonian gauges}},\
  }\href@noop {} {\bibfield  {journal} {\bibinfo  {journal} {The Astrophysical
  Journal}\ }\textbf {\bibinfo {volume} {455}},\ \bibinfo {pages} {7} (\bibinfo
  {year} {1995})},\ \Eprint {https://arxiv.org/abs/astro-ph/9506072}
  {arXiv:astro-ph/9506072} \BibitemShut {NoStop}%
\bibitem [{\citenamefont {Lesgourgues}\ and\ \citenamefont
  {Tram}(2011)}]{lesgourgues2011tram}%
  \BibitemOpen
  \bibfield  {author} {\bibinfo {author} {\bibfnamefont {J.}~\bibnamefont
  {Lesgourgues}}\ and\ \bibinfo {author} {\bibfnamefont {T.}~\bibnamefont
  {Tram}},\ }\bibfield  {title} {\bibinfo {title} {{The Cosmic Linear
  Anisotropy Solving System (CLASS) IV: efficient implementation of non-cold
  relics}},\ }\href {https://doi.org/10.1088/1475-7516/2011/09/032} {\bibfield
  {journal} {\bibinfo  {journal} {Journal of Cosmology and Astroparticle
  Physics}\ }\textbf {\bibinfo {volume} {2011}}\bibfield  {number} {\bibinfo
  {number} { (09)},\ \bibinfo {pages} {032}},\ }\Eprint
  {https://arxiv.org/abs/1104.2935} {arXiv:1104.2935} \BibitemShut {NoStop}%
\bibitem [{\citenamefont {Nascimento}(2023)}]{nascimento2023accurate}%
  \BibitemOpen
  \bibfield  {author} {\bibinfo {author} {\bibfnamefont {C.}~\bibnamefont
  {Nascimento}},\ }\bibfield  {title} {\bibinfo {title} {{Accurate fluid
  approximation for massive neutrinos in cosmology}},\ }\href@noop {}
  {\bibfield  {journal} {\bibinfo  {journal} {Physical Review D}\ }\textbf
  {\bibinfo {volume} {108}},\ \bibinfo {pages} {023505} (\bibinfo {year}
  {2023})},\ \Eprint {https://arxiv.org/abs/2303.09580} {arXiv:2303.09580}
  \BibitemShut {NoStop}%
\bibitem [{\citenamefont {Nasiri}\ \emph {et~al.}(2026)\citenamefont {Nasiri},
  \citenamefont {Saravanan},\ and\ \citenamefont
  {Nascimento}}]{nasiri2026going}%
  \BibitemOpen
  \bibfield  {author} {\bibinfo {author} {\bibfnamefont {A.}~\bibnamefont
  {Nasiri}}, \bibinfo {author} {\bibfnamefont {M.}~\bibnamefont {Saravanan}},\
  and\ \bibinfo {author} {\bibfnamefont {C.~B.~d.}\ \bibnamefont
  {Nascimento}},\ }\bibfield  {title} {\bibinfo {title} {{Going off the
  (momentum) grid: A simple implementation of noncold relics in linear
  Boltzmann solvers}},\ }\href@noop {} {\bibfield  {journal} {\bibinfo
  {journal} {arXiv e-prints}\ } (\bibinfo {year} {2026})},\ \Eprint
  {https://arxiv.org/abs/2610.40275} {arXiv:2610.40275} \BibitemShut {NoStop}%
\bibitem [{\citenamefont {Seager}\ \emph {et~al.}(1999)\citenamefont {Seager},
  \citenamefont {Sasselov},\ and\ \citenamefont {Scott}}]{seager1999new}%
  \BibitemOpen
  \bibfield  {author} {\bibinfo {author} {\bibfnamefont {S.}~\bibnamefont
  {Seager}}, \bibinfo {author} {\bibfnamefont {D.~D.}\ \bibnamefont
  {Sasselov}},\ and\ \bibinfo {author} {\bibfnamefont {D.}~\bibnamefont
  {Scott}},\ }\bibfield  {title} {\bibinfo {title} {{A new calculation of the
  recombination epoch}},\ }\href@noop {} {\bibfield  {journal} {\bibinfo
  {journal} {The Astrophysical Journal Letters}\ }\textbf {\bibinfo {volume}
  {523}},\ \bibinfo {pages} {L1} (\bibinfo {year} {1999})},\ \Eprint
  {https://arxiv.org/abs/astro-ph/9909275} {arXiv:astro-ph/9909275}
  \BibitemShut {NoStop}%
\bibitem [{\citenamefont {Lewis}(2008)}]{lewis2008cosmological}%
  \BibitemOpen
  \bibfield  {author} {\bibinfo {author} {\bibfnamefont {A.}~\bibnamefont
  {Lewis}},\ }\bibfield  {title} {\bibinfo {title} {{Cosmological parameters
  from WMAP 5-year temperature maps}},\ }\href
  {https://doi.org/10.1103/PhysRevD.78.023002} {\bibfield  {journal} {\bibinfo
  {journal} {Physical Review D}\ }\textbf {\bibinfo {volume} {78}},\ \bibinfo
  {pages} {023002} (\bibinfo {year} {2008})},\ \Eprint
  {https://arxiv.org/abs/0804.3865} {arXiv:0804.3865} \BibitemShut {NoStop}%
\bibitem [{\citenamefont {Seljak}\ and\ \citenamefont
  {Zaldarriaga}(1996)}]{seljak1996line}%
  \BibitemOpen
  \bibfield  {author} {\bibinfo {author} {\bibfnamefont {U.}~\bibnamefont
  {Seljak}}\ and\ \bibinfo {author} {\bibfnamefont {M.}~\bibnamefont
  {Zaldarriaga}},\ }\bibfield  {title} {\bibinfo {title} {{A line-of-sight
  integration approach to cosmic microwave background anisotropies}},\
  }\href@noop {} {\bibfield  {journal} {\bibinfo  {journal} {The Astrophysical
  Journal}\ }\textbf {\bibinfo {volume} {469}},\ \bibinfo {pages} {437}
  (\bibinfo {year} {1996})},\ \Eprint {https://arxiv.org/abs/astro-ph/9603033}
  {arXiv:astro-ph/9603033} \BibitemShut {NoStop}%
\bibitem [{\citenamefont {Challinor}\ and\ \citenamefont
  {Lewis}(2005)}]{challinor2005lensed}%
  \BibitemOpen
  \bibfield  {author} {\bibinfo {author} {\bibfnamefont {A.}~\bibnamefont
  {Challinor}}\ and\ \bibinfo {author} {\bibfnamefont {A.}~\bibnamefont
  {Lewis}},\ }\bibfield  {title} {\bibinfo {title} {{Lensed CMB power spectra
  from all-sky correlation functions}},\ }\href@noop {} {\bibfield  {journal}
  {\bibinfo  {journal} {Physical Review D}\ }\textbf {\bibinfo {volume} {71}},\
  \bibinfo {pages} {103010} (\bibinfo {year} {2005})},\ \Eprint
  {https://arxiv.org/abs/astro-ph/0502425} {arXiv:astro-ph/0502425}
  \BibitemShut {NoStop}%
\bibitem [{\citenamefont {Mead}\ \emph {et~al.}(2015)\citenamefont {Mead},
  \citenamefont {Peacock}, \citenamefont {Heymans}, \citenamefont {Joudaki},\
  and\ \citenamefont {Heavens}}]{mead2015accurate}%
  \BibitemOpen
  \bibfield  {author} {\bibinfo {author} {\bibfnamefont {A.}~\bibnamefont
  {Mead}}, \bibinfo {author} {\bibfnamefont {J.}~\bibnamefont {Peacock}},
  \bibinfo {author} {\bibfnamefont {C.}~\bibnamefont {Heymans}}, \bibinfo
  {author} {\bibfnamefont {S.}~\bibnamefont {Joudaki}},\ and\ \bibinfo {author}
  {\bibfnamefont {A.}~\bibnamefont {Heavens}},\ }\bibfield  {title} {\bibinfo
  {title} {{An accurate halo model for fitting non-linear cosmological power
  spectra and baryonic feedback models}},\ }\href@noop {} {\bibfield  {journal}
  {\bibinfo  {journal} {Monthly Notices of the Royal Astronomical Society}\
  }\textbf {\bibinfo {volume} {454}},\ \bibinfo {pages} {1958} (\bibinfo {year}
  {2015})},\ \Eprint {https://arxiv.org/abs/1505.07833} {arXiv:1505.07833}
  \BibitemShut {NoStop}%
\bibitem [{\citenamefont {Mead}\ \emph {et~al.}(2016)\citenamefont {Mead},
  \citenamefont {Heymans}, \citenamefont {Lombriser}, \citenamefont {Peacock},
  \citenamefont {Steele},\ and\ \citenamefont {Winther}}]{mead2016accurate}%
  \BibitemOpen
  \bibfield  {author} {\bibinfo {author} {\bibfnamefont {A.}~\bibnamefont
  {Mead}}, \bibinfo {author} {\bibfnamefont {C.}~\bibnamefont {Heymans}},
  \bibinfo {author} {\bibfnamefont {L.}~\bibnamefont {Lombriser}}, \bibinfo
  {author} {\bibfnamefont {J.}~\bibnamefont {Peacock}}, \bibinfo {author}
  {\bibfnamefont {O.}~\bibnamefont {Steele}},\ and\ \bibinfo {author}
  {\bibfnamefont {H.}~\bibnamefont {Winther}},\ }\bibfield  {title} {\bibinfo
  {title} {{Accurate halo-model matter power spectra with dark energy, massive
  neutrinos and modified gravitational forces}},\ }\href@noop {} {\bibfield
  {journal} {\bibinfo  {journal} {Monthly Notices of the Royal Astronomical
  Society}\ }\textbf {\bibinfo {volume} {459}},\ \bibinfo {pages} {1468}
  (\bibinfo {year} {2016})},\ \Eprint {https://arxiv.org/abs/1602.02154}
  {arXiv:1602.02154} \BibitemShut {NoStop}%
\bibitem [{\citenamefont {Mead}\ \emph {et~al.}(2021)\citenamefont {Mead},
  \citenamefont {Brieden}, \citenamefont {Tr{\"o}ster},\ and\ \citenamefont
  {Heymans}}]{mead2021hmcode}%
  \BibitemOpen
  \bibfield  {author} {\bibinfo {author} {\bibfnamefont {A.~J.}\ \bibnamefont
  {Mead}}, \bibinfo {author} {\bibfnamefont {S.}~\bibnamefont {Brieden}},
  \bibinfo {author} {\bibfnamefont {T.}~\bibnamefont {Tr{\"o}ster}},\ and\
  \bibinfo {author} {\bibfnamefont {C.}~\bibnamefont {Heymans}},\ }\bibfield
  {title} {\bibinfo {title} {{HMcode-2020: improved modelling of non-linear
  cosmological power spectra with baryonic feedback}},\ }\href@noop {}
  {\bibfield  {journal} {\bibinfo  {journal} {Monthly Notices of the Royal
  Astronomical Society}\ }\textbf {\bibinfo {volume} {502}},\ \bibinfo {pages}
  {1401} (\bibinfo {year} {2021})},\ \bibinfo {note}
  {\url{https://github.com/alexander-mead/HMcode}},\ \Eprint
  {https://arxiv.org/abs/2009.01858} {arXiv:2009.01858} \BibitemShut {NoStop}%
\bibitem [{\citenamefont {Smith}\ \emph {et~al.}(2003)\citenamefont {Smith},
  \citenamefont {Peacock}, \citenamefont {Jenkins}, \citenamefont {White},
  \citenamefont {Frenk}, \citenamefont {Pearce}, \citenamefont {Thomas},
  \citenamefont {Efstathiou},\ and\ \citenamefont
  {Couchman}}]{smith2003stable}%
  \BibitemOpen
  \bibfield  {author} {\bibinfo {author} {\bibfnamefont {R.~E.}\ \bibnamefont
  {Smith}}, \bibinfo {author} {\bibfnamefont {J.~A.}\ \bibnamefont {Peacock}},
  \bibinfo {author} {\bibfnamefont {A.}~\bibnamefont {Jenkins}}, \bibinfo
  {author} {\bibfnamefont {S.~D.~M.}\ \bibnamefont {White}}, \bibinfo {author}
  {\bibfnamefont {C.~S.}\ \bibnamefont {Frenk}}, \bibinfo {author}
  {\bibfnamefont {F.~R.}\ \bibnamefont {Pearce}}, \bibinfo {author}
  {\bibfnamefont {P.~A.}\ \bibnamefont {Thomas}}, \bibinfo {author}
  {\bibfnamefont {G.}~\bibnamefont {Efstathiou}},\ and\ \bibinfo {author}
  {\bibfnamefont {H.~M.~P.}\ \bibnamefont {Couchman}},\ }\bibfield  {title}
  {\bibinfo {title} {{Stable clustering, the halo model and non-linear
  cosmological power spectra}},\ }\href
  {https://doi.org/10.1046/j.1365-8711.2003.06503.x} {\bibfield  {journal}
  {\bibinfo  {journal} {Monthly Notices of the Royal Astronomical Society}\
  }\textbf {\bibinfo {volume} {341}},\ \bibinfo {pages} {1311} (\bibinfo {year}
  {2003})},\ \Eprint {https://arxiv.org/abs/astro-ph/0207664}
  {arXiv:astro-ph/0207664} \BibitemShut {NoStop}%
\bibitem [{\citenamefont {Takahashi}\ \emph {et~al.}(2012)\citenamefont
  {Takahashi}, \citenamefont {Sato}, \citenamefont {Nishimichi}, \citenamefont
  {Taruya},\ and\ \citenamefont {Oguri}}]{takahashi2012revising}%
  \BibitemOpen
  \bibfield  {author} {\bibinfo {author} {\bibfnamefont {R.}~\bibnamefont
  {Takahashi}}, \bibinfo {author} {\bibfnamefont {M.}~\bibnamefont {Sato}},
  \bibinfo {author} {\bibfnamefont {T.}~\bibnamefont {Nishimichi}}, \bibinfo
  {author} {\bibfnamefont {A.}~\bibnamefont {Taruya}},\ and\ \bibinfo {author}
  {\bibfnamefont {M.}~\bibnamefont {Oguri}},\ }\bibfield  {title} {\bibinfo
  {title} {{Revising the halofit model for the nonlinear matter power
  spectrum}},\ }\href {https://doi.org/10.1088/0004-637X/761/2/152} {\bibfield
  {journal} {\bibinfo  {journal} {The Astrophysical Journal}\ }\textbf
  {\bibinfo {volume} {761}},\ \bibinfo {pages} {152} (\bibinfo {year}
  {2012})},\ \Eprint {https://arxiv.org/abs/1208.2701} {arXiv:1208.2701}
  \BibitemShut {NoStop}%
\bibitem [{\citenamefont {Bird}\ \emph {et~al.}(2012)\citenamefont {Bird},
  \citenamefont {Viel},\ and\ \citenamefont {Haehnelt}}]{bird2012massive}%
  \BibitemOpen
  \bibfield  {author} {\bibinfo {author} {\bibfnamefont {S.}~\bibnamefont
  {Bird}}, \bibinfo {author} {\bibfnamefont {M.}~\bibnamefont {Viel}},\ and\
  \bibinfo {author} {\bibfnamefont {M.~G.}\ \bibnamefont {Haehnelt}},\
  }\bibfield  {title} {\bibinfo {title} {{Massive neutrinos and the non-linear
  matter power spectrum}},\ }\href
  {https://doi.org/10.1111/j.1365-2966.2011.20222.x} {\bibfield  {journal}
  {\bibinfo  {journal} {Monthly Notices of the Royal Astronomical Society}\
  }\textbf {\bibinfo {volume} {420}},\ \bibinfo {pages} {2551} (\bibinfo {year}
  {2012})},\ \Eprint {https://arxiv.org/abs/1109.4416} {arXiv:1109.4416}
  \BibitemShut {NoStop}%
\bibitem [{\citenamefont {Kidger}(2021)}]{kidger2021neural}%
  \BibitemOpen
  \bibfield  {author} {\bibinfo {author} {\bibfnamefont {P.}~\bibnamefont
  {Kidger}},\ }\emph {\bibinfo {title} {{On neural differential equations}}},\
  \href@noop {} {Ph.D. thesis},\ \bibinfo  {school} {University of Oxford}
  (\bibinfo {year} {2021}),\ \bibinfo {note} {\texttt{diffrax}:
  \url{https://github.com/patrick-kidger/diffrax}},\ \Eprint
  {https://arxiv.org/abs/2202.02435} {arXiv:2202.02435} \BibitemShut {NoStop}%
\bibitem [{\citenamefont {Kv{\ae}rn{\o}}(2004)}]{kvaerno2004singly}%
  \BibitemOpen
  \bibfield  {author} {\bibinfo {author} {\bibfnamefont {A.}~\bibnamefont
  {Kv{\ae}rn{\o}}},\ }\bibfield  {title} {\bibinfo {title} {Singly diagonally
  implicit {Runge--Kutta} methods with an explicit first stage},\ }\href
  {https://doi.org/10.1023/B:BITN.0000046811.70614.38} {\bibfield  {journal}
  {\bibinfo  {journal} {BIT Numerical Mathematics}\ }\textbf {\bibinfo {volume}
  {44}},\ \bibinfo {pages} {489} (\bibinfo {year} {2004})}\BibitemShut
  {NoStop}%
\bibitem [{\citenamefont
  {Spurio~Mancini}(2026{\natexlab{c}})}]{spuriomancini2026differentiable}%
  \BibitemOpen
  \bibfield  {author} {\bibinfo {author} {\bibfnamefont {A.}~\bibnamefont
  {Spurio~Mancini}},\ }\bibfield  {title} {\bibinfo {title} {{Differentiable
  astrophysics at scale: solving and differentiating ODE ensembles on the
  GPU}},\ }\href@noop {} {\bibfield  {journal} {\bibinfo  {journal} {arXiv
  e-prints}\ } (\bibinfo {year} {2026}{\natexlab{c}})},\ \Eprint
  {https://arxiv.org/abs/2609.28458} {arXiv:2609.28458} \BibitemShut {NoStop}%
\bibitem [{\citenamefont {Steinebach}(2023)}]{steinebach2023rodas5p}%
  \BibitemOpen
  \bibfield  {author} {\bibinfo {author} {\bibfnamefont {G.}~\bibnamefont
  {Steinebach}},\ }\bibfield  {title} {\bibinfo {title} {Construction of
  {Rosenbrock--Wanner} method {Rodas5P} and numerical benchmarks within the
  {Julia} differential equations package},\ }\href
  {https://doi.org/10.1007/s10543-023-00967-x} {\bibfield  {journal} {\bibinfo
  {journal} {BIT Numerical Mathematics}\ }\textbf {\bibinfo {volume} {63}},\
  \bibinfo {pages} {27} (\bibinfo {year} {2023})}\BibitemShut {NoStop}%
\bibitem [{\citenamefont {Casas}\ \emph {et~al.}(2026)\citenamefont {Casas},
  \citenamefont {Pamuk}, \citenamefont {Sabarish}, \citenamefont {Sakr},
  \citenamefont {Sapone}, \citenamefont {Leizerovich}, \citenamefont
  {Frusciante}, \citenamefont {Pace}, \citenamefont {Bellini}, \citenamefont
  {Koyama}, \citenamefont {Camera},\ and\ \citenamefont
  {Raveri}}]{casas2026cosmicjellyfish}%
  \BibitemOpen
  \bibfield  {author} {\bibinfo {author} {\bibfnamefont {S.}~\bibnamefont
  {Casas}}, \bibinfo {author} {\bibfnamefont {S.}~\bibnamefont {Pamuk}},
  \bibinfo {author} {\bibfnamefont {V.~M.}\ \bibnamefont {Sabarish}}, \bibinfo
  {author} {\bibfnamefont {Z.}~\bibnamefont {Sakr}}, \bibinfo {author}
  {\bibfnamefont {D.}~\bibnamefont {Sapone}}, \bibinfo {author} {\bibfnamefont
  {M.}~\bibnamefont {Leizerovich}}, \bibinfo {author} {\bibfnamefont
  {N.}~\bibnamefont {Frusciante}}, \bibinfo {author} {\bibfnamefont
  {F.}~\bibnamefont {Pace}}, \bibinfo {author} {\bibfnamefont {E.}~\bibnamefont
  {Bellini}}, \bibinfo {author} {\bibfnamefont {K.}~\bibnamefont {Koyama}},
  \bibinfo {author} {\bibfnamefont {S.}~\bibnamefont {Camera}},\ and\ \bibinfo
  {author} {\bibfnamefont {M.}~\bibnamefont {Raveri}},\ }\bibfield  {title}
  {\bibinfo {title} {{cosmicjellyfish: Fisher-matrix and Monte Carlo forecasts
  for cosmological surveys in Python and JAX}},\ }\href@noop {} {\bibfield
  {journal} {\bibinfo  {journal} {arXiv e-prints}\ } (\bibinfo {year}
  {2026})},\ \bibinfo {note}
  {\url{https://github.com/santiagocasas/cosmicjellyfish}},\ \Eprint
  {https://arxiv.org/abs/2611.38546} {arXiv:2611.38546 [astro-ph.CO]}
  \BibitemShut {NoStop}%
\bibitem [{\citenamefont {{Simons Observatory
  Collaboration}}(2022)}]{so_noise_models}%
  \BibitemOpen
  \bibfield  {author} {\bibinfo {author} {\bibnamefont {{Simons Observatory
  Collaboration}}},\ }\href@noop {} {\bibinfo {title} {{so\_noise\_models:
  noise curves of the Simons Observatory}}},\ \bibinfo {howpublished}
  {\url{https://github.com/simonsobs/so_noise_models}} (\bibinfo {year}
  {2022}),\ \bibinfo {note} {{LAT} noise model v3.1, lensing noise
  v3.1.1}\BibitemShut {NoStop}%
\bibitem [{\citenamefont {Ali-Ha{\"i}moud}\ and\ \citenamefont
  {Hirata}(2011)}]{alihaimoud2011hyrec}%
  \BibitemOpen
  \bibfield  {author} {\bibinfo {author} {\bibfnamefont {Y.}~\bibnamefont
  {Ali-Ha{\"i}moud}}\ and\ \bibinfo {author} {\bibfnamefont {C.~M.}\
  \bibnamefont {Hirata}},\ }\bibfield  {title} {\bibinfo {title} {{HyRec: A
  fast and highly accurate primordial hydrogen and helium recombination
  code}},\ }\href@noop {} {\bibfield  {journal} {\bibinfo  {journal} {Physical
  Review D}\ }\textbf {\bibinfo {volume} {83}},\ \bibinfo {pages} {043513}
  (\bibinfo {year} {2011})},\ \Eprint {https://arxiv.org/abs/1011.3758}
  {arXiv:1011.3758} \BibitemShut {NoStop}%
\bibitem [{\citenamefont {Lee}\ and\ \citenamefont
  {Ali-Ha{\"i}moud}(2020)}]{lee2020hyrec2}%
  \BibitemOpen
  \bibfield  {author} {\bibinfo {author} {\bibfnamefont {N.}~\bibnamefont
  {Lee}}\ and\ \bibinfo {author} {\bibfnamefont {Y.}~\bibnamefont
  {Ali-Ha{\"i}moud}},\ }\bibfield  {title} {\bibinfo {title} {{HYREC-2: a
  highly accurate sub-millisecond recombination code}},\ }\href
  {https://doi.org/10.1103/PhysRevD.102.083517} {\bibfield  {journal} {\bibinfo
   {journal} {Physical Review D}\ }\textbf {\bibinfo {volume} {102}},\ \bibinfo
  {pages} {083517} (\bibinfo {year} {2020})},\ \bibinfo {note}
  {\url{https://github.com/nanoomlee/HYREC-2}},\ \Eprint
  {https://arxiv.org/abs/2007.14114} {arXiv:2007.14114} \BibitemShut {NoStop}%
\bibitem [{\citenamefont {{Planck Collaboration}}\ \emph
  {et~al.}(2020)\citenamefont {{Planck Collaboration}}, \citenamefont {Aghanim}
  \emph {et~al.}}]{planck2018parameters}%
  \BibitemOpen
  \bibfield  {author} {\bibinfo {author} {\bibnamefont {{Planck
  Collaboration}}}, \bibinfo {author} {\bibfnamefont {N.}~\bibnamefont
  {Aghanim}}, \emph {et~al.},\ }\bibfield  {title} {\bibinfo {title} {{Planck
  2018 results. VI. Cosmological parameters}},\ }\href@noop {} {\bibfield
  {journal} {\bibinfo  {journal} {Astronomy \& Astrophysics}\ }\textbf
  {\bibinfo {volume} {641}},\ \bibinfo {pages} {A6} (\bibinfo {year} {2020})},\
  \Eprint {https://arxiv.org/abs/1807.06209} {arXiv:1807.06209} \BibitemShut
  {NoStop}%
\bibitem [{\citenamefont {Hirata}\ and\ \citenamefont
  {Seljak}(2004)}]{hirata2004intrinsic}%
  \BibitemOpen
  \bibfield  {author} {\bibinfo {author} {\bibfnamefont {C.~M.}\ \bibnamefont
  {Hirata}}\ and\ \bibinfo {author} {\bibfnamefont {U.}~\bibnamefont
  {Seljak}},\ }\bibfield  {title} {\bibinfo {title} {{Intrinsic
  alignment-lensing interference as a contaminant of cosmic shear}},\
  }\href@noop {} {\bibfield  {journal} {\bibinfo  {journal} {Physical Review
  D}\ }\textbf {\bibinfo {volume} {70}},\ \bibinfo {pages} {063526} (\bibinfo
  {year} {2004})},\ \Eprint {https://arxiv.org/abs/astro-ph/0406275}
  {arXiv:astro-ph/0406275} \BibitemShut {NoStop}%
\bibitem [{\citenamefont {Bridle}\ and\ \citenamefont
  {King}(2007)}]{bridle2007dark}%
  \BibitemOpen
  \bibfield  {author} {\bibinfo {author} {\bibfnamefont {S.}~\bibnamefont
  {Bridle}}\ and\ \bibinfo {author} {\bibfnamefont {L.}~\bibnamefont {King}},\
  }\bibfield  {title} {\bibinfo {title} {{Dark energy constraints from cosmic
  shear power spectra: impact of intrinsic alignments on photometric redshift
  requirements}},\ }\href@noop {} {\bibfield  {journal} {\bibinfo  {journal}
  {New Journal of Physics}\ }\textbf {\bibinfo {volume} {9}},\ \bibinfo {pages}
  {444} (\bibinfo {year} {2007})},\ \Eprint {https://arxiv.org/abs/0705.0166}
  {arXiv:0705.0166} \BibitemShut {NoStop}%
\bibitem [{\citenamefont {Hoffman}\ \emph {et~al.}(2021)\citenamefont
  {Hoffman}, \citenamefont {Radul},\ and\ \citenamefont
  {Sountsov}}]{hoffman2021adaptive}%
  \BibitemOpen
  \bibfield  {author} {\bibinfo {author} {\bibfnamefont {M.}~\bibnamefont
  {Hoffman}}, \bibinfo {author} {\bibfnamefont {A.}~\bibnamefont {Radul}},\
  and\ \bibinfo {author} {\bibfnamefont {P.}~\bibnamefont {Sountsov}},\
  }\bibfield  {title} {\bibinfo {title} {{An adaptive-MCMC scheme for setting
  trajectory lengths in Hamiltonian Monte Carlo}},\ }in\ \href
  {https://proceedings.mlr.press/v130/hoffman21a.html} {\emph {\bibinfo
  {booktitle} {Proceedings of the 24th International Conference on Artificial
  Intelligence and Statistics}}},\ \bibinfo {series} {Proceedings of Machine
  Learning Research}, Vol.\ \bibinfo {volume} {130}\ (\bibinfo {year} {2021})\
  pp.\ \bibinfo {pages} {3907--3915}\BibitemShut {NoStop}%
\bibitem [{\citenamefont {Cabezas}\ \emph {et~al.}(2024)\citenamefont
  {Cabezas}, \citenamefont {Corenflos}, \citenamefont {Lao}, \citenamefont
  {Louf} \emph {et~al.}}]{cabezas2024blackjax}%
  \BibitemOpen
  \bibfield  {author} {\bibinfo {author} {\bibfnamefont {A.}~\bibnamefont
  {Cabezas}}, \bibinfo {author} {\bibfnamefont {A.}~\bibnamefont {Corenflos}},
  \bibinfo {author} {\bibfnamefont {J.}~\bibnamefont {Lao}}, \bibinfo {author}
  {\bibfnamefont {R.}~\bibnamefont {Louf}}, \emph {et~al.},\ }\href@noop {}
  {\bibinfo {title} {{BlackJAX: composable Bayesian inference in JAX}}},\
  \bibinfo {howpublished} {\url{https://github.com/blackjax-devs/blackjax}}
  (\bibinfo {year} {2024}),\ \Eprint {https://arxiv.org/abs/2402.10797}
  {arXiv:2402.10797} \BibitemShut {NoStop}%
\bibitem [{\citenamefont {Vehtari}\ \emph {et~al.}(2021)\citenamefont
  {Vehtari}, \citenamefont {Gelman}, \citenamefont {Simpson}, \citenamefont
  {Carpenter},\ and\ \citenamefont {B\"urkner}}]{vehtari2021rank}%
  \BibitemOpen
  \bibfield  {author} {\bibinfo {author} {\bibfnamefont {A.}~\bibnamefont
  {Vehtari}}, \bibinfo {author} {\bibfnamefont {A.}~\bibnamefont {Gelman}},
  \bibinfo {author} {\bibfnamefont {D.}~\bibnamefont {Simpson}}, \bibinfo
  {author} {\bibfnamefont {B.}~\bibnamefont {Carpenter}},\ and\ \bibinfo
  {author} {\bibfnamefont {P.-C.}\ \bibnamefont {B\"urkner}},\ }\bibfield
  {title} {\bibinfo {title} {{Rank-normalization, folding, and localization: an
  improved $\hat{R}$ for assessing convergence of MCMC}},\ }\href@noop {}
  {\bibfield  {journal} {\bibinfo  {journal} {Bayesian Analysis}\ }\textbf
  {\bibinfo {volume} {16}},\ \bibinfo {pages} {667} (\bibinfo {year} {2021})},\
  \Eprint {https://arxiv.org/abs/1903.08008} {arXiv:1903.08008} \BibitemShut
  {NoStop}%
\bibitem [{\citenamefont {Torrado}\ and\ \citenamefont
  {Lewis}(2021)}]{torrado2021cobaya}%
  \BibitemOpen
  \bibfield  {author} {\bibinfo {author} {\bibfnamefont {J.}~\bibnamefont
  {Torrado}}\ and\ \bibinfo {author} {\bibfnamefont {A.}~\bibnamefont
  {Lewis}},\ }\bibfield  {title} {\bibinfo {title} {{Cobaya: code for Bayesian
  analysis of hierarchical physical models}},\ }\href@noop {} {\bibfield
  {journal} {\bibinfo  {journal} {Journal of Cosmology and Astroparticle
  Physics}\ }\textbf {\bibinfo {volume} {2021}}\bibfield  {number} {\bibinfo
  {number} { (05)},\ \bibinfo {pages} {057}},\ }\bibinfo {note}
  {\url{https://github.com/CobayaSampler/cobaya}},\ \Eprint
  {https://arxiv.org/abs/2005.05290} {arXiv:2005.05290} \BibitemShut {NoStop}%
\bibitem [{\citenamefont {Lewis}\ and\ \citenamefont
  {Bridle}(2002)}]{lewis2002cosmological}%
  \BibitemOpen
  \bibfield  {author} {\bibinfo {author} {\bibfnamefont {A.}~\bibnamefont
  {Lewis}}\ and\ \bibinfo {author} {\bibfnamefont {S.}~\bibnamefont {Bridle}},\
  }\bibfield  {title} {\bibinfo {title} {{Cosmological parameters from {CMB}
  and other data: a {Monte Carlo} approach}},\ }\href@noop {} {\bibfield
  {journal} {\bibinfo  {journal} {Physical Review D}\ }\textbf {\bibinfo
  {volume} {66}},\ \bibinfo {pages} {103511} (\bibinfo {year} {2002})},\
  \Eprint {https://arxiv.org/abs/astro-ph/0205436} {arXiv:astro-ph/0205436}
  \BibitemShut {NoStop}%
\bibitem [{\citenamefont {Neal}(2005)}]{neal2005dragging}%
  \BibitemOpen
  \bibfield  {author} {\bibinfo {author} {\bibfnamefont {R.~M.}\ \bibnamefont
  {Neal}},\ }\href@noop {} {\bibinfo {title} {{Taking bigger Metropolis steps
  by dragging fast variables}}} (\bibinfo {year} {2005}),\ \Eprint
  {https://arxiv.org/abs/math/0502099} {arXiv:math/0502099} \BibitemShut
  {NoStop}%
\bibitem [{\citenamefont {Lewis}(2013)}]{lewis2013efficient}%
  \BibitemOpen
  \bibfield  {author} {\bibinfo {author} {\bibfnamefont {A.}~\bibnamefont
  {Lewis}},\ }\bibfield  {title} {\bibinfo {title} {{Efficient sampling of fast
  and slow cosmological parameters}},\ }\href@noop {} {\bibfield  {journal}
  {\bibinfo  {journal} {Physical Review D}\ }\textbf {\bibinfo {volume} {87}},\
  \bibinfo {pages} {103529} (\bibinfo {year} {2013})},\ \Eprint
  {https://arxiv.org/abs/1304.4473} {arXiv:1304.4473} \BibitemShut {NoStop}%
\bibitem [{\citenamefont {Kumar}\ \emph {et~al.}(2019)\citenamefont {Kumar},
  \citenamefont {Carroll}, \citenamefont {Hartikainen},\ and\ \citenamefont
  {Martin}}]{kumar2019arviz}%
  \BibitemOpen
  \bibfield  {author} {\bibinfo {author} {\bibfnamefont {R.}~\bibnamefont
  {Kumar}}, \bibinfo {author} {\bibfnamefont {C.}~\bibnamefont {Carroll}},
  \bibinfo {author} {\bibfnamefont {A.}~\bibnamefont {Hartikainen}},\ and\
  \bibinfo {author} {\bibfnamefont {O.}~\bibnamefont {Martin}},\ }\bibfield
  {title} {\bibinfo {title} {{ArviZ a unified library for exploratory analysis
  of Bayesian models in Python}},\ }\href {https://doi.org/10.21105/joss.01143}
  {\bibfield  {journal} {\bibinfo  {journal} {Journal of Open Source Software}\
  }\textbf {\bibinfo {volume} {4}},\ \bibinfo {pages} {1143} (\bibinfo {year}
  {2019})},\ \bibinfo {note}
  {\url{https://github.com/arviz-devs/arviz}}\BibitemShut {NoStop}%
\bibitem [{\citenamefont {Hojjati}\ \emph {et~al.}(2011)\citenamefont
  {Hojjati}, \citenamefont {Pogosian},\ and\ \citenamefont
  {Zhao}}]{hojjati2011testing}%
  \BibitemOpen
  \bibfield  {author} {\bibinfo {author} {\bibfnamefont {A.}~\bibnamefont
  {Hojjati}}, \bibinfo {author} {\bibfnamefont {L.}~\bibnamefont {Pogosian}},\
  and\ \bibinfo {author} {\bibfnamefont {G.-B.}\ \bibnamefont {Zhao}},\
  }\bibfield  {title} {\bibinfo {title} {{Testing gravity with CAMB and
  CosmoMC}},\ }\href {https://doi.org/10.1088/1475-7516/2011/08/005} {\bibfield
   {journal} {\bibinfo  {journal} {Journal of Cosmology and Astroparticle
  Physics}\ }\textbf {\bibinfo {volume} {2011}}\bibfield  {number} {\bibinfo
  {number} { (08)},\ \bibinfo {pages} {005}},\ }\Eprint
  {https://arxiv.org/abs/1106.4543} {arXiv:1106.4543} \BibitemShut {NoStop}%
\bibitem [{\citenamefont {Zucca}\ \emph {et~al.}(2019)\citenamefont {Zucca},
  \citenamefont {Pogosian}, \citenamefont {Silvestri},\ and\ \citenamefont
  {Zhao}}]{zucca2019mgcamb}%
  \BibitemOpen
  \bibfield  {author} {\bibinfo {author} {\bibfnamefont {A.}~\bibnamefont
  {Zucca}}, \bibinfo {author} {\bibfnamefont {L.}~\bibnamefont {Pogosian}},
  \bibinfo {author} {\bibfnamefont {A.}~\bibnamefont {Silvestri}},\ and\
  \bibinfo {author} {\bibfnamefont {G.-B.}\ \bibnamefont {Zhao}},\ }\bibfield
  {title} {\bibinfo {title} {{MGCAMB with massive neutrinos and dynamical dark
  energy}},\ }\href@noop {} {\bibfield  {journal} {\bibinfo  {journal} {Journal
  of Cosmology and Astroparticle Physics}\ }\textbf {\bibinfo {volume}
  {2019}}\bibfield  {number} {\bibinfo  {number} { (05)},\ \bibinfo {pages}
  {001}},\ }\Eprint {https://arxiv.org/abs/1901.05956} {arXiv:1901.05956}
  \BibitemShut {NoStop}%
\bibitem [{\citenamefont {Wang}\ \emph {et~al.}(2023)\citenamefont {Wang},
  \citenamefont {Mirpoorian}, \citenamefont {Pogosian}, \citenamefont
  {Silvestri},\ and\ \citenamefont {Zhao}}]{wang2023mgcamb}%
  \BibitemOpen
  \bibfield  {author} {\bibinfo {author} {\bibfnamefont {Z.}~\bibnamefont
  {Wang}}, \bibinfo {author} {\bibfnamefont {S.~H.}\ \bibnamefont
  {Mirpoorian}}, \bibinfo {author} {\bibfnamefont {L.}~\bibnamefont
  {Pogosian}}, \bibinfo {author} {\bibfnamefont {A.}~\bibnamefont
  {Silvestri}},\ and\ \bibinfo {author} {\bibfnamefont {G.-B.}\ \bibnamefont
  {Zhao}},\ }\bibfield  {title} {\bibinfo {title} {{New MGCAMB tests of gravity
  with CosmoMC and Cobaya}},\ }\href@noop {} {\bibfield  {journal} {\bibinfo
  {journal} {Journal of Cosmology and Astroparticle Physics}\ }\textbf
  {\bibinfo {volume} {2023}}\bibfield  {number} {\bibinfo  {number} { (08)},\
  \bibinfo {pages} {038}},\ }\bibinfo {note}
  {\url{https://github.com/sfu-cosmo/MGCAMB}, commit \texttt{cb1a03e}},\
  \Eprint {https://arxiv.org/abs/2305.05667} {arXiv:2305.05667} \BibitemShut
  {NoStop}%
\bibitem [{\citenamefont {{DES Collaboration}}\ \emph
  {et~al.}(2023)\citenamefont {{DES Collaboration}}, \citenamefont {Abbott}
  \emph {et~al.}}]{des2023extensions}%
  \BibitemOpen
  \bibfield  {author} {\bibinfo {author} {\bibnamefont {{DES Collaboration}}},
  \bibinfo {author} {\bibfnamefont {T.~M.~C.}\ \bibnamefont {Abbott}}, \emph
  {et~al.},\ }\bibfield  {title} {\bibinfo {title} {{Dark Energy Survey Year 3
  results: Constraints on extensions to $\Lambda$CDM with weak lensing and
  galaxy clustering}},\ }\href@noop {} {\bibfield  {journal} {\bibinfo
  {journal} {Physical Review D}\ }\textbf {\bibinfo {volume} {107}},\ \bibinfo
  {pages} {083504} (\bibinfo {year} {2023})},\ \Eprint
  {https://arxiv.org/abs/2207.05766} {arXiv:2207.05766} \BibitemShut {NoStop}%
\bibitem [{\citenamefont {Cataneo}\ \emph {et~al.}(2019)\citenamefont
  {Cataneo}, \citenamefont {Lombriser}, \citenamefont {Heymans}, \citenamefont
  {Mead}, \citenamefont {Barreira}, \citenamefont {Bose},\ and\ \citenamefont
  {Li}}]{cataneo2019road}%
  \BibitemOpen
  \bibfield  {author} {\bibinfo {author} {\bibfnamefont {M.}~\bibnamefont
  {Cataneo}}, \bibinfo {author} {\bibfnamefont {L.}~\bibnamefont {Lombriser}},
  \bibinfo {author} {\bibfnamefont {C.}~\bibnamefont {Heymans}}, \bibinfo
  {author} {\bibfnamefont {A.~J.}\ \bibnamefont {Mead}}, \bibinfo {author}
  {\bibfnamefont {A.}~\bibnamefont {Barreira}}, \bibinfo {author}
  {\bibfnamefont {S.}~\bibnamefont {Bose}},\ and\ \bibinfo {author}
  {\bibfnamefont {B.}~\bibnamefont {Li}},\ }\bibfield  {title} {\bibinfo
  {title} {{On the road to percent accuracy: non-linear reaction of the matter
  power spectrum to dark energy and modified gravity}},\ }\href@noop {}
  {\bibfield  {journal} {\bibinfo  {journal} {Monthly Notices of the Royal
  Astronomical Society}\ }\textbf {\bibinfo {volume} {488}},\ \bibinfo {pages}
  {2121} (\bibinfo {year} {2019})},\ \Eprint {https://arxiv.org/abs/1812.05594}
  {arXiv:1812.05594} \BibitemShut {NoStop}%
\bibitem [{\citenamefont {Bose}\ \emph {et~al.}(2020)\citenamefont {Bose},
  \citenamefont {Cataneo}, \citenamefont {Tr{\"o}ster}, \citenamefont {Xia},
  \citenamefont {Heymans},\ and\ \citenamefont {Lombriser}}]{bose2020road}%
  \BibitemOpen
  \bibfield  {author} {\bibinfo {author} {\bibfnamefont {B.}~\bibnamefont
  {Bose}}, \bibinfo {author} {\bibfnamefont {M.}~\bibnamefont {Cataneo}},
  \bibinfo {author} {\bibfnamefont {T.}~\bibnamefont {Tr{\"o}ster}}, \bibinfo
  {author} {\bibfnamefont {Q.}~\bibnamefont {Xia}}, \bibinfo {author}
  {\bibfnamefont {C.}~\bibnamefont {Heymans}},\ and\ \bibinfo {author}
  {\bibfnamefont {L.}~\bibnamefont {Lombriser}},\ }\bibfield  {title} {\bibinfo
  {title} {{On the road to per cent accuracy IV: ReACT -- computing the
  non-linear power spectrum beyond $\Lambda$CDM}},\ }\href@noop {} {\bibfield
  {journal} {\bibinfo  {journal} {Monthly Notices of the Royal Astronomical
  Society}\ }\textbf {\bibinfo {volume} {498}},\ \bibinfo {pages} {4650}
  (\bibinfo {year} {2020})},\ \bibinfo {note}
  {\url{https://github.com/nebblu/ReACT}},\ \Eprint
  {https://arxiv.org/abs/2005.12184} {arXiv:2005.12184} \BibitemShut {NoStop}%
\bibitem [{\citenamefont {Wang}\ \emph {et~al.}(2024)\citenamefont {Wang},
  \citenamefont {Saadeh}, \citenamefont {Koyama}, \citenamefont {Pogosian},
  \citenamefont {Bose}, \citenamefont {Yi},\ and\ \citenamefont
  {Zhao}}]{wang2024mgcamb}%
  \BibitemOpen
  \bibfield  {author} {\bibinfo {author} {\bibfnamefont {Z.}~\bibnamefont
  {Wang}}, \bibinfo {author} {\bibfnamefont {D.}~\bibnamefont {Saadeh}},
  \bibinfo {author} {\bibfnamefont {K.}~\bibnamefont {Koyama}}, \bibinfo
  {author} {\bibfnamefont {L.}~\bibnamefont {Pogosian}}, \bibinfo {author}
  {\bibfnamefont {B.}~\bibnamefont {Bose}}, \bibinfo {author} {\bibfnamefont
  {L.}~\bibnamefont {Yi}},\ and\ \bibinfo {author} {\bibfnamefont {G.-B.}\
  \bibnamefont {Zhao}},\ }\bibfield  {title} {\bibinfo {title} {{Extending
  {MGCAMB} tests of gravity to nonlinear scales}},\ }\href
  {https://doi.org/10.1088/1475-7516/2024/11/003} {\bibfield  {journal}
  {\bibinfo  {journal} {Journal of Cosmology and Astroparticle Physics}\
  }\textbf {\bibinfo {volume} {2024}}\bibfield  {number} {\bibinfo  {number} {
  (11)},\ \bibinfo {pages} {003}},\ }\bibinfo {note} {\texttt{ReACT}:
  \url{https://github.com/nebblu/ReACT}},\ \Eprint
  {https://arxiv.org/abs/2406.09204} {arXiv:2406.09204} \BibitemShut {NoStop}%
\bibitem [{\citenamefont {{Portegies
  Zwart}}(2020)}]{portegieszwart2020ecological}%
  \BibitemOpen
  \bibfield  {author} {\bibinfo {author} {\bibfnamefont {S.}~\bibnamefont
  {{Portegies Zwart}}},\ }\bibfield  {title} {\bibinfo {title} {{The ecological
  impact of high-performance computing in astrophysics}},\ }\href
  {https://doi.org/10.1038/s41550-020-1208-y} {\bibfield  {journal} {\bibinfo
  {journal} {Nature Astronomy}\ }\textbf {\bibinfo {volume} {4}},\ \bibinfo
  {pages} {819} (\bibinfo {year} {2020})},\ \Eprint
  {https://arxiv.org/abs/2009.11295} {arXiv:2009.11295} \BibitemShut {NoStop}%
\bibitem [{\citenamefont {{NVIDIA Corporation}}(2024)}]{nvidia2024h200}%
  \BibitemOpen
  \bibfield  {author} {\bibinfo {author} {\bibnamefont {{NVIDIA
  Corporation}}},\ }\href@noop {} {\bibinfo {title} {{NVIDIA H200 Tensor Core
  GPU}}},\ \bibinfo {howpublished}
  {\url{https://www.nvidia.com/en-us/data-center/h200/}} (\bibinfo {year}
  {2024}),\ \bibinfo {note} {h200 NVL: maximum thermal design power
  600\,W}\BibitemShut {NoStop}%
\bibitem [{\citenamefont {{Advanced Micro Devices}}(2024)}]{amd2024epyc9745}%
  \BibitemOpen
  \bibfield  {author} {\bibinfo {author} {\bibnamefont {{Advanced Micro
  Devices}}},\ }\href@noop {} {\bibinfo {title} {{AMD EPYC 9745 Processor}}},\
  \bibinfo {howpublished}
  {\url{https://www.amd.com/en/products/processors/server/epyc/9005-series/amd-epyc-9745.html}}
  (\bibinfo {year} {2024}),\ \bibinfo {note} {128 cores, default thermal design
  power 400\,W}\BibitemShut {NoStop}%
\bibitem [{\citenamefont {McEwen}\ \emph {et~al.}(2021)\citenamefont {McEwen},
  \citenamefont {Wallis}, \citenamefont {Price},\ and\ \citenamefont
  {Spurio~Mancini}}]{mcewen2021machine}%
  \BibitemOpen
  \bibfield  {author} {\bibinfo {author} {\bibfnamefont {J.~D.}\ \bibnamefont
  {McEwen}}, \bibinfo {author} {\bibfnamefont {C.~G.~R.}\ \bibnamefont
  {Wallis}}, \bibinfo {author} {\bibfnamefont {M.~A.}\ \bibnamefont {Price}},\
  and\ \bibinfo {author} {\bibfnamefont {A.}~\bibnamefont {Spurio~Mancini}},\
  }\bibfield  {title} {\bibinfo {title} {{Machine learning assisted Bayesian
  model comparison: learnt harmonic mean estimator}},\ }\href@noop {}
  {\bibfield  {journal} {\bibinfo  {journal} {arXiv e-prints}\ } (\bibinfo
  {year} {2021})},\ \Eprint {https://arxiv.org/abs/2111.12720}
  {arXiv:2111.12720} \BibitemShut {NoStop}%
\bibitem [{\citenamefont {Polanska}\ \emph {et~al.}(2023)\citenamefont
  {Polanska}, \citenamefont {Price}, \citenamefont {Spurio~Mancini},\ and\
  \citenamefont {McEwen}}]{polanska2023learned}%
  \BibitemOpen
  \bibfield  {author} {\bibinfo {author} {\bibfnamefont {A.}~\bibnamefont
  {Polanska}}, \bibinfo {author} {\bibfnamefont {M.~A.}\ \bibnamefont {Price}},
  \bibinfo {author} {\bibfnamefont {A.}~\bibnamefont {Spurio~Mancini}},\ and\
  \bibinfo {author} {\bibfnamefont {J.~D.}\ \bibnamefont {McEwen}},\ }\bibfield
   {title} {\bibinfo {title} {{Learned harmonic mean estimation of the marginal
  likelihood with normalizing flows}},\ }\href@noop {} {\bibfield  {journal}
  {\bibinfo  {journal} {arXiv e-prints}\ } (\bibinfo {year} {2023})},\ \Eprint
  {https://arxiv.org/abs/2307.00048} {arXiv:2307.00048} \BibitemShut {NoStop}%
\bibitem [{\citenamefont {Piras}\ \emph {et~al.}(2024)\citenamefont {Piras},
  \citenamefont {Polanska}, \citenamefont {Spurio~Mancini}, \citenamefont
  {Price},\ and\ \citenamefont {McEwen}}]{piras2024future}%
  \BibitemOpen
  \bibfield  {author} {\bibinfo {author} {\bibfnamefont {D.}~\bibnamefont
  {Piras}}, \bibinfo {author} {\bibfnamefont {A.}~\bibnamefont {Polanska}},
  \bibinfo {author} {\bibfnamefont {A.}~\bibnamefont {Spurio~Mancini}},
  \bibinfo {author} {\bibfnamefont {M.~A.}\ \bibnamefont {Price}},\ and\
  \bibinfo {author} {\bibfnamefont {J.~D.}\ \bibnamefont {McEwen}},\ }\bibfield
   {title} {\bibinfo {title} {{The future of cosmological likelihood-based
  inference: accelerated high-dimensional parameter estimation and model
  comparison}},\ }\href {https://doi.org/10.33232/001c.123368} {\bibfield
  {journal} {\bibinfo  {journal} {The Open Journal of Astrophysics}\ }\textbf
  {\bibinfo {volume} {7}},\ \bibinfo {pages} {73} (\bibinfo {year} {2024})},\
  \Eprint {https://arxiv.org/abs/2405.12965} {arXiv:2405.12965} \BibitemShut
  {NoStop}%
\bibitem [{\citenamefont {Lovick}\ \emph {et~al.}(2025)\citenamefont {Lovick},
  \citenamefont {Yallup}, \citenamefont {Piras}, \citenamefont
  {Spurio~Mancini},\ and\ \citenamefont {Handley}}]{lovick2025high}%
  \BibitemOpen
  \bibfield  {author} {\bibinfo {author} {\bibfnamefont {T.}~\bibnamefont
  {Lovick}}, \bibinfo {author} {\bibfnamefont {D.}~\bibnamefont {Yallup}},
  \bibinfo {author} {\bibfnamefont {D.}~\bibnamefont {Piras}}, \bibinfo
  {author} {\bibfnamefont {A.}~\bibnamefont {Spurio~Mancini}},\ and\ \bibinfo
  {author} {\bibfnamefont {W.}~\bibnamefont {Handley}},\ }\bibfield  {title}
  {\bibinfo {title} {{High-Dimensional Bayesian Model Comparison in Cosmology
  with GPU-accelerated Nested Sampling and Neural Emulators}},\ }\href@noop {}
  {\bibfield  {journal} {\bibinfo  {journal} {arXiv e-prints}\ } (\bibinfo
  {year} {2025})},\ \Eprint {https://arxiv.org/abs/2509.13307}
  {arXiv:2509.13307} \BibitemShut {NoStop}%
\bibitem [{\citenamefont {Gallavotti}\ and\ \citenamefont
  {Silvestri}(2026{\natexlab{b}})}]{gallavotti2026letter}%
  \BibitemOpen
  \bibfield  {author} {\bibinfo {author} {\bibfnamefont {M.~L.}\ \bibnamefont
  {Gallavotti}}\ and\ \bibinfo {author} {\bibfnamefont {A.}~\bibnamefont
  {Silvestri}},\ }\bibfield  {title} {\bibinfo {title} {{Does Dark Energy
  Evolve \textit{and} Cluster?}},\ }\href@noop {} {\bibfield  {journal}
  {\bibinfo  {journal} {arXiv e-prints}\ } (\bibinfo {year}
  {2026}{\natexlab{b}})},\ \Eprint {https://arxiv.org/abs/2611.18557}
  {arXiv:2611.18557} \BibitemShut {NoStop}%
\bibitem [{\citenamefont {Lewis}(2025)}]{lewis2025getdist}%
  \BibitemOpen
  \bibfield  {author} {\bibinfo {author} {\bibfnamefont {A.}~\bibnamefont
  {Lewis}},\ }\bibfield  {title} {\bibinfo {title} {{GetDist: a Python package
  for analysing Monte Carlo samples}},\ }\href
  {https://doi.org/10.1088/1475-7516/2025/08/025} {\bibfield  {journal}
  {\bibinfo  {journal} {Journal of Cosmology and Astroparticle Physics}\
  }\textbf {\bibinfo {volume} {2025}}\bibfield  {number} {\bibinfo  {number} {
  (08)},\ \bibinfo {pages} {025}},\ }\bibinfo {note}
  {\url{https://github.com/cmbant/getdist}},\ \Eprint
  {https://arxiv.org/abs/1910.13970} {arXiv:1910.13970} \BibitemShut {NoStop}%
\end{thebibliography}%

\end{document}